\pdfoutput=1
\documentclass[12pt]{article}
\usepackage[T1]{fontenc}
\usepackage{lmodern}

\usepackage[margin=1in]{geometry}
\usepackage{amsmath,amssymb,amsfonts}
\numberwithin{equation}{section}
\usepackage{graphicx}
\usepackage[normalem]{ulem}
\usepackage{hyperref}

\usepackage[svgnames]{xcolor}
\usepackage{slashed}
\usepackage{bm}
\usepackage{listings}
\usepackage{longtable}
\usepackage{array}
\usepackage[numbers,sort&compress]{natbib}
\usepackage{authblk}
\usepackage{booktabs}

\hypersetup{
	colorlinks=true,
	linkcolor=Purple,
	filecolor=magenta,
	urlcolor=Purple,
	citecolor=ForestGreen,
}

\lstdefinestyle{fortran}{
  language=Fortran,
  basicstyle=\ttfamily\footnotesize,
  keywordstyle=\color{blue!70!black}\bfseries,
  commentstyle=\color{green!40!black},
  stringstyle=\color{orange!70!black},
  numbers=left,
  numberstyle=\tiny\color{gray},
  breaklines=true,
  frame=single,
  columns=fullflexible,
  showstringspaces=false
}
\lstdefinestyle{python}{
  language=Python,
  basicstyle=\ttfamily\footnotesize,
  keywordstyle=\color{blue!70!black}\bfseries,
  commentstyle=\color{green!40!black},
  stringstyle=\color{orange!70!black},
  numbers=left,
  numberstyle=\tiny\color{gray},
  breaklines=true,
  frame=single,
  columns=fullflexible,
  showstringspaces=false
}
\lstdefinestyle{cardfile}{
  basicstyle=\ttfamily\footnotesize,
  breaklines=true,
  frame=single,
  columns=fullflexible,
  showstringspaces=false
}

\newcommand{\LePDF}{\textsc{LePDF}}
\newcommand{\MG}{\textsc{MadGraph5\_aMC@NLO}}
\newcommand{\EVA}{\textsc{EVA}}
\newcommand{\Pythia}{\textsc{Pythia}}

\title{\vspace*{-3em}\hfill{\normalsize IOP-BBSR/2026-15}\\[2em]Helicity-resolved PDFs for Lepton Colliders in \textsc{MadGraph5\_aMC@NLO} with Parton Shower Capabilities}

\author[1,2]{Kirtiman Ghosh\thanks{\href{mailto:kirtiman.ghosh@iopb.res.in}{kirtiman.ghosh@iopb.res.in}}}
\author[1,2]{Snehashis Parashar\thanks{\href{mailto:snehashis.p@iopb.res.in}{snehashis.p@iopb.res.in}}}
\author[1,2]{Debabrata Sahoo\thanks{\href{mailto:debabrata.s@iopb.res.in}{debabrata.s@iopb.res.in}}}
\author[3]{Rameswar Sahu\thanks{\href{mailto:rameswars@iitk.ac.in}{rameswars@iitk.ac.in}}}

\affil[1]{Institute of Physics, Bhubaneswar,
  Sachivalaya Marg, Sainik School Post,
  Bhubaneswar 751005, India}
\affil[2]{Homi Bhabha National Institute,
  Training School Complex, Anushakti Nagar,
  Mumbai 400094, India}
\affil[3]{Department of Physics, Indian Institute of Technology Kanpur, Uttar Pradesh 208016, India.}

\date{}

\begin{document}
\maketitle

\begin{abstract}
At multi-TeV lepton colliders, and in particular at a muon collider,
collinear radiation off the beams must be resummed into parton
distribution functions (PDFs) for photons, electroweak bosons, leptons,
quarks and gluons. Because the electroweak interaction is chiral, these
PDFs depend on helicity. We implement the helicity-resolved lepton PDF sets in modified LHAPDF format \cite{Garosi:2023bvq} into \textsc{MadGraph5\_aMC@NLO}, folding the appropriate PDF into each helicity configuration
of the matrix element within a single, ordinary run controlled from
\texttt{run\_card.dat}, together with a calibrated treatment of the
elastic $x\to1$ region. We also extend \textsc{Pythia} 8.3 to shower and
hadronize events with a resolved lepton beam, constructing beam remnants
with consistent momentum, flavour and colour. We validate the
implementation at a 10~TeV muon collider on the complete set of neutral
and singly charged diboson and Higgs-associated final states, comparing
with the Effective Vector Boson Approximation (EVA) of \textsc{MadGraph5\_aMC@NLO}. EVA exceeds
the implemented helicity-resolved PDF sets' vector boson fusion rates by about 10--60\%, and misses the sea-lepton and neutrino-initiated contributions entirely. We further compute QCD dijet production from the hadronic content of the
muon, before and after showering and hadronization. 
\end{abstract}

\newpage
\section{Introduction}

The particle physics community has, over the past decade, converged on
the view that a comprehensive post-LHC energy frontier programme requires
a lepton collider capable of reaching multi-TeV partonic centre-of-mass
energies. Linear and circular $e^+e^-$ colliders (ILC, CLIC, FCC-ee, CEPC) remain
the most mature proposals at Higgs-factory energies, but synchrotron
radiation losses scale as $\gamma^4$, where $\gamma = E/m$ is the Lorentz factor of the beam, and make a circular multi-TeV
$e^+e^-$ collider impractical, while a linear collider reaching the same
energy would require prohibitive lengths.\footnote{The $P_{\rm SR}\propto\gamma^4$ scaling of synchrotron radiation power, and the practical energy ceiling it places on a
\emph{circular} $e^+e^-$ machine, are discussed quantitatively in, e.g.,
Refs.~\cite{Delahaye:2019omf,AlAli:2021let}. For the linear alternative,
the staged CLIC design requires a site length that grows from
11~km at 380~GeV to 50~km at its 3~TeV stage \cite{Aicheler:2018arh}.} A muon collider, as an alternative, can avoid both of these problems. Since $m_\mu \simeq 207\, m_e$,
synchrotron losses at equal beam energy and bending radius are suppressed by a factor
$(m_e/m_\mu)^4 \sim 10^{-9}$, so a circular multi-TeV muon collider
becomes a comparatively compact, high-luminosity option at the energy
frontier
\cite{Delahaye:2019omf,Long:2020wfp,Aime:2022flm,MuonCollider:2022xlm,InternationalMuonCollider:2024jyv,AlAli:2021let}.
At energies of several TeV and above, for many electroweak processes at such
a collider the dominant production mechanism shifts from
direct $s$-channel annihilation to vector boson fusion (VBF), in which the incoming leptons
first radiate electroweak gauge bosons that subsequently interact,
leading the community to sometimes refer to a high-energy muon collider
as an ``electroweak boson collider'' \cite{Costantini:2020stv,Black:2022cth,Ruiz:2021tdt}. The muon collider is the main physics case motivating this work,
although the framework developed here applies to electron beams as well.

At such multi-TeV energies, collinear radiation from a beam lepton gives rise to a nontrivial partonic content that must be accounted for in hard-scattering calculations. Collinear radiation of
photons and weak bosons, together with subsequent splitting into fermions and gluons, generates large logarithmic contributions that must be resummed, analogously to quantum chromodynamics (QCD), although the electroweak case also involves Bloch--Nordsieck violation, Sudakov double logarithms and symmetry breaking at the electroweak scale~\cite{Ciafaloni:2000df,Manohar:2018kfx}, through a collinear
factorization theorem in which the lepton is assigned a set of parton
distribution functions (PDF) $f_i(x,Q)$ obeying Dokshitzer--Gribov--Lipatov--Altarelli--Parisi (DGLAP)-type evolution~\cite{Gribov:1972ri,Lipatov:1974qm,Altarelli:1977zs,Dokshitzer:1977sg}. Unlike
proton PDFs, lepton PDFs are calculable in perturbation theory
for any lepton flavour, up to a non-perturbative uncertainty in the scale at which QCD evolution of the quark and gluon content is switched on~\cite{Han:2021kes}, with leading-order boundary condition $f_\ell(x,m_\ell) =
\delta(1-x)$ at the lepton mass, shared equally between the two helicities for an unpolarized beam.

Because the electroweak gauge interaction is manifestly chiral, DGLAP
evolution above the electroweak matching scale  treats left- and right-handed leptons differently. Consequently, even an initially unpolarized lepton beam develops unequal left- and right-handed parton distributions as it evolves to higher scales, leading to a nontrivial polarization asymmetry in the resulting PDFs~\cite{Garosi:2023bvq}. The asymmetry grows with the
factorization scale and is therefore particularly relevant at a multi-TeV muon collider, where
in the \LePDF\ grid \cite{Garosi:2023bvq} at $Q=3$~TeV the $\mu_L$ density already exceeds the $\mu_R$
density by 9--16\% for $0.1\leq x\leq0.9$ and by 27--56\% for $10^{-6}\leq x\leq10^{-2}$. The
effect can be large: the mixed $Z/\gamma$ PDF, for instance, is up to two
orders of magnitude larger than its leading-order estimate for an
unpolarized muon \cite{Garosi:2023bvq,Marzocca:2024ica}. A helicity-resolved
lepton PDF, \LePDF\ \cite{Garosi:2023bvq}, has been available for both
the electron and the muon: What has been missing is a
\emph{general-purpose} way to use it inside a standard Monte Carlo
generator in a single run, without an external, multi-run bookkeeping
pipeline and without dropping the polarized electroweak sector.
Very recently, Ref.~\cite{Han:2026edr} implemented a different set of helicity-resolved electroweak PDFs~\cite{Han:2020uid,Han:2021kes} in the \textsc{WHIZARD} generator at parton level, although its public release is still awaited at the time of writing. For \LePDF, and within \MG, no such implementation exists.
\autoref{sec:status} reviews this literature and the gap it leaves
in detail.

This work closes this gap for \LePDF\ and \MG{}. We present a direct modification of \MG's \cite{Alwall:2011uj, Alwall:2014hca} own
matrix element and PDF convolution machinery that folds the
helicity-resolved \LePDF\ flux directly into the generator. The fold applies automatically, separately for each helicity configuration, inside a single ordinary
\texttt{generate\_events} run, with the functionality controlled entirely through
\texttt{run\_card.dat} parameters.   This eliminates the need for external post-processing, file splitting, or manual recombination of multiple runs. Beyond
the leptonic component, we also include the diagonal (non-interference)
electroweak boson, quark, and gluon components of the lepton; the
$Z/\gamma$ and $h/Z_L$ interference channels are not supported in the
present implementation. Although the implementation is general in
the lepton species, our discussion and numerical examples emphasize the
muon collider case, since the multi-TeV energies at which the evolution-induced polarization becomes large are realistically within reach only of a muon collider. The beams of the muon collider are also expected to be unpolarized, so that evolution is the only source of lepton polarization.

Folding a resolved lepton PDF into the matrix element and phase space
machinery, however, addresses only part of the problem. The
resulting events must still be showered and hadronized before they
constitute physical final states. Public shower generators handle hadronic content in a lepton beam only through an explicit $\ell\to\ell\gamma$ step followed by a photon PDF~\cite{Bierlich:2022pfr,Helenius:2017aqz,Hoeche:2023gme}; none of them allows a lepton beam to supply quarks or gluons directly through an external lepton PDF.  This becomes particularly important when
the hard process actually draws a quark or gluon from the resolved
beam, as allowed by the QCD component of the lepton PDF. The extracted parton carries colour and therefore requires a coloured beam
remnant, without which the event record lacks the colour connections needed
for a consistent parton shower and hadronization~\cite{Bella:2026erz,Frixione:2021yim}.
To our knowledge, no prior treatment of a resolved lepton PDF has had to
confront this failure, for reasons we detail in \autoref{sec:status}.
Handling it consistently requires a full beam-remnant treatment in a shower generator such as
\Pythia~\cite{Sjostrand:2014zea}, covering
electroweak as well as QCD remnants-- a fix that we present for \Pythia\ 8.317~\cite{Bierlich:2022pfr} alongside our \MG\ modification.

The remainder of this paper is organized as follows. \autoref{sec:status}
reviews the status of lepton PDF calculations and existing attempts to
interface them with Monte Carlo generators. \autoref{sec:formalism}
presents the mathematical structure of \MG's matrix-element and
cross-section formalism and derives, from first principles, the
modification required to fold in a helicity-resolved flux. \autoref{sec:resolved_lepton_pythia} details the treatment introduced for resolved lepton beams in \Pythia. In \autoref{sec:validation}, we present a detailed set of validations: firstly, for a set of diboson production processes compared against the Effective Vector Boson Approximation (EVA) implementation of \MG\ \cite{Ruiz:2021tdt}, and secondly, QCD dijet production to test the hadronic content of the muon. We then summarize the results and discuss the limitations of the implementation in \autoref{sec:summary}. Appendices~\ref{app:usage}--\ref{app:pythiapatch}
document, at the level of individual source files, every modification
made to the \MG\ source tree as well as \Pythia, together with complete instructions for
installing and running the modified generator. 

\section{Lepton PDFs: status and existing implementations}
\label{sec:status}

The structure-function (equivalently, PDF) approach to collinear QED
radiation off leptons has a long history, beginning with the classical
treatments of leading-logarithmic QED initial-state radiation at LEP
energies \cite{Kuraev:1985hb,Cacciari:1992pz,Skrzypek:1990qs,Skrzypek:1992vk},
and the effective $W$/$Z$ approximation for radiation of massive
electroweak gauge bosons off energetic fermions \cite{Kane:1984bb,Dawson:1984gx}.
The modern, systematically improvable formulation of electron/positron
PDFs at next-to-leading-logarithmic (NLL) accuracy in QED was developed
in Refs.~\cite{Frixione:2019lga,Bertone:2019hks,Frixione:2012wtz}.
Lepton collisions with LL electron PDFs at LO were implemented in \MG\ in Ref.~\cite{Frixione:2021zdp}. The NLL PDFs and their use in $e^+e^-$ collider phenomenology followed in Ref.~\cite{Bertone:2022ktl}, released as the \textsc{eMELA} library together with a version of \MG\ that uses it for NLO computations. The LO mode of \MG, which our implementation extends, still provides only LL lepton densities.  More recently, the electron PDFs have been computed to next-to-next-to-leading order (NNLO) accuracy, independently,
using soft-collinear effective theory \cite{Stahlhofen:2025hqd} and using
a direct QED computation based on a reduction to master integrals
\cite{Schnubel:2025ejl}, and the evolved NNLO electron PDFs have recently been obtained in Ref.~\cite{Frixione:2026rii}.

The extension of lepton PDFs to incorporate the full electroweak and QCD partonic content
of a high-energy lepton was initiated independently by several groups.
Ref.~\cite{Ciafaloni:2000df} showed that inclusive electroweak
cross-sections at the TeV scale violate the Bloch-Nordsieck theorem for initial states carrying definite non-Abelian charges. This motivated the collinear electroweak
evolution equations in Ref.~\cite{Ciafaloni:2005fm}, which
incorporated the non-Abelian structure of electroweak evolution and the associated neutral gauge-boson mixing.
Ref.~\cite{Bauer:2017isx} developed the leading-order (LO) evolution of
parton distribution functions for the complete set of Standard Model
fermions and bosons above the electroweak scale. Ref.~\cite{Bauer:2018arx}
extended this framework to include gauge boson polarization. Ref.~\cite{Chen:2016wkt} derived
electroweak collinear splitting functions and developed their implementation in a parton-shower framework.
Ref.~\cite{Manohar:2018kfx} developed a systematic effective-field-theory framework for resumming electroweak logarithms, while Ref.~\cite{Fornal:2018znf} applied
this treatment to gauge boson PDFs.

Ref.~\cite{Han:2020uid} presented the first modern, phenomenologically
oriented calculation of the full electroweak PDFs of a high-energy
lepton. Ref.~\cite{Han:2021kes} extended this calculation to the quark
and gluon content of the lepton, which below the electroweak scale originates primarily from photon splitting into quark--antiquark pairs, followed by QCD evolution, and receives additional contributions from the massive gauge
bosons at high scales~\cite{Han:2021kes}. Ref.~\cite{Garosi:2023bvq}
provided a complete set of Standard Model PDFs for the muon and the electron, collectively called
\LePDF, resolving their helicity dependence. It includes the
full electroweak boson sector: $W^\pm$, $Z$, and the Higgs, as well as the $Z/\gamma$ and $h/Z_L$ interference distributions.
It further includes quarks, the gluon, the photon, and the leptons.
\LePDF\ provides helicity-split grids for both the muon and the
electron, in an LHAPDF6-style grid format \cite{Buckley:2014ana} with additional per-column helicity labels that cannot be read directly by the standard LHAPDF6 interface (\autoref{app:lepdfinterface}). This is the PDF set implemented in the present work.\footnote{A complementary, independent calculation in Ref.~\cite{Frixione:2023gmf} provides
an unpolarized muon PDF set  at NLL accuracy in QED, comprising only the leptons, the photon, the
light quarks, and the gluon, without including the heavy electroweak
bosons as partons.}

Until very recently, the implementation of lepton PDFs in general-purpose Monte Carlo event
generators was limited to the unpolarized case.
Here ``polarized'' refers specifically to the helicity dependence generated by PDF evolution itself: fixed beam polarization is supported by several generators, but evolution-induced, helicity-dependent PDFs are not. Generator-integrated muon PDFs used so far are unpolarized, e.g.\ in \cite{Frixione:2025guf}.
Ref.~\cite{Frixione:2021zdp} documented the machinery required to
extend \MG\ to realistic $e^+e^-$ collider environments.  The implementation presented there was
explicitly restricted to the unpolarized beam case. The specific challenge of interfacing  \emph{helicity-dependent} muon PDFs with
\MG\ was explicitly identified as an open problem by the \LePDF\ authors
themselves at the 2023 Muon Collider Physics Benchmark Workshop
\cite{marzocca2023sm}. To our knowledge, the only published
attempt at a practical solution addressing this issue is Ref.~\cite{Asadi:2024jiy}. Their
approach separates the \LePDF\ grids into individual
LHAPDF6-format files, each containing a single helicity component of the muon or antimuon distribution. Each file is then loaded
into \MG\ as an ordinary external PDF set and convolved with a matrix
element computed for that one, fixed external helicity, using the
machinery of Ref.~\cite{BuarqueFranzosi:2019boy}. This requires \MG\ to
be run independently for each helicity combination. The resulting
weighted event samples are then combined \emph{external to the
generator} to recover the physical, unpolarized-beam result. This implementation, however, is restricted to the muon component of the \LePDF\ set and does not incorporate the electroweak gauge-boson PDFs and their associated interference distributions, which remain challenging to implement in existing event generators.

\MG\ has no generator-native implementation of polarized lepton PDFs. A more recent work,
Ref.~\cite{Asadi:2026kpt},  independently highlights this limitation, noting that current matrix-element generators such as \MG\ lack native
support for polarized PDFs.  The authors therefore restrict their analysis to processes simple enough to be computed analytically, bypassing a
generator-based PDF convolution entirely.

Very recently, and independently of this work, Ref.~\cite{Han:2026edr} presented the first generator-native implementation of helicity-resolved lepton PDFs, using the electroweak PDFs of Refs.~\cite{Han:2020uid,Han:2021kes} in \textsc{WHIZARD}~\cite{Kilian:2007gr}. There, the longitudinal $W$ and $Z$ densities enter at the level of the leading-order EVA, the Higgs PDF is omitted, and the results are at parton level, without beam remnants or showering.

\MG\ itself has, since Ref.~\cite{Ruiz:2021tdt}, shipped a public, built-in implementation of EVA with helicity-resolved electroweak gauge-boson PDFs, selectable via \texttt{pdlabel=eva} for lepton-type beams; next-to-leading-power corrections to the EVA were subsequently derived in Ref.~\cite{Bigaran:2025rvb}. EVA remains the only built-in, single-run option for simulating electroweak-boson-initiated processes at a lepton collider directly within \MG. However, it is a fixed-order, leading-order approximation to collinear electroweak radiation, without electroweak DGLAP evolution or the associated resummation of collinear logarithms, and without the polarization that evolution induces in the parent lepton. Consequently, its predictions can differ substantially  from exact matrix-element results, especially near threshold~\cite{Ruiz:2021tdt,Dahlen:2025udl}, and  exhibit significant, process- and observable-dependent differences from DGLAP-resummed PDFs~\cite{Garosi:2023bvq}.

The practical relevance of this gap is illustrated by Ref.~\cite{Bella:2026erz}, a study of $m_W$ and CKM-matrix-element determinations at a 10~TeV muon collider, which employs the \LePDF\ QCD content of the muon interfaced with \MG\ via LHAPDF6. The authors implement an unpolarized version of \LePDF, noting that the muon's parton content is intrinsically polarized but arguing that neglecting this dependence is a good approximation at scales not far above $m_W$, while simplifying the interface with \MG\ through LHAPDF6.

A separate challenge arises when a hard process draws a quark or gluon from a resolved lepton beam: the event must still be showered and hadronized. \Pythia~\cite{Bierlich:2022pfr,Helenius:2017aqz} and Sherpa~\cite{Hoeche:2023gme} provide machinery for constructing coloured remnants in resolved-photon processes initiated by lepton beams. However, this machinery relies on an explicit $\ell\to\ell\gamma$ splitting, with the quarks and gluons then taken from a resolved-photon PDF. Neither provides a hook for an external PDF, such as \LePDF, that supplies quarks or gluons directly. In such cases, the standard lepton-beam remnant and colour-bookkeeping machinery is not equipped to construct the corresponding coloured remnants. Without these remnants, the event record can contain an incomplete colour topology, with uncompensated colour charges that prevent the construction of physical colour-singlet strings and can lead to hadronization failures.

Of the lepton-PDF implementations discussed above, Ref.~\cite{Bella:2026erz} reports actually confronting this limitation, needing to shower and hadronize
\LePDF-driven QCD multijet background events at a 10~TeV muon collider. The authors explicitly note that \Pythia's muon beam implementation does not
support QCD partons as hard-process initiators. They circumvent this limitation by
declaring the beams to \Pythia\ as ordinary protons/antiprotons while
attaching the muon PDF grid via LHAPDF6, with initial-state radiation
switched on. This sidesteps the problem by never declaring a lepton
beam to \Pythia\ in the first place, so the generator's existing
hadron-beam remnant machinery engages unmodified, which is an effective way
to avoid the crash, but at the cost of building the remnant from proton valence content ($uud$ quarks, diquark formation with
SU(6) spin-flavour weighting, baryon-number bookkeeping) that has no
physical correspondence to a muon. Our modification instead constructs
the remnant from a minimal splitting history consistent with the species of the struck parton,  without requiring any relabelling of the beam species.  The implementation is described in \autoref{sec:resolved_lepton_pythia} and documented in \autoref{app:pythiapatch}. In the next section, the formalism  underlying our implementation is described in detail.

\section{Formalism: matrix elements, PDF convolution, and the polarized fold}
\label{sec:formalism}

In any collinear-factorization-based Monte Carlo generator, the
cross-section for a process initiated by partons $i$ and $j$ drawn from
two colliding beams is computed as
\begin{equation}
\sigma = \sum_{i,j} \int_0^1 dx_1 \int_0^1 dx_2\; f_i(x_1,Q)\, f_j(x_2,Q)\,
\hat\sigma_{ij}\!\left(x_1 x_2 s,\, Q\right),
\label{eq:factorization}
\end{equation}
where $f_i(x,Q)$ is the (helicity-\emph{summed}) PDF for parton species $i$ carrying momentum
fraction $x$ of its parent beam at factorization scale $Q$, $s$ is the
collider centre-of-mass energy squared, and $\hat\sigma_{ij}$ is the
partonic hard cross-section. In \MG's implementation, the partonic
cross-section is itself built from the fully helicity-resolved matrix element.
Writing $h_1$ and $h_2$ for the helicities of the two initial-state partons,
$\{h_f\}$ collectively for the
helicities and colours of all final-state particles,
\begin{equation}
\hat\sigma_{ij}(\hat s, Q) = \frac{1}{N_{\rm spin}\,N_{\rm colour}}\,
\frac{1}{\Phi(\hat s)}
\int d\Pi_n \sum_{h_1,h_2,\{h_f\}} \big|\mathcal M(h_1,h_2,\{h_f\})\big|^2,
\label{eq:hardxsec}
\end{equation}
where $\Phi(\hat s)$ is the flux factor, $d\Pi_n$ is the $n$-body phase-space
measure, $N_{\rm spin}=n_1n_2$, with $n_a$ the number of helicity states of initial-state particle $a$ as counted by the generator (Eq.~\eqref{eq:Ieff}), is the initial-state spin-multiplicity factor  and $N_{\rm colour}$
 is the initial-state colour-multiplicity factor.  These factors implement
the flat average in the denominator. The inner sum runs over
\emph{every} helicity/colour configuration of the external legs. This
inner sum -- performed diagram-by-diagram, with diagrams for a
\emph{fixed} external helicity configuration summed coherently before
squaring, and distinct helicity configurations summed incoherently after
squaring -- is already, by construction, the fundamental computational
object inside \MG's HELAS/ALOHA-based matrix-element evaluation
\cite{Alwall:2011uj,deAquino:2011ub}. This fact is the structural basis of the entire implementation described below: \emph{the generator already
computes, and briefly holds in memory, the squared amplitude for each
individual initial-state helicity configuration separately}, before
summing them into the flat-averaged quantity in
Eq.~\eqref{eq:hardxsec}. Extracting a helicity-\emph{resolved} PDF
convolution therefore does not require any new amplitude-level numerical calculator, but only a modification of \emph{how} the existing
per-helicity terms are weighted and combined.

Folding a per-helicity flux into Eq.~\eqref{eq:hardxsec} term-by-term is
valid because distinct fermion helicity eigenstates do not interfere in
an inclusive cross-section, up to corrections of order $m_f^2/Q^2$,
which is also why \LePDF\ reports separate $f_{f_L}$, $f_{f_R}$ fluxes
per fermion. For vector bosons the corresponding statement holds in the collinear, azimuthally inclusive limit: after integration over the azimuth of the emission, the off-diagonal elements of their helicity density matrix vanish,  allowing the contributions from different vector-boson helicities  to be folded term by term. The bosonic $\gamma/Z$ and $h/Z_L$ sectors require a separate
consideration: neutral states of equal helicity mix under electroweak evolution, giving rise to off-diagonal densities
$f_{\gamma Z}$ and $f_{hZ_L}$ in \LePDF{}. These multiply the interference
$2\,\mathrm{Re}[\mathcal M_\gamma\mathcal M_Z^*]$ (or $2\,\mathrm{Re}[\mathcal M_h\mathcal M_{Z_L}^*]$) of two amplitudes with different initial-state particles. Such contributions are not contained in the diagonal
fixed-helicity squared amplitudes computed by \MG\ and  therefore cannot be included by simply reweighting the
existing helicity sum and are left out of the present implementation
(\autoref{sec:summary}). The correct
generalization of Eq.~\eqref{eq:factorization} is then
\begin{align}
\sigma &= \sum_{i,j}\sum_{h_1,h_2}\int dx_1\, dx_2\;
f_{i,h_1}(x_1,Q)\, f_{j,h_2}(x_2,Q)\,
\hat\sigma_{ij}^{(h_1,h_2)}(x_1 x_2 s,Q),
\label{eq:polarizedfactorization}
\end{align}
with $\hat\sigma_{ij}^{(h_1,h_2)}$ the partonic cross-section at fixed
initial helicities, colour-averaged but not spin-averaged. Eq.~\eqref{eq:polarizedfactorization} needs no new matrix element: $\hat\sigma_{ij}^{(h_1,h_2)}$ is built from the same fixed-helicity terms of the sum in Eq.~\eqref{eq:hardxsec} that the generator already computes. It differs from Eq.~\eqref{eq:factorization} in only two ways: each term is multiplied by its own helicity-resolved flux, and the flat initial-state spin average is removed. We make this precise in the next subsection.

\subsection{The polarized fold at the level of the generator's own sum}

We can write the unpolarized, spin- and colour-averaged squared matrix element sum performed
inside the generator, for one phase space point, as
\begin{equation}
\overline{|\mathcal M|^2}(x_1,x_2,Q) \;=\; \frac{1}{{\cal I}}
\sum_{I=1}^{N_{\rm comb}} T_I ,
\qquad
T_I \equiv \sum_{\{h_f\}} \big|\mathcal M(h_1^{(I)},h_2^{(I)},\{h_f\})\big|^2.
\label{eq:Tdef}
\end{equation}

Here $I$ labels the $N_{\rm comb}$ discrete initial-state helicity configurations, and $(h_1^{(I)},h_2^{(I)})$
are the two initial-state helicities in configuration $I$. For each $I$,
$T_I$ is the squared amplitude summed over colours and final-state
helicities. The
amplitudes of all contributing Feynman diagrams are added coherently for that fixed
configuration before squaring, so each $T_I$ is a real, non-negative
number. The denominator ${\cal I} = N_{\rm spin}N_{\rm colour}S$, with $S$ the identical-particle symmetry factor, is the
flat averaging factor of Eq.~\eqref{eq:hardxsec}. In this
notation, the ordinary (helicity-averaged) contribution to
Eq.~\eqref{eq:factorization} is $f_i(x_1,Q) f_j(x_2,Q)\,
\overline{|\mathcal M|^2}$, with the flux applied uniformly, after the
average, to every term in the $I$-sum.  The polarized generalization of
Eq.~\eqref{eq:polarizedfactorization} instead requires  weighting each initial-state helicity configuration
with its corresponding helicity-resolved flux, and
removing the flat average over initial spins before the sum, because the ensemble being averaged is no longer symmetric in the flux. This gives:
\begin{equation}
\overline{|\mathcal M|^2}_{\rm pol}(x_1,x_2,Q) \;=\; \frac{1}{{\cal I}_{\rm eff}}
\sum_{I=1}^{N_{\rm comb}}
f_{i,h_1^{(I)}}(x_1,Q)\, f_{j,h_2^{(I)}}(x_2,Q)\, T_I ,
\label{eq:polarizedT}
\end{equation}
with the effective normalization
\begin{equation}
{\cal I}_{\rm eff} \;=\; \frac{{\cal I}}{n_1 \, n_2}.
\label{eq:Ieff}
\end{equation}

Here $n_a$ is the number of spin states of the incoming particle on
leg $a$: $n_a=2$ for a spin-$\tfrac12$ fermion (massless or massive)\footnote{This includes a neutrino. Its right-handed term has no \LePDF\ density and drops out of Eq.~\eqref{eq:polarizedT} (\autoref{app:implementation}).}
and for a massless spin-1 boson, $n_a=3$ for a massive spin-1 boson,
and $n_a=1$ for a scalar. Dividing by $n_1 n_2$ removes the spin
average from ${\cal I}$ and keeps the colour average and symmetry factor in ${\cal I}_{\rm eff}$. This is necessary because the spin sum in Eq.~\eqref{eq:polarizedT} is now a physically weighted sum
rather than a flat average, and must not be additionally divided by the
number of spin states. Equation~\eqref{eq:polarizedT}, together with
Eq.~\eqref{eq:Ieff}, is the complete mathematical content of the
polarized-fold implementation described in this paper: every
\MG{} modification documented in Appendices~\ref{app:implementation} and~\ref{app:lepdfinterface} exists solely to compute
$f_{i,h_1^{(I)}}(x_1,Q)$ and $f_{j,h_2^{(I)}}(x_2,Q)$ for the
helicity-resolved \LePDF\ flux, and to apply Eqs.~\eqref{eq:polarizedT}
and~\eqref{eq:Ieff} at the point in the generator's own
computation where the ordinary, flat-averaged flux and normalization
would otherwise be applied. For unpolarized fluxes, $f_{i,h}=f_i/n_1$ and $f_{j,h}=f_j/n_2$, Eq.~\eqref{eq:polarizedT} gives $(n_1n_2/{\cal I})\sum_I (f_if_j/n_1n_2)\,T_I = f_i f_j\,\overline{|\mathcal M|^2}$, which is the standard result.

\subsection{The elastic ($x\to1$) boundary condition}
\label{sec:elastic}

The leading, $O(\alpha^0)$ boundary condition for every lepton PDF at the
starting scale $Q_0=m_\ell$ is
\begin{equation}
f_{\ell,h}(x,m_\ell) = \tfrac{1}{2}\,\delta(1-x)
\end{equation}
for each helicity $h$ of an initially unpolarized beam, while
the PDFs of all other species vanish at this order. Under DGLAP evolution, the delta function turns into an integrable singularity, $f\sim(1-x)^{\beta-1}$ at leading logarithm~\cite{Frixione:2021zdp}, which concentrates most of the probability in a narrow region just below $x=1$, together with a radiative tail
extending to smaller $x$. The numerical representation of this endpoint behaviour requires
special care. A finite tabulated grid cannot represent the endpoint contribution
as a continuous distribution; it can only store it as a large but finite value at the
last grid node (in \LePDF, this node carries $L(t)/\delta x_{N_x}$, with $L(t)$ fixed by the momentum sum rule~\cite{Garosi:2023bvq}, App.~E). Near the endpoint, the tabulated
\LePDF\ grid rises by about six orders of magnitude ($x f_{\mu_L}\simeq0.26$ at $x=0.9$ and $2.6\times10^{5}$ at the last node, for $Q\simeq10$~TeV) over the final
part of $x$-space, creating a numerical obstruction for any tool that implements such
a grid directly, rather than the underlying evolution equations
themselves. The \LePDF\ authors are aware of this difficulty in the context of
their own numerical solution of the DGLAP equations, and note that the
steeply varying region near $x=1$ requires care beyond their standard
interpolation scheme, recommending zeroth-order interpolation in this region for consistency with how their solver constructs the grid in the
first place~\cite{Garosi:2023bvq} (App.~E).\footnote{The weight stored at this node is equal for both helicities at every $Q$. Summed over them, it is $0.54$ at $Q\simeq100$~GeV and $0.23$ at $Q\simeq10$~TeV.}%

\paragraph{Prescription.} We adapt the construction of
Ref.~\cite{Asadi:2024jiy} (replacing its smooth truncation of the grid, by a factor $\mathrm{erf}[(1-x)/\varepsilon]$, with a sharp cutoff at $x_{\rm safe}$, and its $\delta(1-x)$ term by the unit-area top-hat $b(x)$ below, which the phase-space integration can sample), splitting the valence flux into a truncated
continuum piece and an explicit residual,
\begin{equation}
\label{eq:split}
f_{\ell,h}(x,Q) \;\longrightarrow\;
\tilde f_{\ell,h}(x,Q)\,\Theta(x_{\rm safe}-x)
\;+\; c_{\ell,h}(Q)\, b(x) \,,
\end{equation}
where $\tilde f_{\ell,h}$ is the raw grid interpolation, left untouched
below the cutoff $x_{\rm safe}$, and $b(x)$ is a top-hat of unit area on
$[x_{\rm safe},1]$,
\begin{equation}
b(x) = \frac{1}{1-x_{\rm safe}}\,\Theta(x-x_{\rm safe})\,\Theta(1-x) .
\end{equation}
In our implementation $x_{\rm safe}$ is presented as a
{\tt run\_card.dat} parameter (\texttt{lepdf\_xsafe}), settable independently
for each run; the considerations governing its value are discussed in
\autoref{sec:validation}. The results do not depend on it over a wide range, which is bounded from above by the last grid node below $x=1$ and by the cost of sampling the interval $[x_{\rm safe},1]$.

The coefficients $c_{\ell,h}(Q)$ are fixed by chirality conservation. The gauge interactions do not flip chirality, so, up to Yukawa and $m_\ell^2/Q^2$ effects, they conserve the right-chiral lepton number and the left-chiral doublet number (the left-handed lepton together with its neutrino) separately. For an unpolarized beam, each equals $\tfrac12$ at every scale. For a $\mu^-$ beam,

\begin{align}
\label{eq:cond1}
&\text{(i)}\quad
\big[N_R(Q)+c_{\mu_R}(Q)\big] - N_{\bar R}(Q) = \tfrac12, \\[4pt]
\label{eq:cond2}
&\text{(ii)}\quad
\big[N_L(Q)+c_{\mu_L}(Q)\big] - N_{\bar L}(Q) + N_{\nu}(Q) - N_{\bar\nu}(Q) = \tfrac12,
\end{align}

where $N_h(Q) \equiv \int_{x_{\min}}^{x_{\rm safe}} dx\, f_{\mu,h}(x,Q)$ is the
truncated number integral of the valence pair. The quantities
$N_{\bar L}$, $N_{\bar R}$, $N_\nu$ and $N_{\bar\nu}$ are the corresponding integrals of the
antiparticle, $\nu_\mu$ and $\bar\nu_\mu$ columns, taken over the full tabulated range from $x_{\min}=10^{-6}$ to $1$. These
can be integrated directly, because these columns have no structure of their own near $x=1$. Solving \eqref{eq:cond1}--\eqref{eq:cond2}, we get:
\begin{equation}
\label{eq:cmuLR}
c_{\mu_R}(Q) = \tfrac12 - N_R(Q) + N_{\bar R}(Q), \qquad
c_{\mu_L}(Q) = \tfrac12 - N_L(Q) + N_{\bar L}(Q) - N_\nu(Q) + N_{\bar\nu}(Q),
\end{equation}
and $c_{\mu_L}(Q),c_{\mu_R}(Q)\to 0$ enforced whenever either comes out negative.\footnote{This safeguard is not triggered in the results presented here: for
$x_{\rm safe}=0.99$, both coefficients are positive at all tabulated scales of all eight shipped grids. In the muon grid they fall from $0.46$ each at $Q\simeq10$~GeV to $(c_{\mu_L},c_{\mu_R})=(0.32,0.39)$ at $10$~TeV and $(0.24,0.38)$ at the upper grid edge, $Q\simeq57$~TeV.}
Since the left-handed muon couples to the $W$ and $Z$ with $SU(2)$ strength, while the right-handed one has only hypercharge, it radiates more, and fewer left-handed muons remain near $x=1$. Chirality conservation therefore gives $c_{\mu_L}<c_{\mu_R}$ above the electroweak scale, and $c_{\mu_L}=c_{\mu_R}$ below it, where only QED acts. A leading-logarithmic estimate of the probability that the muon has not radiated below $x_{\rm safe}$, which uses no grid input, gives $(0.32,0.39)$ at $Q\simeq10$~TeV as well.%
\footnote{Ref.~\cite{Asadi:2024jiy} instead multiplies the grid by $\mathrm{erf}[(1-x)/\varepsilon]$, with $\varepsilon=10^{-4}$, and fixes $c_{\mu_L}$ and $c_{\mu_R}$ by two conditions: a net muon number of one, and a ratio of the $x$-integrated left- and right-handed densities equal to that of the original grid. The bulk has more $\mu_L$ than $\mu_R$ because $\mu_L$ radiates more, so the second condition gives the endpoint an excess of $\mu_L$ where chirality conservation requires a deficit. Adapted to our sharp cutoff at $x_{\rm safe}=0.99$, keeping the left/right ratio of the densities below $x_{\rm safe}$, it gives $(c_{\mu_L},c_{\mu_R})=(0.41,0.35)$ at $Q\simeq10$~TeV, and a left-chiral doublet number of $0.59$ instead of $\tfrac12$. The \LePDF\ grid itself stores its endpoint weight at the last $x$ node with equal values for the two helicities at every $Q$, i.e.\ a 50/50 split, which is correct only below the electroweak scale.}
The antiparticle partner columns are identified automatically, at
the time of loading the grid, from whichever pair of columns dominates the grid's own
valence peak, among the electron and muon columns of the \LePDF\ layout; the antiparticle and neutrino columns then follow at fixed offsets in that layout. As a result, Eqs.~\eqref{eq:cond1}--\eqref{eq:cmuLR}
apply to either lepton flavour and either beam charge (for a $\mu^+$ beam, with the roles of the particle and antiparticle columns exchanged).

\section{Resolved-Lepton Beam Remnants in \textsc{Pythia}}
\label{sec:resolved_lepton_pythia}

The modification of \MG\ described above is sufficient to compute a
correct, polarization-resolved cross-section for a hard process, and generate the
corresponding set of parton-level events. However, this is not sufficient to
 generate a complete particle-level event after parton showering and hadronization. A hard process initiated by a quark or gluon drawn from the resolved
lepton leaves behind a coloured beam remnant. The subsequent shower
and hadronization stage still has to build a physically consistent event out of
it. Existing shower generators build coloured remnants for lepton beams only for hadronic content reached through an intermediate photon~\cite{Bierlich:2022pfr,Helenius:2017aqz, Hoeche:2023gme}; none handles a quark or gluon drawn directly from an external lepton PDF.
Fixing the hard-process generator therefore only addresses half of
what a full simulation requires; the remainder is the subject of this
section.

The resolved constituent selected by \MG\ for the hard interaction represents
only part of the incoming beam state; the remaining beam constituents, together with their
 associated momentum, flavour, and colour quantum numbers, must also be represented
consistently in the event record to ensure that the subsequent shower and
hadronization preserve the quantum numbers of the original beam.
We implement this in \Pythia\ through a minimal remnant construction, whose prescription is determined
 by the identity of the resolved constituent: coloured initiators
are accompanied by an explicit companion parton with the appropriate
colour connection, while events with colourless initiators are completed
 using the corresponding QED or electroweak splitting kinematics. The
construction conserves four-momentum, electric charge, lepton and
quark flavour, and QCD colour on an event-by-event basis. Note that the current implementation requires
\texttt{PartonLevel:ISR = off}, \texttt{PartonLevel:MPI = off}, and
\texttt{Check:beams = off}. These settings are applied automatically by our patched \MG--\Pythia\ interface, but must be set by hand when \Pythia\ is run standalone.

\subsection{Coloured constituents}
\label{subsec:coloured_remnants}

The construction of a quark remnant follows directly from the
radiative origin of the coloured component of a lepton. In the
photon-dominated picture, which is the leading mechanism below the electroweak scale (at higher scales $W$ and $Z$ splittings also contribute~\cite{Han:2021kes}; we do not model their flavour correlations), a quark--antiquark pair is produced through
$\gamma^{(*)}\to q\bar q$ following photon emission from the parent
lepton. If the quark, carrying a momentum fraction $x_q$, enters the
hard interaction, the antiquark is retained as its companion and the
parent lepton as the spectator,
\begin{equation}
    \ell \longrightarrow q_{\rm init}
    +\bigl(\bar q_{\rm cmp}+\ell_{\rm rem}\bigr).
\end{equation}
For an antiquark initiator, the charge-conjugate configuration is
used. The companion has the same flavour as the initiator and carries
the opposite electric and colour charges, thereby providing the colour
partner required by the hard-scattering quark.

The companion momentum is correlated with that of the extracted quark
following the companion-quark prescription used for sea quarks in
\textsc{Pythia}~\cite{Sjostrand:2004pf}. The common parent is now a
photon\footnote{In an ordinary hadron, the companion-quark prescription
is built around a gluon parent, since a sea antiquark arises from
$g\to q\bar q$ splitting of a gluon drawn from the proton's own gluon
PDF. For a lepton, the photon plays the role the gluon plays in a
hadron. We therefore adopt the same conditional sampling prescription, replacing the proton's gluon density with the lepton's photon density $f_{\gamma/\ell}$ and using the corresponding photon splitting kernel.}, giving the conditional distribution
\begin{equation}
    f_{\bar q_{\rm cmp}}(x_c;x_q,Q^2)
 =
 {\cal N}\,
 \frac{f_{\gamma/\ell}(x_q+x_c,Q^2)}{x_q+x_c}\,
 P_{\gamma\to q\bar q}
 \left(\frac{x_q}{x_q+x_c}\right),
 \qquad 0\leq x_c\leq1-x_q ,
 \label{eq:lepton_companion}
\end{equation}

where the normalization constant is fixed by
$\int_0^{1-x_q}dx_c\,f_{\bar q_{\rm cmp}}(x_c;x_q,Q^2)=1$. For massless
quarks, $P_{\gamma\to q\bar q}(z)\propto N_c e_q^2[z^2+(1-z)^2]$. Once $x_c$ is sampled, the spectator lepton carries the remaining momentum fraction,
$x_{\ell,\rm rem}=1-x_q-x_c$, so that the three longitudinal momentum fractions sum
to unity.

The photon distribution $f_{\gamma/\ell}(x,Q^2)$ entering
Eq.~\eqref{eq:lepton_companion} is read directly from the \LePDF\ grid
at the same factorization scale $Q$ used for the hard interaction.
Since \Pythia\ and \MG\ do not share memory or process state, this
requires an independent reader on the \Pythia\ side: the relevant grid
file is parsed once, at initialization, into an in-memory table of
$x\,f_\gamma(x,Q)$ values, and $f_{\gamma/\ell}(x,Q^2)$ is subsequently
obtained by bilinear interpolation in $(\ln x,\ln Q)$. If no grid file is supplied for a given beam, this table lookup is replaced by the leading-logarithmic
Weizs\"acker--Williams approximation~\cite{vonWeizsacker:1934nji,Williams:1934ad} for the photon content of a
lepton, $f_\gamma(x,Q)=\frac{\alpha}{2\pi}\,\frac{1+(1-x)^2}{x}\,\ln(Q^2/m_\ell^2)$, evaluated with the appropriate lepton mass; the companion
density of Eq.~\eqref{eq:lepton_companion} is then built from this
approximate, rather than the tabulated, photon flux.

The gluon case requires one additional branching, since the gluon
component is generated through QCD evolution of the radiatively
produced quark sector. We associate a gluon initiator with the minimal
 branching topology
\begin{equation}
    \ell\to\ell+\gamma^{(*)},\qquad
    \gamma^{(*)}\to q\bar q,\qquad
    q\to q'g ,
\end{equation}
together with the charge-conjugate configuration. This topology is
used only to construct the remnant and is not interpreted as a unique
reconstruction of the evolution history encoded in the gluon distribution of \LePDF.

Let the gluon carry a momentum fraction $x_g$ and let $z$ denote the
fraction of the parent-quark momentum retained by the daughter quark.
The $q\to q'g$ branching then gives $x_{q'}=z\,x_q^{\rm par}$ and
$x_g=(1-z)x_q^{\rm par}$, or $x_q^{\rm par}=x_g/(1-z)$. Requiring the
reconstructed parent quark to fit within the incoming beam momentum
restricts the sampling to $0\leq z\leq1-x_g$. The momentum sharing is
weighted by the leading-order kernel
\begin{equation}
     P_{q\to qg}(z)
    =C_F\frac{1+z^2}{1-z}.
\end{equation}
We sample $z$ from this splitting kernel alone, without weighting by the parent-quark density $f_q(x_g/(1-z),Q)$; this is part of the minimal-model choice discussed in \autoref{subsec:limitations_resolved_lepton}.

The reconstructed parent quark is then associated with the splitting
$\gamma^{(*)}\to q_{\rm par}\bar q_{\rm cmp}$. If the companion carries
a fraction $x_c$, the parent photon carries $x_\gamma=x_q^{\rm
par}+x_c$, and its momentum is sampled from
\begin{equation}
 f_{\bar q_{\rm cmp}}(x_c;x_q^{\rm par},Q^2)
 =
 {\cal N}\,
 \frac{f_{\gamma/\ell}(x_q^{\rm par}+x_c,Q^2)}
      {x_q^{\rm par}+x_c}\,
 P_{\gamma\to q\bar q}
 \left(
   \frac{x_q^{\rm par}}
        {x_q^{\rm par}+x_c}
 \right),
 \qquad
 0\leq x_c\leq1-x_q^{\rm par},
 \label{eq:gluon_companion_distribution}
\end{equation}
with ${\cal N}$ fixed by requiring unit normalization over this interval, and
$f_{\gamma/\ell}$ obtained exactly as described above. Since the
flavour of the underlying $q\bar q$ pair is not determined by the
gluon, it is selected with relative weight $w_q\propto N_c e_q^2$
among the flavours $u,d,s,c,b$, neglecting quark masses. The daughter quark and companion
antiquark then carry the same flavour.

The resulting remnant is
\begin{equation}
    \ell\longrightarrow g_{\rm init}
    +\bigl(q'_{\rm rem}+\bar q_{\rm cmp}+\ell_{\rm rem}\bigr),
    \qquad
    x_g+x_{q'}+x_c+x_{\ell,\rm rem}=1 ,
    \label{eq:gluon_remnant}
\end{equation}

where $q'_{\rm rem}$ is the quark resulting from the $q\to qg$ branching and
$\bar q_{\rm cmp}$ is the companion antiquark from the preceding photon
splitting. The spectator lepton carries
$x_{\ell,\rm rem}=1-x_q^{\rm par}-x_c$. The colour flow follows
directly from the branching topology: $q'_{\rm rem}$ carries the anticolour tag of the extracted gluon as its colour, and $\bar q_{\rm cmp}$ carries the gluon's colour tag as its anticolour, so that the complete initiator--remnant system is a colour singlet.

\subsection{Colourless constituents}
\label{subsec:colourless_remnants}

When the beam lepton itself enters the hard process, the momentum it has lost is assigned to a collinear photon.
A photon initiator
corresponds to the elementary branching $\ell\to\ell\gamma$; the
parent lepton is therefore retained as the spectator and carries the
remaining momentum, $x_{\ell,\rm rem}=1-x_\gamma$. The same
prescription applies to a neutral-current $Z$ or a Higgs initiator, with the
parent charged lepton providing the spectator.

Charged-current radiation requires the corresponding electroweak
change of the lepton flavour state. For a muon beam, for example,
\begin{equation}
    \mu^-\to\nu_\mu W^-,
    \qquad
    \mu^+\to\bar\nu_\mu W^+ .
    \label{eq:charged_current_remnant}
\end{equation}

Consequently, a $W^\mp$ initiator whose charge matches this
single-splitting relation is accompanied by the corresponding neutrino
or antineutrino spectator, rather than by the original charged lepton.

A $W$ initiator of the opposite charge cannot arise from
Eq.~\eqref{eq:charged_current_remnant}, since that splitting
conserves electric charge and can only produce a $W$ of one specific
sign for a given beam lepton. Within our remnant prescription, such a $W$ instead originates from
neutral gauge-boson splitting into a $W$ pair,
$\ell\to\ell\,\gamma^{(*)}/Z^{(*)}\to\ell\,W^+W^-$, in which the struck $W$ is
accompanied by a companion $W$ of the opposite charge rather than by a neutrino, while the parent lepton remains as the spectator. We identify which
origin applies by comparing the sign of the struck $W$ to the sign of
the beam lepton: agreement selects the single-splitting neutrino
remnant of Eq.~\eqref{eq:charged_current_remnant}, disagreement selects
the pair-production companion, with $x_c$ sampled from the same
companion density as Eq.~\eqref{eq:lepton_companion}.
The remnant content assigned in the disagreeing case is fixed by charge and lepton-number conservation; it is the same for $\gamma/Z\to W^+W^-$ splitting and for the sequential chain $\mu^-\to\nu_\mu W^-\to(\mu^-W^+)W^-$. Its momentum sharing, taken from the companion density, is a modelling choice. The companion $W$ must receive its physical
mass and still move along its beam. We therefore draw $x_c$ only above
$m_W^{\rm max}/(2E_{\rm beam})$, where $m_W^{\rm max}$ is the largest $W$
mass allowed below.

A neutrino initiator is completed according to the splitting that
can produce it. The beam lepton's own charged-current partner
($\nu_\mu$ in a $\mu^-$ beam, $\bar\nu_\mu$ in a $\mu^+$ beam) comes from
Eq.~\eqref{eq:charged_current_remnant}: its remnant is a $W$ with the
beam's charge, carrying the momentum fraction $1-x_\nu$. Any other
neutrino (another flavour, or $\bar\nu_\mu$ in a $\mu^-$ beam) can only
come from $Z^{(*)}\to\nu\bar\nu$. Its remnant is the partner
antineutrino plus the beam lepton, as in
Eq.~\eqref{eq:secondary_lepton_remnant}, with the partner's momentum
fraction drawn from Eq.~\eqref{eq:lepton_companion} as an approximation
to the $Z$-splitting density.

\LePDF\  evolution may also generate charged leptons other than the
beam lepton itself (another flavour, or the beam flavour with the
opposite charge) through photon conversion,
$\gamma^{(*)}\to\ell'^-\ell'^+$. If one member of the pair enters the
hard interaction, the oppositely charged lepton is retained as its
companion, while the original beam lepton remains as the spectator:
\begin{equation}
    \ell\longrightarrow
    \ell'_{\rm init}
    +\bigl(\bar\ell'_{\rm cmp}+\ell_{\rm rem}\bigr).
    \label{eq:secondary_lepton_remnant}
\end{equation}

The companion momentum is sampled using the same prescription as for
the $\gamma\to q\bar q$ case, with the $\gamma\to\ell'^-\ell'^+$
splitting kernel replacing the corresponding quark kernel. In the
massless limit, its momentum dependence is
$P_{\gamma\to\ell'^-\ell'^+}(z)\propto z^2+(1-z)^2$.

\paragraph{Massive remnants.} Every remnant is first built massless
and moving exactly along its beam: the momentum $p_{\rm beam}-p_{\rm init}$
is shared among the remnant particles according to their momentum
fractions. This is adequate for photons, neutrinos and quarks, but a
charged lepton must carry its physical mass $m_\ell$, and a $W$ needs its
physical mass before it can decay. We draw
this mass from the $W$ Breit--Wigner distribution within
$|m-m_W|<15\,\Gamma_W$, the default window of \MG.

Giving a remnant a mass costs energy, which has to come from elsewhere in
the event while the total four-momentum stays fixed. We keep every remnant
particle's share $z_i$ of its beam's $E+|p_z|$ unchanged and all transverse
momenta at zero. The remnant of one beam, with particles of masses $m_i$,
then has the invariant mass
\begin{equation}
    M^2=\sum_i \frac{m_i^2}{z_i},
    \label{eq:remnant_group_mass}
\end{equation}
so $M=m_W$ when the $W$ is the only remnant particle. The energy for this
mass is taken in one of three ways, tried in order:
\begin{enumerate}
\item from the remnant of the other beam, by exchanging longitudinal
momentum between the two remnants, as \Pythia\ already does for massive
remnants of ordinary lepton beams. The hard-scattering system is not
touched.
\item if the other remnant has too little energy, from the rest of the
event, which is boosted as a whole along the beam axis. This leaves
$\hat s$, every transverse momentum and every angle within the hard
system unchanged; only rapidities shift, typically by $10^{-3}$.
\item if neither works, the event is discarded. This happens when
$\sqrt{\hat s}$ lies within about $m_W$ of $\sqrt s$, where no physical
$W$ fits.
\end{enumerate}
For $\nu_\mu$-initiated processes with a valence-like lepton in the other
beam, option~2 is needed in 2--3\% of the events and 0.3--0.6\% are
discarded. When both initiators are sea-like, as in
$\nu_\mu\bar\nu_\mu$ fusion, practically no event needs options 2 or 3.
Cross-sections after showering should be normalized to the accepted
events.

The $W$ is then decayed with \Pythia's standard resonance decay. Its decay
products hadronize normally but are not showered, because the remnants
are built after the parton shower has run. The same procedure gives every
remnant lepton its mass $m_\ell$, so its energy, momentum and mass are
exactly consistent and energy is conserved exactly. This moves the
lepton's momentum by only $\mathcal{O}(m_\ell^2/E_\ell)$.

\subsection{Scope of the remnant prescription}
\label{subsec:limitations_resolved_lepton}

The above construction is an
exclusive model for the beam remnant rather than a reconstruction of
the complete perturbative history contained in the \LePDF. The latter
is obtained from coupled QED, electroweak, and QCD evolution and
consequently contains contributions from multiple possible branching
sequences. A constituent of a given species and momentum fraction
therefore does not correspond to a unique microscopic history. This is
true for the gluon topology introduced above, which should be regarded
as the minimal configuration needed to provide a physically consistent
colour and momentum completion of the event, and equally true for a
same-charge $W$ initiator, which the prescription always attributes to
the single-splitting origin of Eq.~\eqref{eq:charged_current_remnant}
even though a photon-splitting origin is not excluded.

A fully exclusive treatment would require backward evolution from the
hard scale through the complete Standard Model partonic content of the
lepton, together with the recoil and accompanying states generated at
each branching. Such a construction is beyond the scope of the present
implementation. In addition, the construction is used with initial-state radiation and multiparton interactions switched off, assigns no primordial transverse momentum (all remnants are exactly collinear with the beam), attributes all quark and gluon content to photon splitting, and samples the gluon momentum sharing from the splitting kernel alone. This last choice favours a larger parent-quark momentum, but only reshuffles momentum among the forward remnants, which stay collinear with the beam; the hard process and the cross-section are unchanged. Instead, we associate each resolved constituent with
the minimal spectator and, where necessary, companion states described
above. This procedure preserves four-momentum, electric charge,
flavour, and QCD colour on an event-by-event basis while retaining the
physically motivated momentum correlations implied by the branching
structure.

Because every remnant is exactly collinear with the beam, the
transverse momentum of the splitting itself is missing. A real
$\ell\to\ell V$ splitting gives the remnant a transverse momentum of order
$m_V\sqrt{1-x}$ for $V=W,Z$ (logarithmically distributed for a photon),
balanced by the hard system. Here, the spectator lepton of a photon- or
$Z$-initiated process stays exactly on the beam axis and can never reach a
forward muon detector. The $W$ remnant of a $\nu_\mu$-initiated process
does produce visible particles, through its decay: in about 15--20\% of
such events its decay products carry more than 20~GeV of transverse
momentum into $|\eta|<2.44$. Their angular distribution, however, lacks
the splitting transverse momentum, which is of comparable size.

The prescription is therefore expected to be most robust for
observables dominated by the hard interaction, for which the detailed
structure of the forward remnant is not the primary source of
sensitivity. Predictions that depend directly on the multiplicity,
kinematics, or correlations of spectator and companion particles
should instead be regarded as remnant-model dependent. Within these
limitations, the implementation provides a practical bridge between
the inclusive resolved-lepton description used in the hard process and
the exclusive event record required by \textsc{Pythia}.

\section{Validation and numerical results}
\label{sec:validation}

In this section, we validate our \LePDF\ fold against the EVA implemented natively in \MG\ through \texttt{pdlabel=eva}~\cite{Ruiz:2021tdt}. We consider the complete set of neutral and singly-charged two-body final states accessible at a $\sqrt s=10$~TeV
$\mu^+\mu^-$ collider, including $\gamma\gamma$, $\gamma Z$, $ZZ$, $W^+W^-$, $\gamma h$, $Zh$, $hh$, $W^+h$, and $\gamma W^+$/$ZW^+$. Throughout the diboson production study, we use $\mu_F=\mu_R=\sqrt{\hat s}$ as the central scale and vary the
scales by factors of $0.5$--$2$ around this
choice to estimate the scale dependence. We also impose rapidity cuts $|y_1|<2$, $|y_2|<2$ on the two final-state particles. For all diboson final states except $W^+h$ we impose
a common mass cut $m_{12}>300$~GeV, chosen to sit safely above every threshold in that group (maximally $2m_h\simeq250$~GeV for $hh$), whereas for
$W^+h$ we instead use $m_{Wh}>500$~GeV, to match and compare against the published rates from Ref.~\cite{Marzocca:2024ica}. We also investigate the QCD partonic content of the muon by computing the QCD dijet production processes using \LePDF. For these computations, we use $\mu_F=\mu_R=\sqrt{\hat{s}}/2$ and impose the additional
kinematic cuts described in \autoref{sec:val-qcd}, matching the setup of Ref.~\cite{Bella:2026erz}.

Wherever applicable, for each diboson final state we compare three calculations: our \LePDF-based result; the corresponding EVA fusion channel(s); and a fixed-order (FO) reference calculation for final states receiving appreciable contributions from direct $\mu^+\mu^-$ annihilation ($\gamma\gamma$, $\gamma Z$, $ZZ$, $W^+W^-$, and $Zh$). The FO calculation uses the complete tree-level matrix element for point-like $\mu^+\mu^-$ beams at the nominal collider energy, $\sqrt{\hat{s}}=\sqrt{s}=10$~TeV, without convolution with lepton PDFs. This FO result is not a folded prediction and is not directly commensurate with the corresponding integrated LePDF channel (it corresponds to a single partonic energy rather than an integral over the LePDF valence-peak spectrum above the $300$~GeV floor); we quote it only as a reference, reporting it in the $\mu^+\mu^-$ row of each table, under the EVA column,
labelled ``(no PDF)''. The native EVA implementation itself has no fermion PDF and therefore no analogue for any direct-annihilation channel, nor for the
charged-current $\nu_\mu\mu^\pm$ contribution present in $W^+h$, $\gamma W^+$, and $ZW^+$ production.

\begin{figure}[h]
\centering
\includegraphics[width=0.48\textwidth]{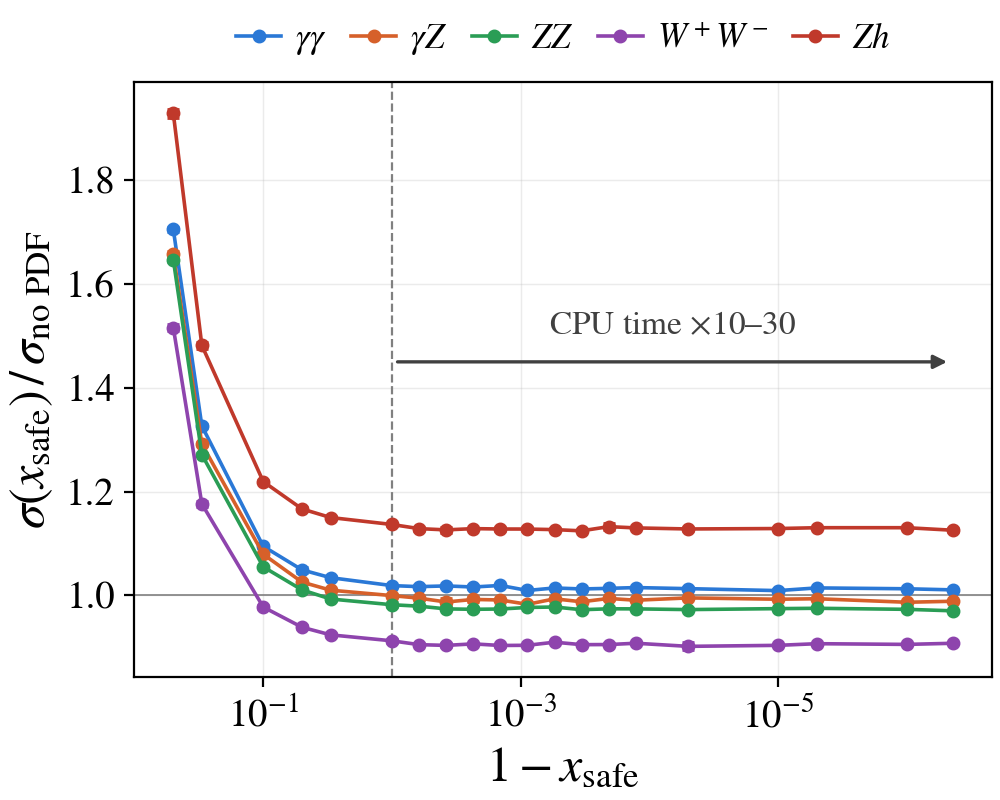}
\includegraphics[width=0.48\textwidth]{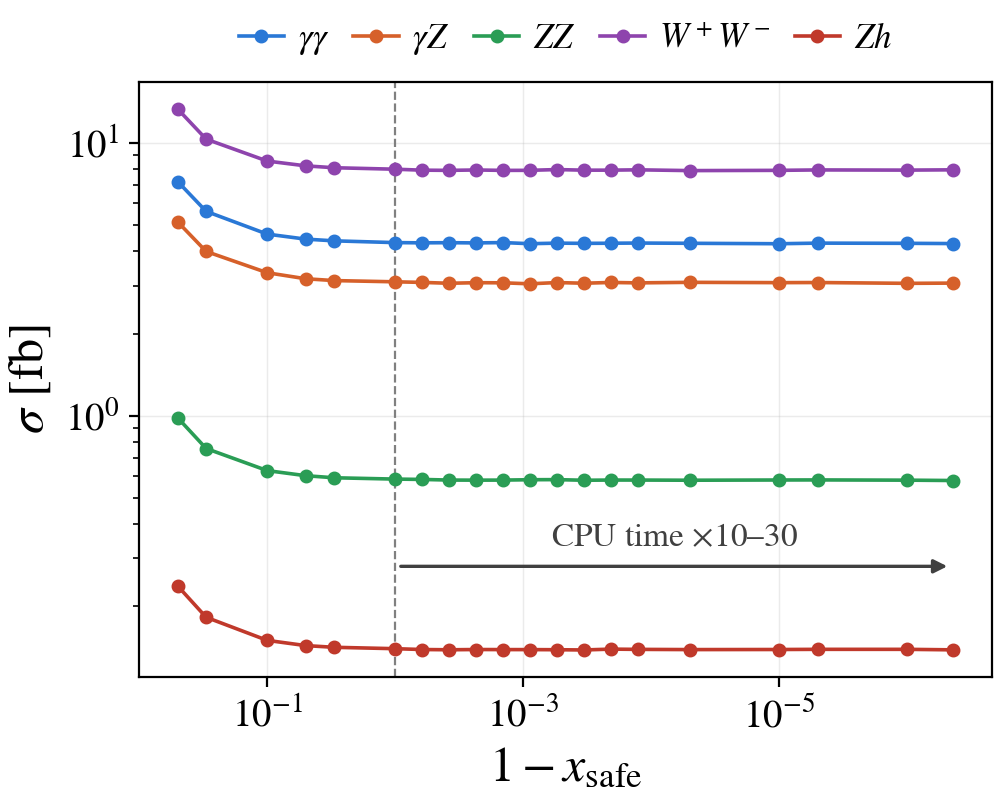}

\caption{Dependence of the valence $\mu^-\mu^+$ annihilation cross-section on the cutoff $x_{\rm safe}$ of Eq.~\eqref{eq:split}, with the endpoint weights of Eq.~\eqref{eq:cmuLR}, at $\sqrt s=10$~TeV, for the five neutral final states, normalized to the cross-section without PDFs (left) and absolute cross-sections (right). The dashed line marks $x_{\rm safe}=0.99$, used throughout \autoref{sec:val-pairs}. The arrow indicates the growth of the CPU time needed to generate a fixed number of events.}
\label{fig:xsafe_scan}
\end{figure}

Before presenting these comparisons, we fix the cutoff $x_{\rm safe}$ introduced in \autoref{sec:elastic}. Since the endpoint prescription modifies only the valence lepton distributions, it affects only the $\mu^+\mu^-$- and $\nu_\mu\mu^\pm$-initiated annihilation channels, not the VBF ones. We therefore compute the direct $\mu^-\mu^+$ cross-section of the five neutral final states considered above, using the setup of \autoref{sec:validation} and varying only $x_{\rm safe}$, from $0.5$ to $1-4.4\times10^{-7}$ (\autoref{fig:xsafe_scan}). The upper end is the last grid node below $x=1$. Beyond it, the truncated integrals $N_h$ of Eqs.~\eqref{eq:cond1}--\eqref{eq:cond2} would include the grid's interpolation towards the value stored at $x=1$, which carries neither the correct number of unradiated muons nor their helicity split (\autoref{sec:elastic}).

For $10^{-2}\gtrsim1-x_{\rm safe}\gtrsim4.4\times10^{-7}$, every cross-section is independent of $x_{\rm safe}$ to within $1\%$. This is expected: moving $x_{\rm safe}$ shifts muon number between the grid density below it and the top-hat $b(x)$ above it, and Eq.~\eqref{eq:cmuLR} adjusts $c_{\mu_{L,R}}$ so that the total of each chirality is unchanged. Only the distribution of this number within $[x_{\rm safe},1]$ changes, and the cross-section is insensitive to it while the interval is narrow. Towards smaller $x_{\rm safe}$, the cross-section rises, since $b(x)$ then moves muon number to lower $x$, where the annihilation cross-section, scaling as $1/\hat s$, is larger. Towards larger $x_{\rm safe}$, the result is unchanged, but the event generation becomes more expensive, since the top-hat becomes a narrow, tall peak that the phase-space integration needs more iterations to map. The CPU time needed for a fixed number of events grows by a factor of $10$--$30$ between $1-x_{\rm safe}=10^{-2}$ and $4.4\times10^{-7}$, and at $4.4\times10^{-7}$ the unweighting no longer delivers the requested number of events in three of the five channels. We therefore use $x_{\rm safe}=0.99$, at the low-$x$ end of the plateau, for computational convenience.\footnote{At $x_{\rm safe}=0.99$ the cross-sections lie $0.5$--$0.8\%$ above the median of the plateau.}

At $x_{\rm safe}=0.99$, the ratios of the \LePDF-folded cross-sections to the cross-sections without PDFs are $1.01$ ($\gamma\gamma$), $1.00$ ($\gamma Z$), $0.97$ ($ZZ$), $0.91$ ($W^+W^-$) and $1.14$ ($Zh$).  The lower partonic centre-of-mass energies sampled by the \LePDF\ convolution generally enhance the rates relative to the fixed-energy FO predictions. This enhancement is particularly pronounced for the predominantly central, $s$-channel $Zh$ process, for which a larger fraction of the folded events passes the $|y|<2$ acceptance cuts. The $W^+W^-$ channel behaves differently: charged-current radiation converts part of the left-handed muon flux into muon neutrinos, reducing the net left-handed muon content to $0.45$ at $Q\simeq10$~TeV, compared with its initial value of $\tfrac12$. This depletion suppresses $W^+W^-$ production most strongly, since this channel is dominated by the left-handed initial-state contribution.

\subsection{Boson-pair production: comparison with the Effective Vector Boson Approximation}
\label{sec:val-pairs}

The following subsections compare \LePDF\ and EVA predictions channel by channel. Before discussing the individual final states, we summarize the features common to these comparisons, since the same physics underlies each of them. Across all the VBF channels considered, the integrated EVA cross-sections are larger than their \LePDF\ counterparts, with integrated EVA/\LePDF\ ratios typically ranging from approximately $1.1$ to $1.6$. Two mechanisms, both discussed in the original \LePDF\ study~\cite{Garosi:2023bvq}, account for the main trends. First, the EVA implementation of
\MG~\cite{Ruiz:2021tdt} uses the leading-order fluxes in the limit
$Q\gg m_V$, whereas \LePDF\ retains the finite vector-boson mass dependence in the evolution. This matters most at partonic energies of a few hundred GeV, where the finite-mass corrections change the $W^+W^-$
luminosities by up to $\mathcal{O}(1)$ ~\cite{Garosi:2023bvq}. Second, the LO EVA treatment misses the $V\to VV$
splitting contributions and their associated virtual corrections, which enter at higher order in the electroweak evolution. These contributions generate Sudakov double logarithms and become increasingly important as the factorization scale increases. Their impact is particularly pronounced for transverse gauge-boson distributions, as illustrated in Ref. ~\cite{Garosi:2023bvq}. The first
effect dominates near threshold and the second at large invariant mass,
so the ratio need not be monotonic in $m_{12}$. Which one wins depends on
the helicities of the fusing bosons: in $W^+W^-$ fusion the ratio is about
$1.12$ for $hh$, which is produced predominantly through longitudinal $W$s, and about $1.5$
for $\gamma\gamma$, $\gamma Z$ and $ZZ$, produced mostly by transverse
ones. We use these considerations to interpret the trends observed in the
following subsections.

\subsubsection{$\gamma\gamma$ production}
\label{sec:val-aa}

\begin{figure}[h]
  \centering
  \includegraphics[width=0.48\textwidth]{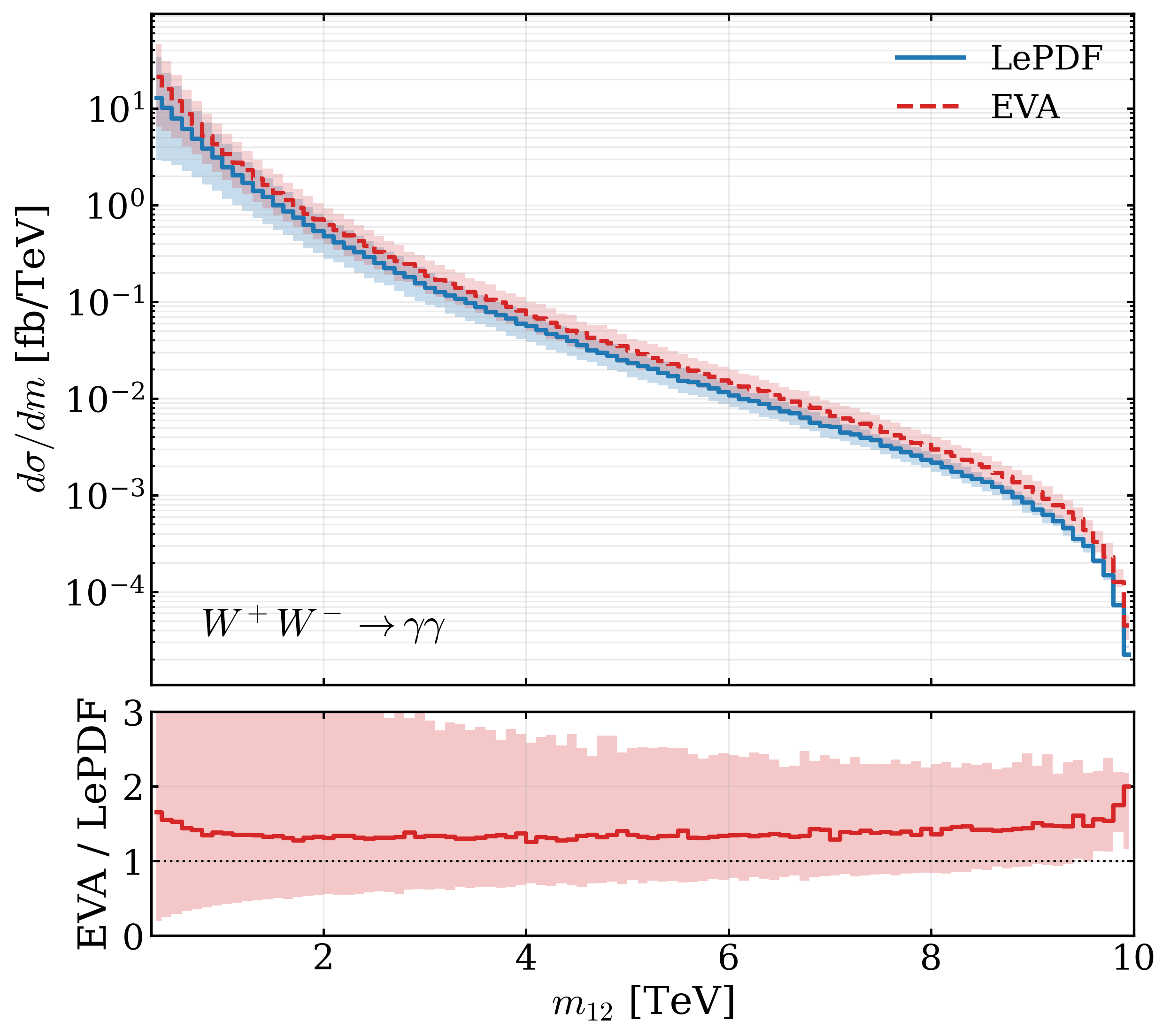}
  \includegraphics[width=0.48\textwidth]{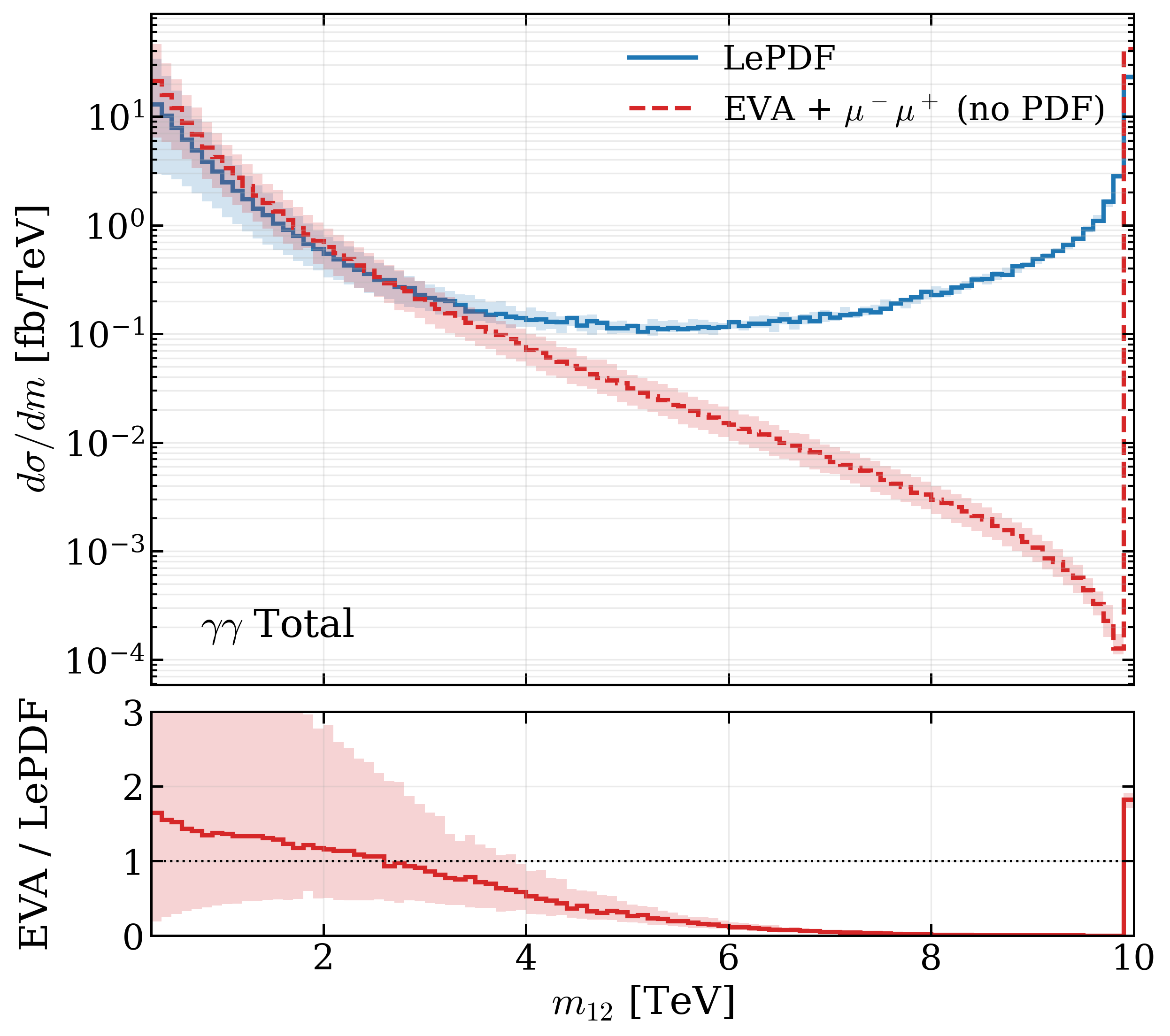}
  \caption{$d\sigma/dm_{\gamma\gamma}$ for $\mu^+\mu^-\to\gamma\gamma$ at
  10~TeV: $W^+W^-$ fusion (left) and total (right), \LePDF\ (blue) vs.\ EVA (red). In the final bin, the no-PDF cross-section is added. The band corresponds to scale factor variation in [0.5, 2]. EVA/\LePDF\ ratio panels are underneath.}
  \label{fig:val-aa}
\end{figure}

Photon pair production receives contributions mainly from $W^+W^-$ fusion, which can be computed using both \LePDF\ and EVA, and from direct annihilation through $t$- and $u$-channel muon exchange, dominantly from $\mu^+\mu^-$, with a smaller contribution from sea-level leptons ($e^+e^-/\tau^+\tau^-$) and quarks ($q\bar q$) resolved by \LePDF's DGLAP evolution.\footnote{Note that these direct channels do not have any implementation in EVA.}
The $\gamma\gamma$ production cross-section is summarized in \autoref{tab:val-aa}, and the differential cross-section $d\sigma/dm$ via $W^+W^-$ fusion is shown in the left panel of \autoref{fig:val-aa}, while the total differential cross-section is shown in the right panel of the same figure. The EVA/\LePDF\ ratio for $W^+W^-$ fusion stays above unity, as discussed above, and is nearly flat over most of the middle spectrum. In the total distribution comparison for the EVA result, the cross-section due to $\mu^+\mu^-$ with no PDF is added in the last bin.
The \LePDF-folded direct-annihilation rate, $4.29$~fb, lies slightly above the FO no-PDF value of $4.23$~fb. Initial-state radiation lowers $\hat s$, where the cross-section is larger, while $W$ emission turns part of the left-handed muon into $\nu_\mu$ (\autoref{sec:validation}). Since the hard $\mu^+\mu^-\to\gamma\gamma$ cross-section is insensitive to the initial muon chirality in the massless limit, the left- and right-handed contributions are affected equally at the hard-scattering level. The enhancement from the lower partonic energies therefore slightly outweighs the depletion of the left-handed muon flux.

\begin{table}[htbp]
  \renewcommand{\arraystretch}{1.2}
  \centering
  \begin{tabular}{lccc}
    \hline
    Channel & $\sigma$ (\LePDF) [fb] & $\sigma$ (EVA) [fb] & Ratio (EVA/\LePDF) \\
    \hline
    $W^+W^-$ fusion       & $6.64^{+6.98}_{-4.13}$        & $9.76^{+7.99}_{-5.47}$ & 1.47 \\
    $\mu^+\mu^-$          & $4.29^{+0.09}_{-0.03}$        & $4.23$ (no PDF)        & --- \\
    $e^+e^-,\ \tau^+\tau^-$ & $13^{+6}_{-4}\times 10^{-4}$ & ---                   & --- \\
    $q\bar q$             & $16^{+9}_{-6}\times 10^{-5}$ & ---                  & --- \\
    \hline
    Total                 & $10.93^{+7.07}_{-4.16}$        & $13.99^{+7.99}_{-5.47}$ & 1.28 \\
    \hline
  \end{tabular}
  \caption{$\gamma\gamma$ production cross-sections at a 10~TeV $\mu^+\mu^-$ collider,
  \LePDF\  vs.\ EVA. The EVA total is the sum of the $W^+W^-$-fusion prediction and the point-like $\mu^+\mu^-$ (labelled ``no PDF''), shown for reference only; the ratio is meaningful for the fusion row. Central values are at $\mu_F=\sqrt{\hat s}$, uncertainties correspond to scale variations by factors of $0.5$--$2$.}
  \label{tab:val-aa}
\end{table}

\subsubsection{$\gamma Z$ production}
\label{sec:val-az}

\begin{figure}[h!]
  \centering
  \includegraphics[width=0.48\textwidth]{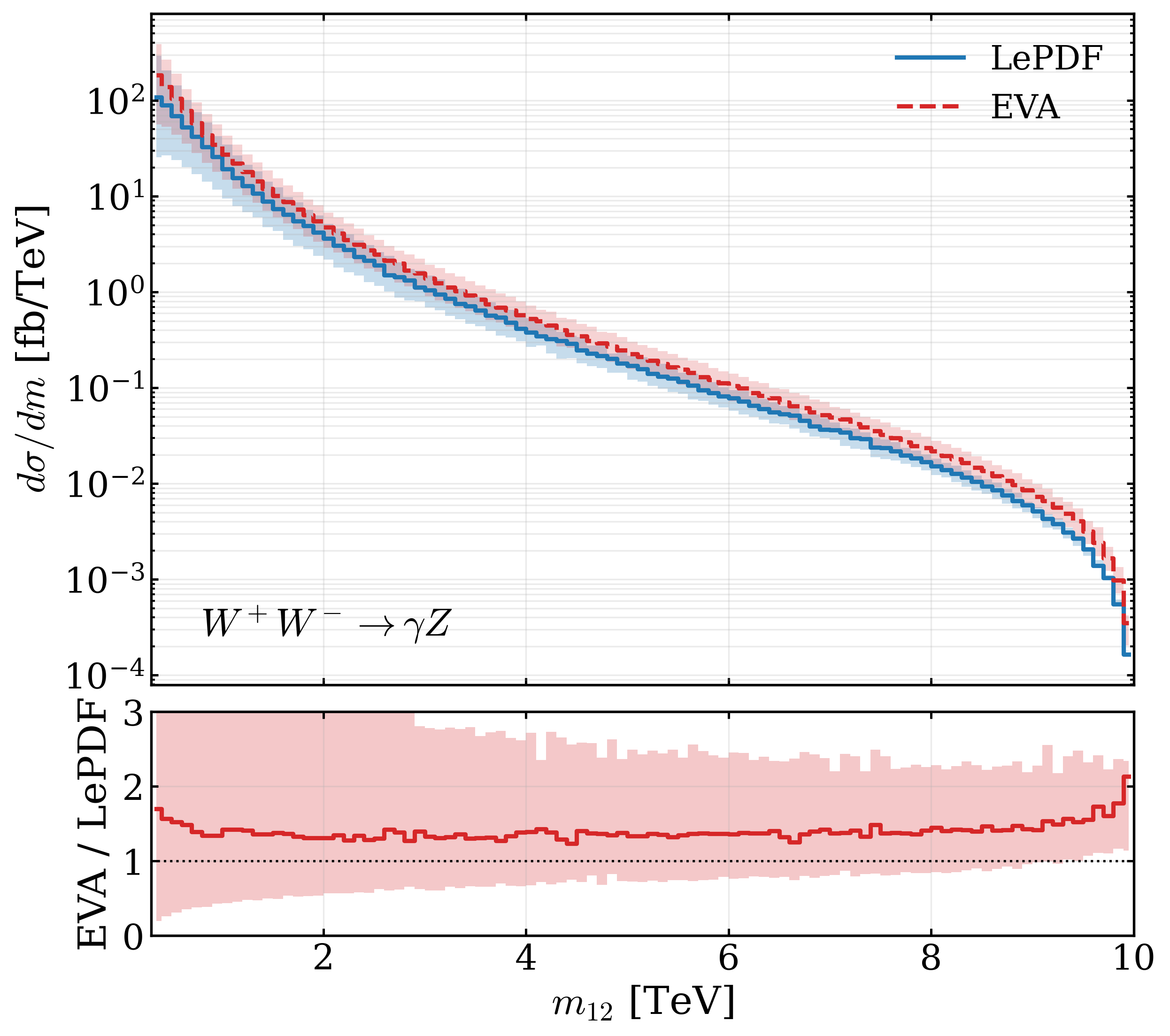}
  \includegraphics[width=0.48\textwidth]{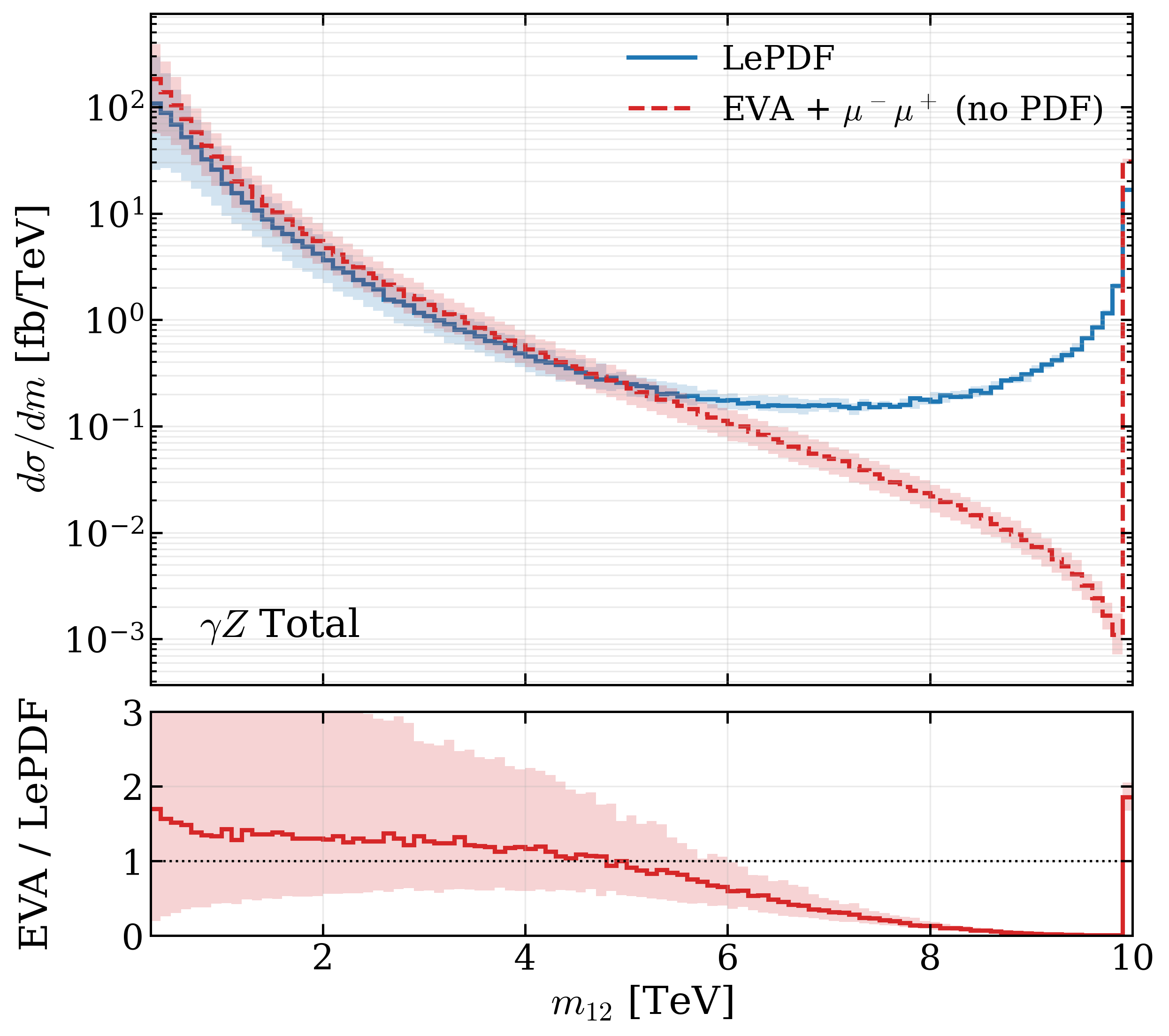}
  \caption{$d\sigma/dm_{\gamma Z}$ for $\mu^+\mu^-\to\gamma Z$ at 10~TeV: $W^+W^-$ fusion (left) and total (right), \LePDF\ (blue) vs.\ EVA (red), similar to \autoref{fig:val-aa}.}
  \label{fig:val-az}
\end{figure}

$\gamma Z$ has the same production channels as $\gamma\gamma$. The corresponding production cross-section and differential distribution are given in \autoref{tab:val-az} and \autoref{fig:val-az}. The EVA/\LePDF\  ratio sits in a similar range to $\gamma\gamma$. Its direct-annihilation rate, $3.10$~fb, equals the no-PDF value. Unlike $\gamma\gamma$ production, the $\gamma Z$ hard process has a mild sensitivity to the initial muon chirality because the $Z$ couples more strongly to left-handed than to right-handed muons. Consequently, the depletion of the left-handed muon flux due to charged-current radiation has a larger impact on this channel. This reduction is approximately compensated by the enhancement associated with the lower partonic centre-of-mass energies, leaving the central direct-annihilation rate close to its no-PDF value.

\begin{table}[h]
\renewcommand{\arraystretch}{1.1}
  \centering
  \begin{tabular}{lccc}
    \hline
    Channel & $\sigma$ (\LePDF) [fb] & $\sigma$ (EVA) [fb] & Ratio (EVA/\LePDF) \\
    \hline
    $W^+W^-$ fusion       & $54.8^{+54.8}_{-33.7}$        & $81.9^{+64.7}_{-45.8}$ & 1.49 \\
    $\mu^+\mu^-$          & $3.10^{+0.05}_{-0.07}$        & $3.10$ (no PDF)        & --- \\
    $e^+e^-,\ \tau^+\tau^-$ & $13^{+6}_{-4}\times 10^{-4}$ & ---                   & --- \\
    $q\bar q$             & $48^{+35}_{-20}\times 10^{-5}$ & ---                  & --- \\
    \hline
    Total                 & $57.90^{+54.9}_{-33.8}$        & $85^{+64.7}_{-45.8}$ & 1.47 \\
    \hline
  \end{tabular}
  \caption{$\gamma Z$ cross-sections at a 10~TeV $\mu^+\mu^-$ collider,
  \LePDF\  vs.\ EVA. Central values are at $\mu_F=\sqrt{\hat s}$, uncertainties correspond to scale variations by factors of $0.5$--$2$.}
  \label{tab:val-az}
\end{table}

\subsubsection{$ZZ$ production}
\label{sec:val-zz}

\begin{figure}[h!]
  \centering
  \includegraphics[width=0.48\textwidth]{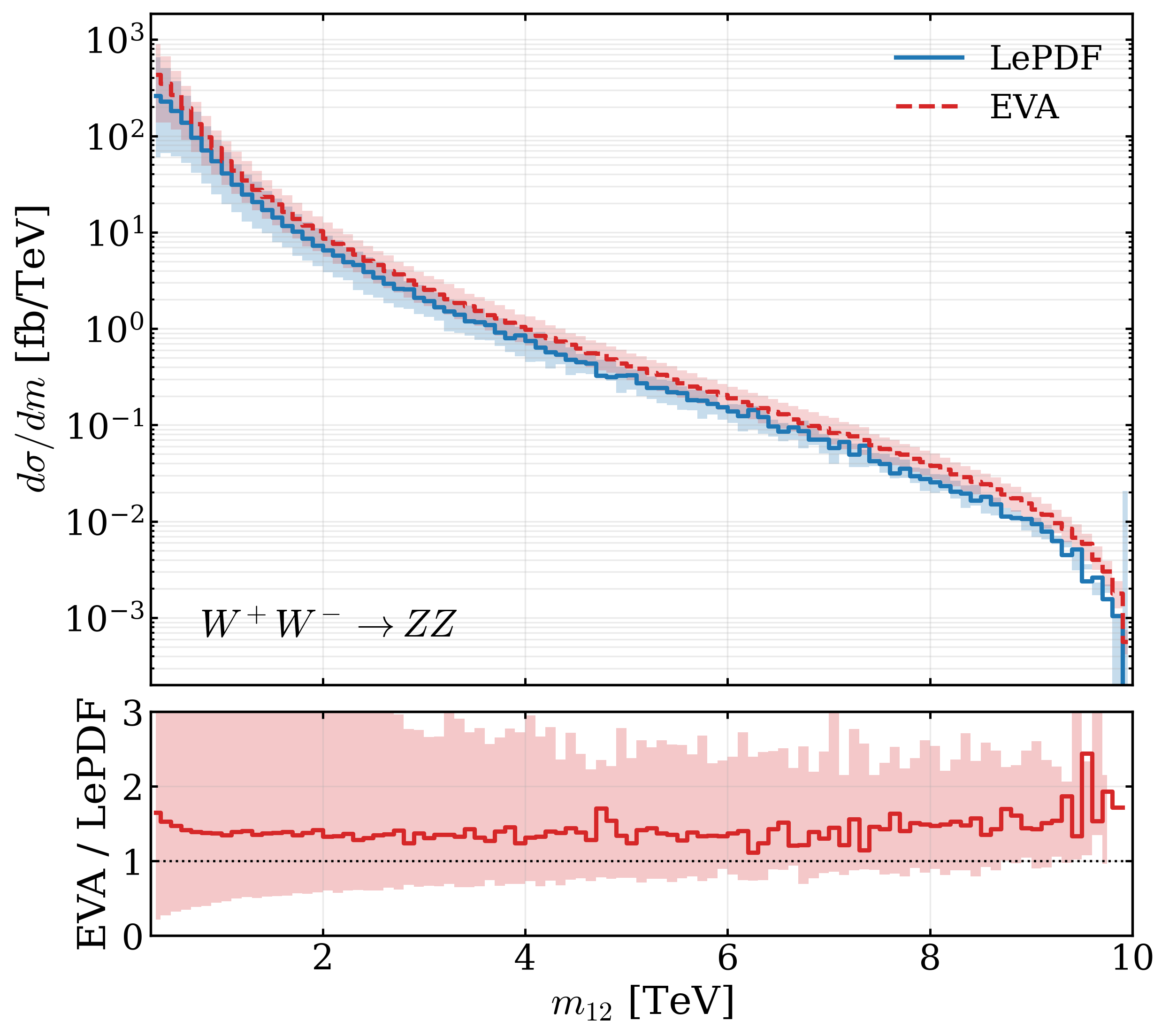}
  \includegraphics[width=0.48\textwidth]{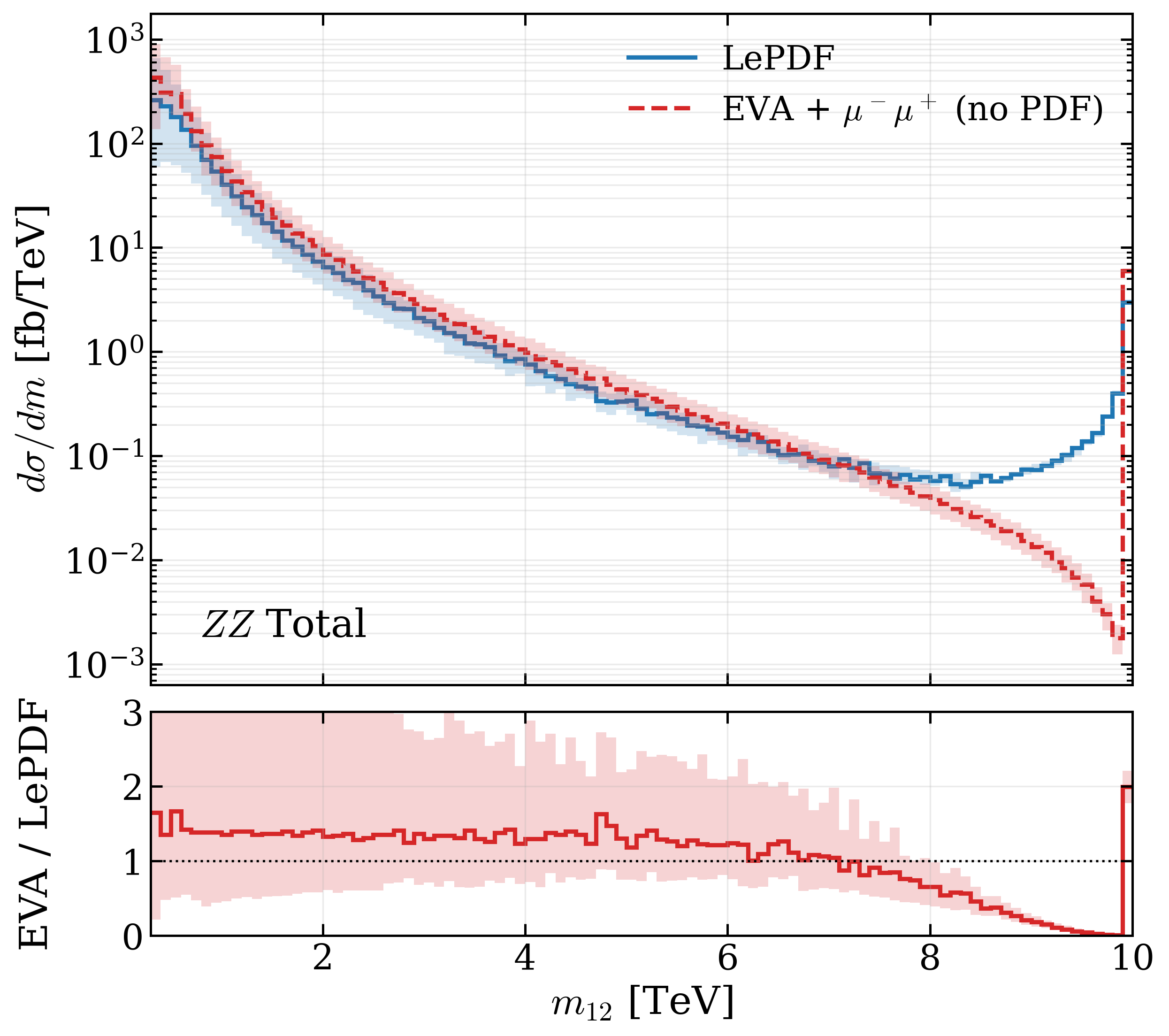}\\
  \caption{$d\sigma/dm_{ZZ}$ for $\mu^+\mu^-\to ZZ$ at 10~TeV: $W^+W^-$ fusion (left) and total (right), \LePDF\ (blue) vs.\ EVA (red), similar to \autoref{fig:val-aa}.}
  \label{fig:val-zz}
\end{figure}

$ ZZ$ production also has the same production channels as the previous two, as well as a small contribution from the $\nu_\mu \bar{\nu}_\mu$-initiated channel through the neutrino content of the muon~\cite{Capdevilla:2024ydp}, and the corresponding production cross-sections are given in \autoref{tab:val-zz}. The differential cross-section distributions similar to previous results are given in \autoref{fig:val-zz}. The direct-annihilation rate, $0.58$~fb, lies below the no-PDF value of $0.595$~fb, since $ZZ$ is produced mostly from left-handed muons (about $70\%$ of $\hat\sigma$), which $W$ emission depletes.

\begin{table}[h]
\renewcommand{\arraystretch}{1.1}
  \centering
  \begin{tabular}{lccc}
    \hline
    Channel & $\sigma$ (\LePDF) [fb] & $\sigma$ (EVA) [fb] & Ratio (EVA/\LePDF) \\
    \hline
    $W^+W^-$ fusion       & $127.2^{+128}_{-80}$            & $188.7^{+149}_{-104}$ & 1.48 \\
    $\mu^+\mu^-$          & $0.58^{+0.02}_{-0.02}$     & $0.595$ (no PDF)    & --- \\
    $\nu_\mu\bar\nu_\mu$ & $75^{+62}_{-38}\times 10^{-3}$ & ---     & --- \\
    $e^+e^-,\ \tau^+\tau^-$ & $31^{+16}_{-11}\times 10^{-5}$ & ---            & --- \\
    $q\bar q$             & $64^{+62}_{-31}\times 10^{-5}$ & ---              & --- \\
    \hline
    Total                 & $127.9^{+128}_{-80}$            & $189^{+149}_{-104}$ & 1.48 \\
    \hline
  \end{tabular}
  \caption{$ZZ$ cross-sections at a 10~TeV $\mu^+\mu^-$ collider, \LePDF\
  vs.\ EVA, similar to \autoref{tab:val-aa}.}
  \label{tab:val-zz}
\end{table}

\subsubsection{$W^+W^-$ production}
\label{sec:val-ww}

\begin{figure}[htbp]
  \centering
  \includegraphics[width=0.45\textwidth]{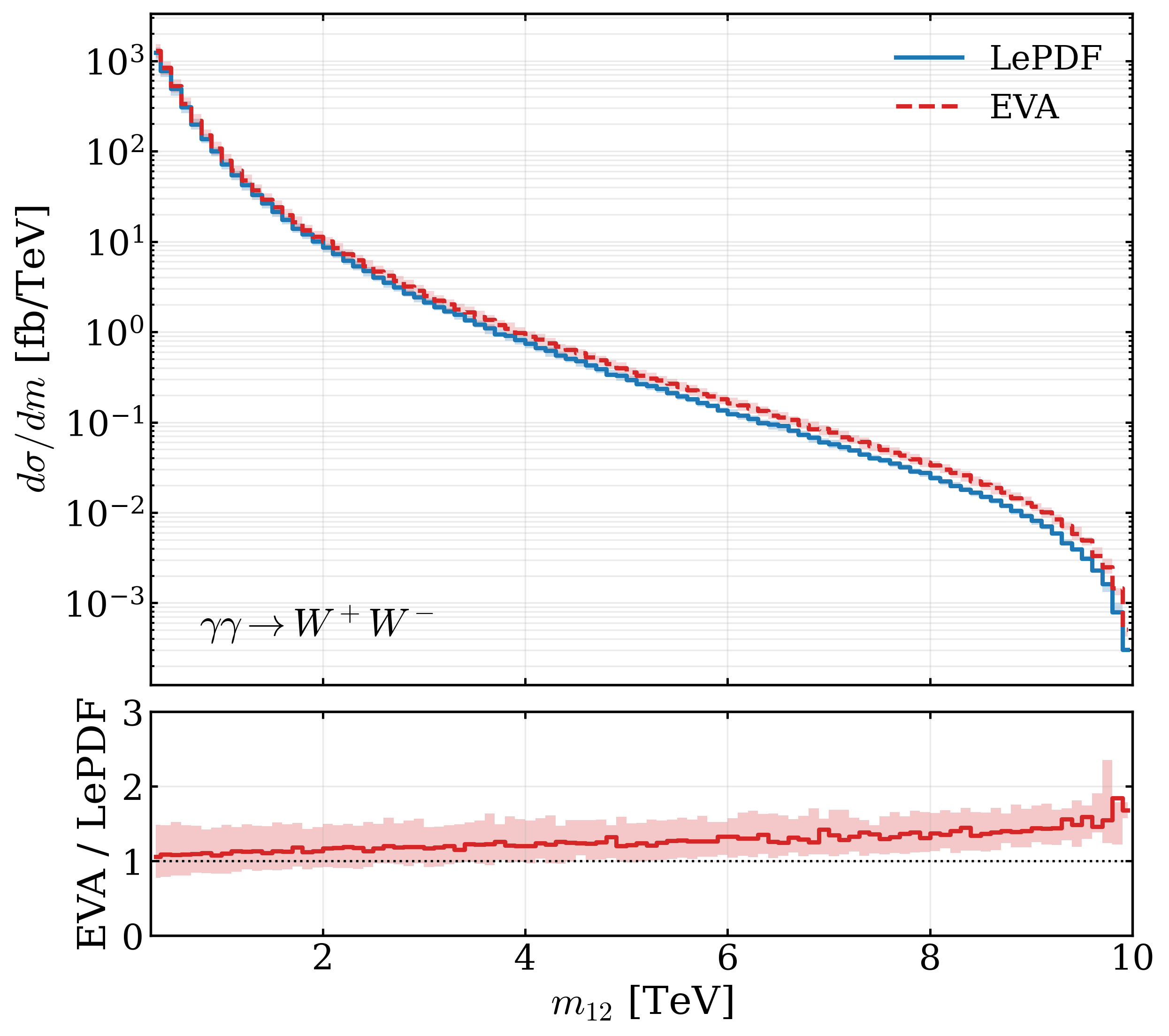}
  \includegraphics[width=0.45\textwidth]{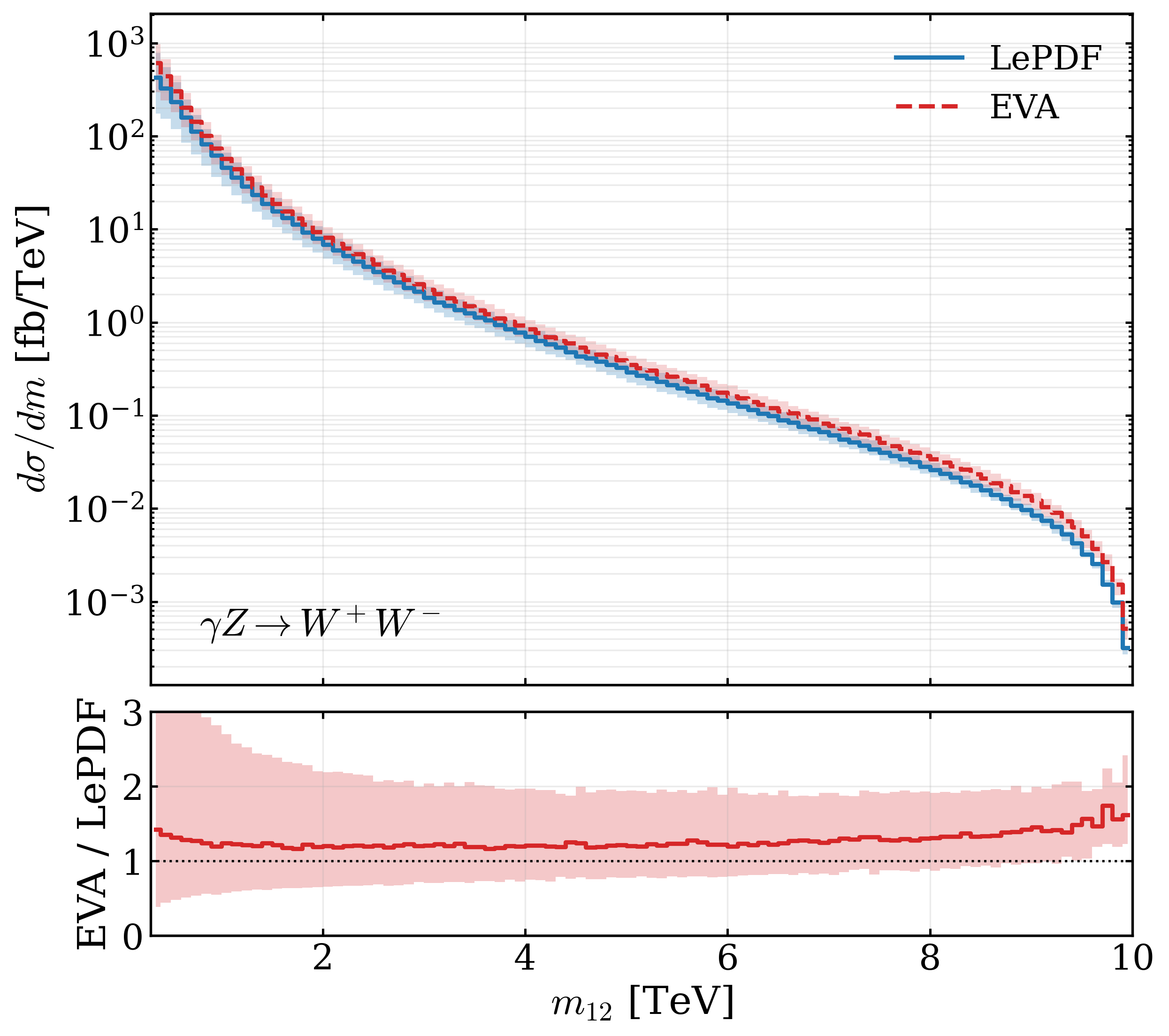}\\
  \includegraphics[width=0.45\textwidth]{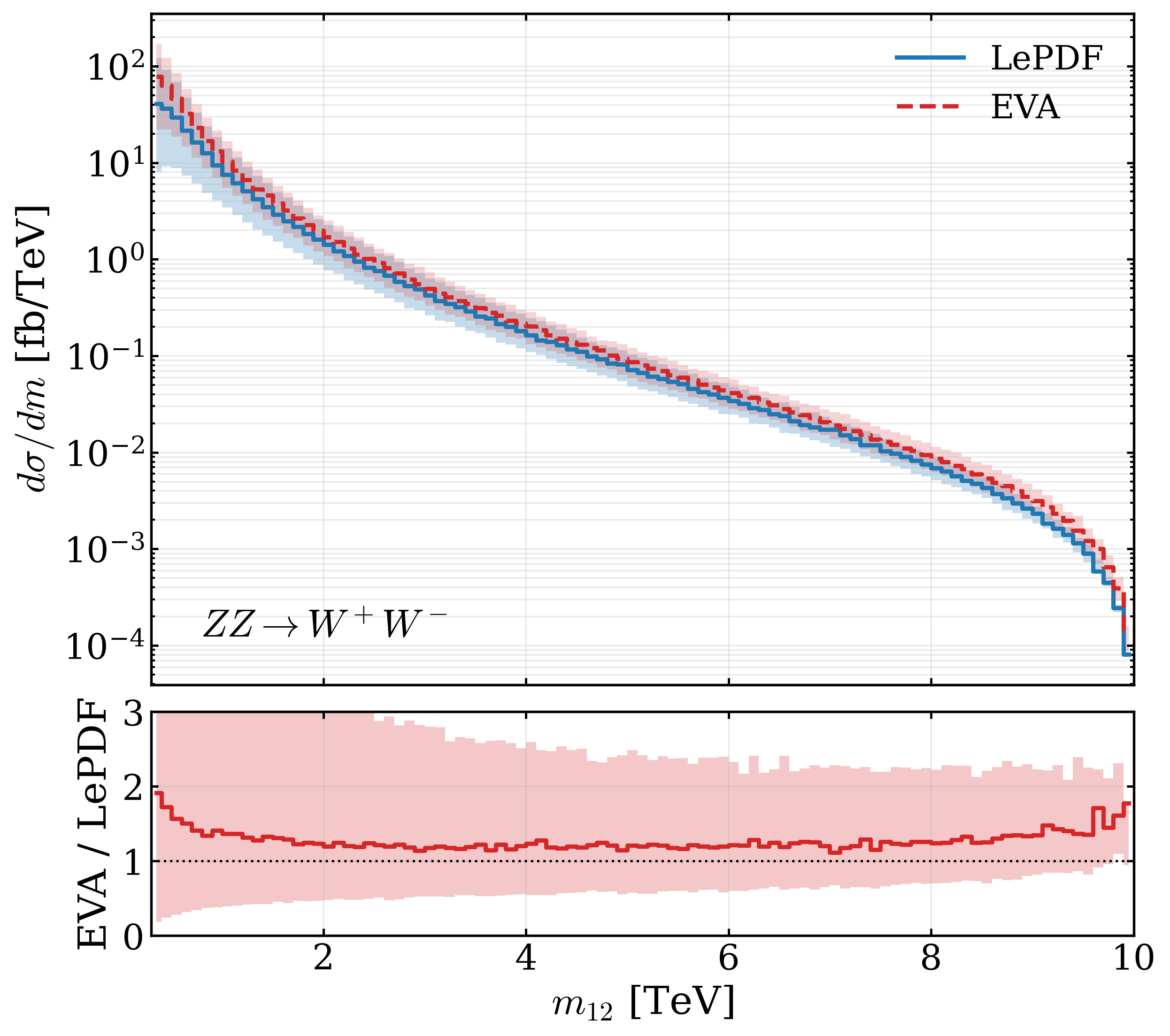}
  \includegraphics[width=0.45\textwidth]{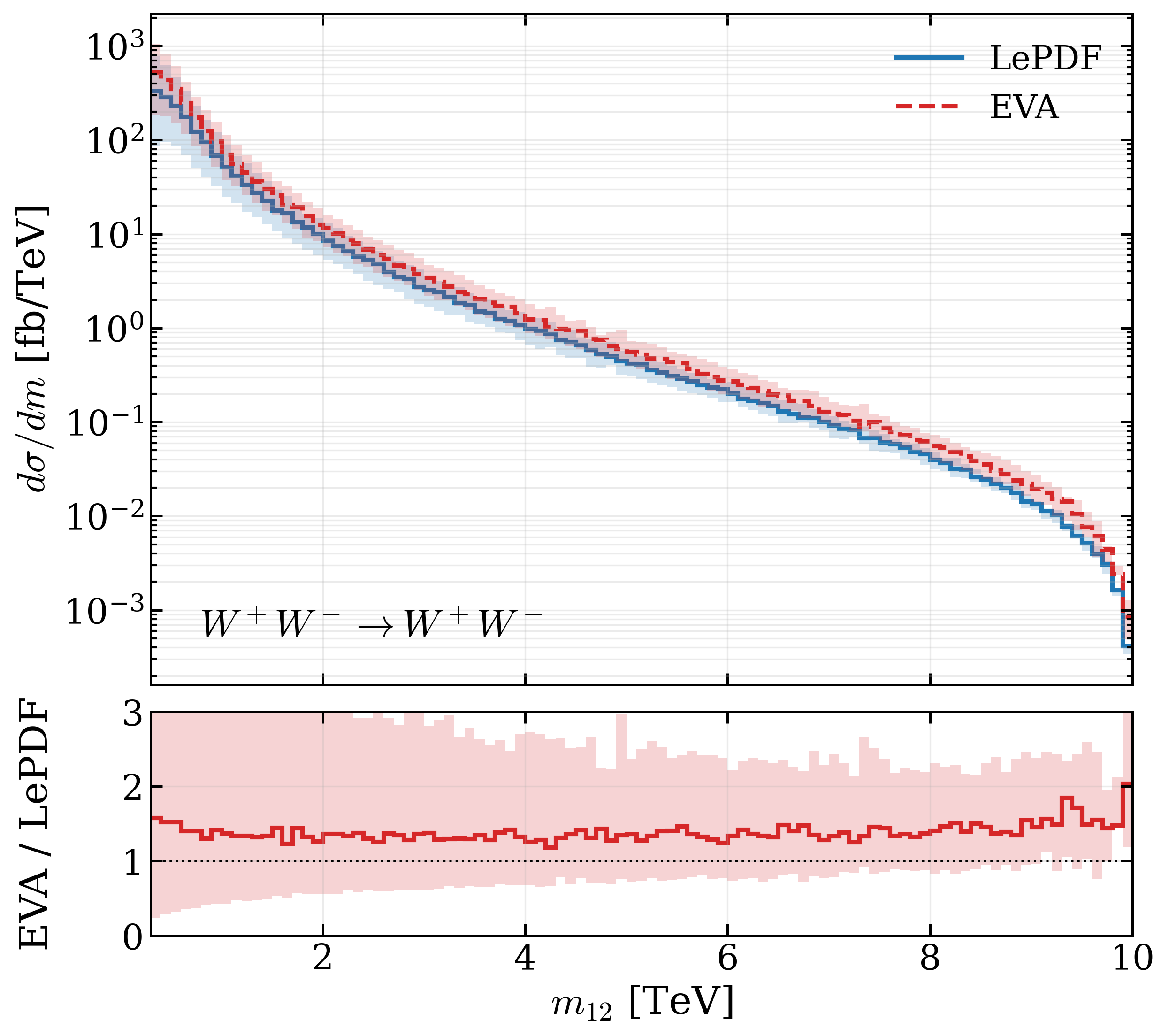}\\
  \includegraphics[width=0.45\textwidth]{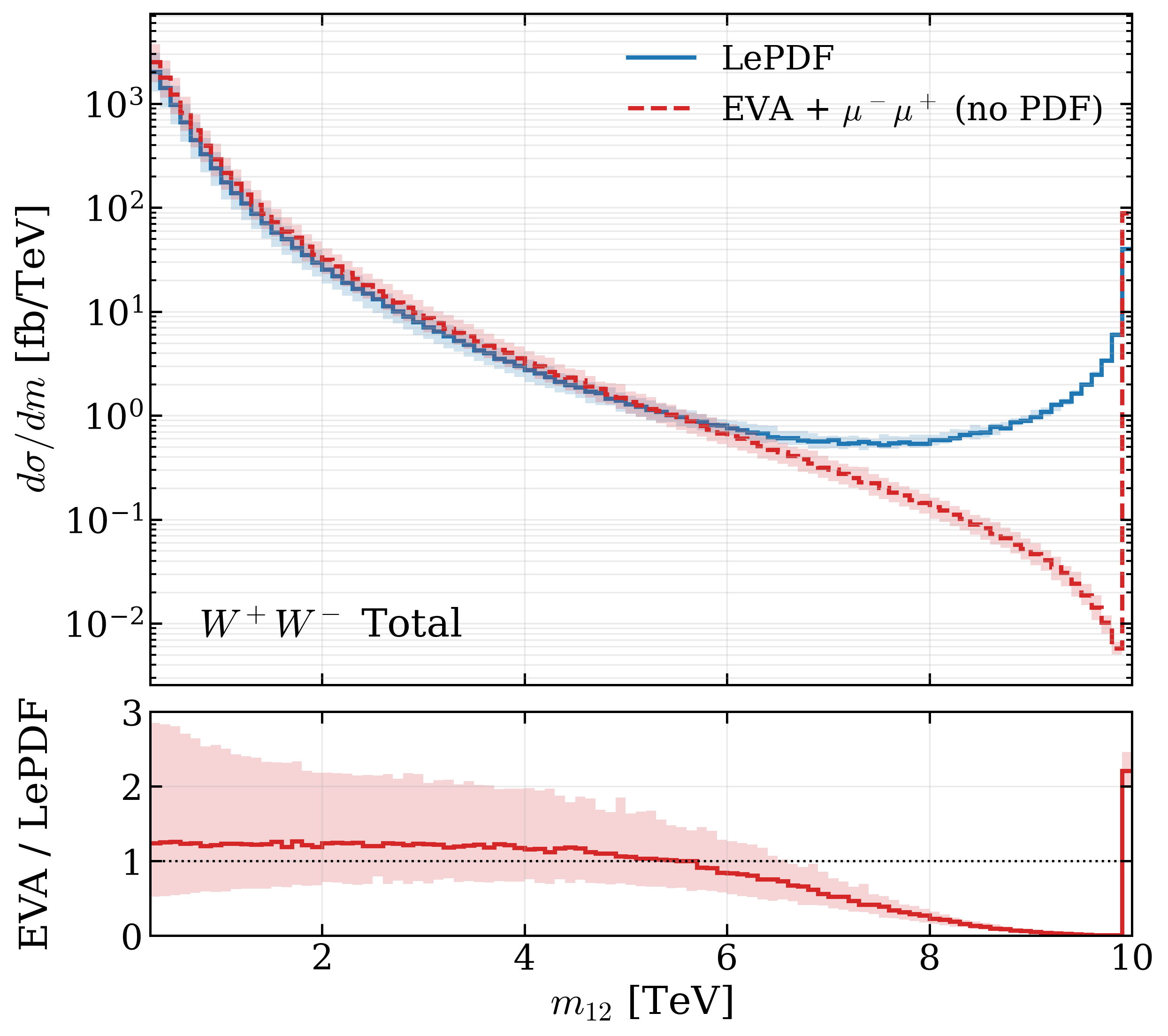}\\
  \caption{$d\sigma/dm_{WW}$ for $\mu^+\mu^-\to W^+W^-$ at 10~TeV: $\gamma \gamma$ fusion (top left), $\gamma Z$ fusion (top right), $ZZ$ fusion (middle left), $W^+W^-$ fusion with $p_T^W>50$~GeV (middle right) and total (bottom), \LePDF\ (blue) vs.\ EVA (red), similar to \autoref{fig:val-aa}. The $p_T$ cut removes events only for $m_{WW}\lesssim0.71$~TeV.}
  \label{fig:val-ww}
\end{figure}

$W^+W^-$ is the richest final state in this section with four distinct vector boson fusion channel contributions ($\gamma\gamma$-, $\gamma Z$-, $W^+ W^-$ and $ZZ$-fusion), alongside direct $\mu^+\mu^-$ annihilation ($s$-channel $\gamma/Z$ and $t$-channel neutrino exchange), and a small contribution from $\nu_\mu \bar{\nu}_\mu$ annihilation as well. For $\gamma Z$ fusion the two beam orderings ($\gamma$ from beam~1 with $Z$ from beam~2, and vice versa) contribute equally, since photon and $Z$ content is the same on both beams. The results are given in \autoref{tab:val-ww} and \autoref{fig:val-ww}. It can be seen that the $\gamma\gamma$, $\gamma Z$ and $ZZ$ fusion channels show different patterns of the bin-by-bin EVA/\LePDF\  ratio, where $\gamma\gamma$ fusion grows monotonically, $\gamma Z$ fusion remains comparatively flat throughout. The integrated ratios increase from $\gamma\gamma$ fusion ($1.08$) through $\gamma Z$ fusion ($1.32$) and $W^+W^-$ fusion ($1.46$) to $ZZ$ fusion ($1.55$),  as expected if the difference lies in the fluxes of the massive bosons. The fusing $Z$ and $W$ bosons are mostly transverse, so both effects of \autoref{sec:val-pairs} act on them, whereas the first does not apply to the massless photon. Direct annihilation gives $8.00$~fb, below the no-PDF value of $8.78$~fb. It proceeds almost entirely ($99.5\%$ of $\hat\sigma$) through left-handed muons, whose net number $W$ emission reduces from $\tfrac12$ to $0.45$ per beam at $Q\simeq10$~TeV.

\begin{table}[h]
\renewcommand{\arraystretch}{1.1}
  \centering
  \begin{tabular}{lccc}
    \hline
    Channel & $\sigma$ (\LePDF) [fb] & $\sigma$ (EVA) [fb] & Ratio (EVA/\LePDF) \\
    \hline
    $\gamma\gamma$ fusion & $360^{+51}_{-52}$             & $390^{+67}_{-60}$   & 1.08 \\
    $\gamma Z$ fusion     & $168^{+104}_{-81}$            & $221^{+106}_{-92}$  & 1.32 \\
    $W^+W^-$ fusion$^\dagger$ & $165^{+162}_{-100}$ & $240^{+182}_{-131}$ & 1.46 \\
    $ZZ$ fusion           & $21.7^{+27.2}_{-14.2}$        & $33.7^{+28.7}_{-19.5}$ & 1.55 \\

    $\mu^+\mu^-$          & $8.00^{+0.36}_{-0.39}$        & $8.78$ (no PDF)     & --- \\
    $\nu_\mu\bar\nu_\mu$ & $0.136^{+0.113}_{-0.069}$ & ---       & --- \\
    $e^+e^-,\ \tau^+\tau^-$ & $45^{+24}_{-16}\times 10^{-4}$ & ---                & --- \\
    $q\bar q$             & $46^{+42}_{-22}\times 10^{-4}$  & ---                 & --- \\
    \hline
    Total                 & $722.8^{+345}_{-248}$      & $893.5^{+384}_{-303}$ & 1.24 \\
    \hline
  \end{tabular}
  \caption{$W^+W^-$ cross-sections at a 10~TeV $\mu^+\mu^-$ collider,
  \LePDF\  vs.\ EVA, similar to \autoref{tab:val-aa}. $^\dagger$With an
  additional cut $p_T^W>50$~GeV on both $W$ bosons, which regulates the
  $t$-channel photon exchange (see text); all other rows use only the common
  cuts. The extra cut acts only for $m_{WW}\lesssim0.71$~TeV.}
  \label{tab:val-ww}
\end{table}

$W^+W^-$ fusion needs an additional transverse-momentum cut. The hard subprocess $W^+W^-\to W^+W^-$ contains a $t$-channel photon-exchange contribution between the oppositely charged $W$ bosons. In the forward limit, this gives a Coulomb singularity, with $d\hat{\sigma}/dt\sim1/t^2$. For $\sqrt{\hat s}\lesssim 2m_W\cosh 2\simeq605$~GeV, even a $W$ emitted at zero angle has $|y|<2$, so the rapidity cut does not remove it. In the full $\mu^+\mu^-\to\nu_\mu\bar\nu_\mu W^+W^-$ process, the incoming $W$ bosons are spacelike, and their finite virtualities regulate the forward region. This regulation is absent when the fusion subprocess is evaluated with on-shell incoming $W$ bosons, as in both the \LePDF\ and EVA calculations. We therefore require $p_T^W>50$~GeV on both final-state $W$ bosons in this channel; above $m_{WW}\simeq0.71$~TeV the rapidity cut already implies it. With this cut, $W^+W^-$ fusion gives $165$~fb with \LePDF\ and $240$~fb with EVA, corresponding to a ratio of $1.46$ that is nearly flat in $m_{WW}$. The cross-sections are sensitive to the choice of cut: increasing the threshold to $p_T^W>100$~GeV reduces them to $112$ and $160$~fb, respectively. The total cross-section comparison plot, i.e.\ the bottom panel of \autoref{fig:val-ww}, therefore combines events with different cuts, but only in the very early bins with $m_{12}\lesssim 0.71$~TeV.

\subsubsection{$Zh$ production}
\label{sec:val-zh}

\begin{figure}[htbp]
  \centering
  \includegraphics[width=0.48\textwidth]{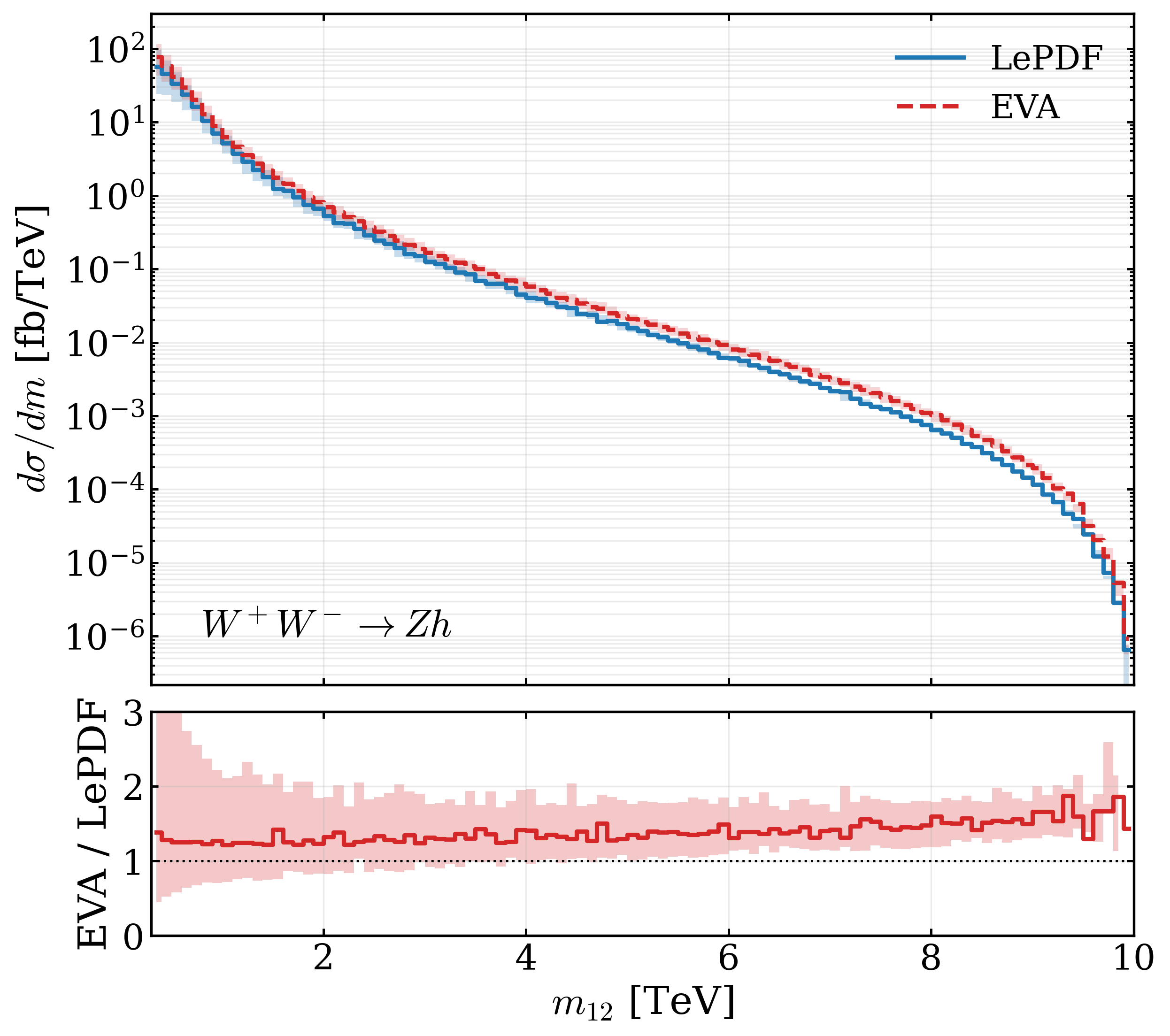}
  \includegraphics[width=0.48\textwidth]{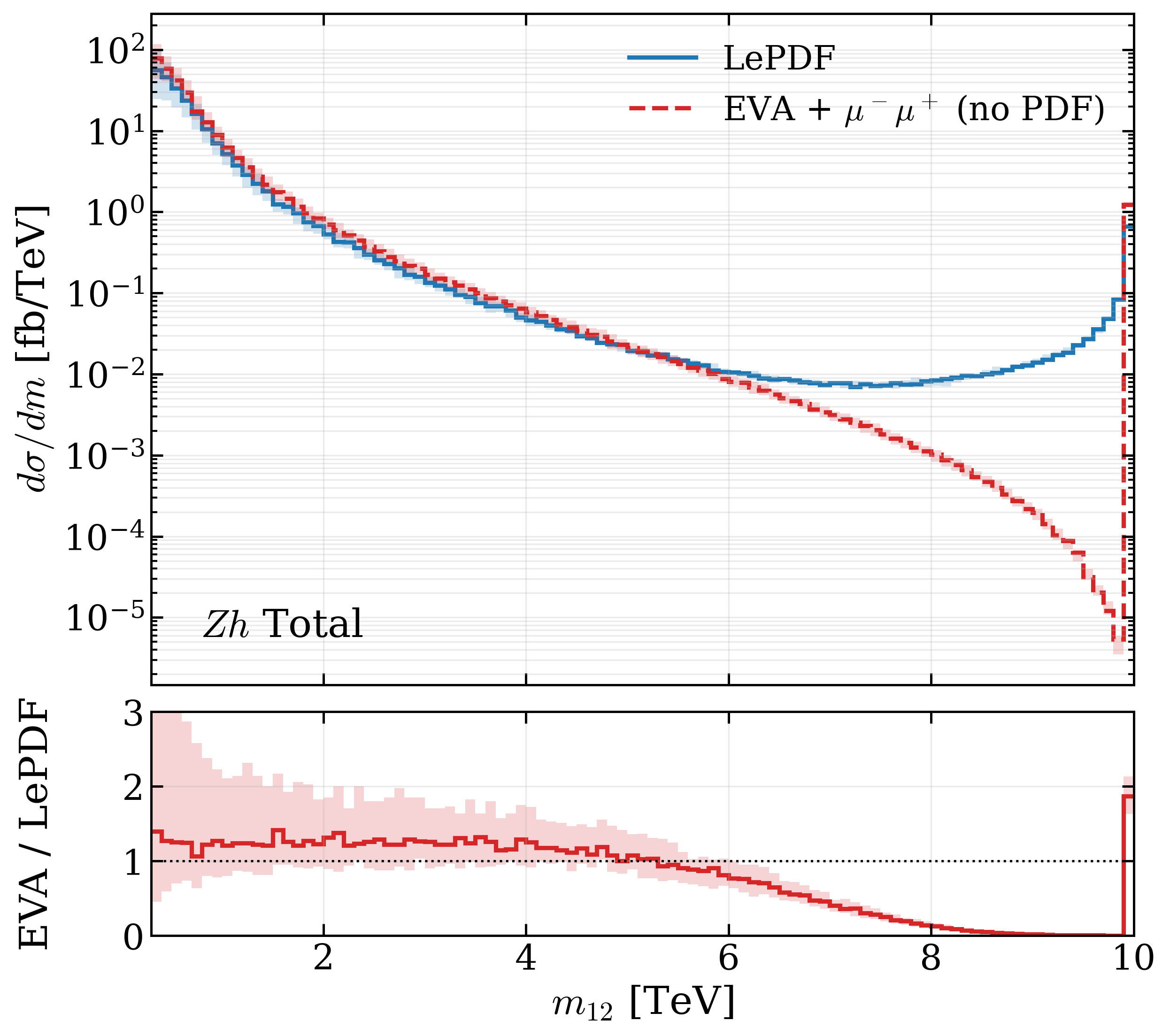}
  \caption{$d\sigma/dm_{Zh}$ for $\mu^+\mu^-\to Zh$ at 10~TeV: $W^+W^-$ fusion (left) and total (right), \LePDF\ (blue) vs.\ EVA (red), similar to \autoref{fig:val-aa}.}
  \label{fig:val-zh}
\end{figure}

$Zh$ is dominantly produced by $W^+W^-$ fusion and by $s$-channel $Z$ exchange in direct annihilation. The results are given in \autoref{tab:val-zh} and \autoref{fig:val-zh}. It gets a major contribution from $W^+W^-$ fusion, and other channels' contributions are comparatively negligible. The EVA/\LePDF\  ratio has monotonic growth with energy, and the cross-section for $W^+W^-$ fusion in EVA is 1.29 times higher. Its direct-annihilation rate, $0.140$~fb, lies above the no-PDF value of $0.123$~fb: the central, $s$-channel final state keeps more of the lower-$\hat s$ collisions inside $|y|<2$.

\begin{table}[htbp]
\renewcommand{\arraystretch}{1.2}
  \centering
  \begin{tabular}{lccc}
    \hline
    Channel & $\sigma$ (\LePDF) [fb] & $\sigma$ (EVA) [fb] & Ratio (EVA/\LePDF) \\
    \hline
    $W^+W^-$ fusion       & $21.8^{+10.1}_{-9.6}$         & $28.1^{+10.5}_{-10.1}$ & 1.29 \\
    $\mu^+\mu^-$          & $0.140^{+0.000}_{-0.001}$     & $0.123$ (no PDF)       & --- \\
    $\nu_\mu\bar\nu_\mu$ & $54^{+45}_{-28}\times 10^{-4}$ & ---    & --- \\
    $e^+e^-,\ \tau^+\tau^-$ & $8^{+4}_{-3}\times 10^{-5}$ & ---                 & --- \\
    $q\bar q$             & $9^{+7}_{-4}\times 10^{-5}$ & ---                   & --- \\
    \hline
    Total                 & $21.95^{+10.1}_{-9.6}$    & $28.2^{+10.5}_{-10.1}$ & 1.28 \\
    \hline
  \end{tabular}
  \caption{$Zh$ cross-sections at a 10~TeV $\mu^+\mu^-$ collider, \LePDF\
  vs.\ EVA, similar to \autoref{tab:val-aa}.}
  \label{tab:val-zh}
\end{table}

\subsubsection{$\gamma h$ and $hh$ production}
\label{sec:val-ah-hh}

\begin{figure}[htbp]
  \centering
  \includegraphics[width=0.48\textwidth]{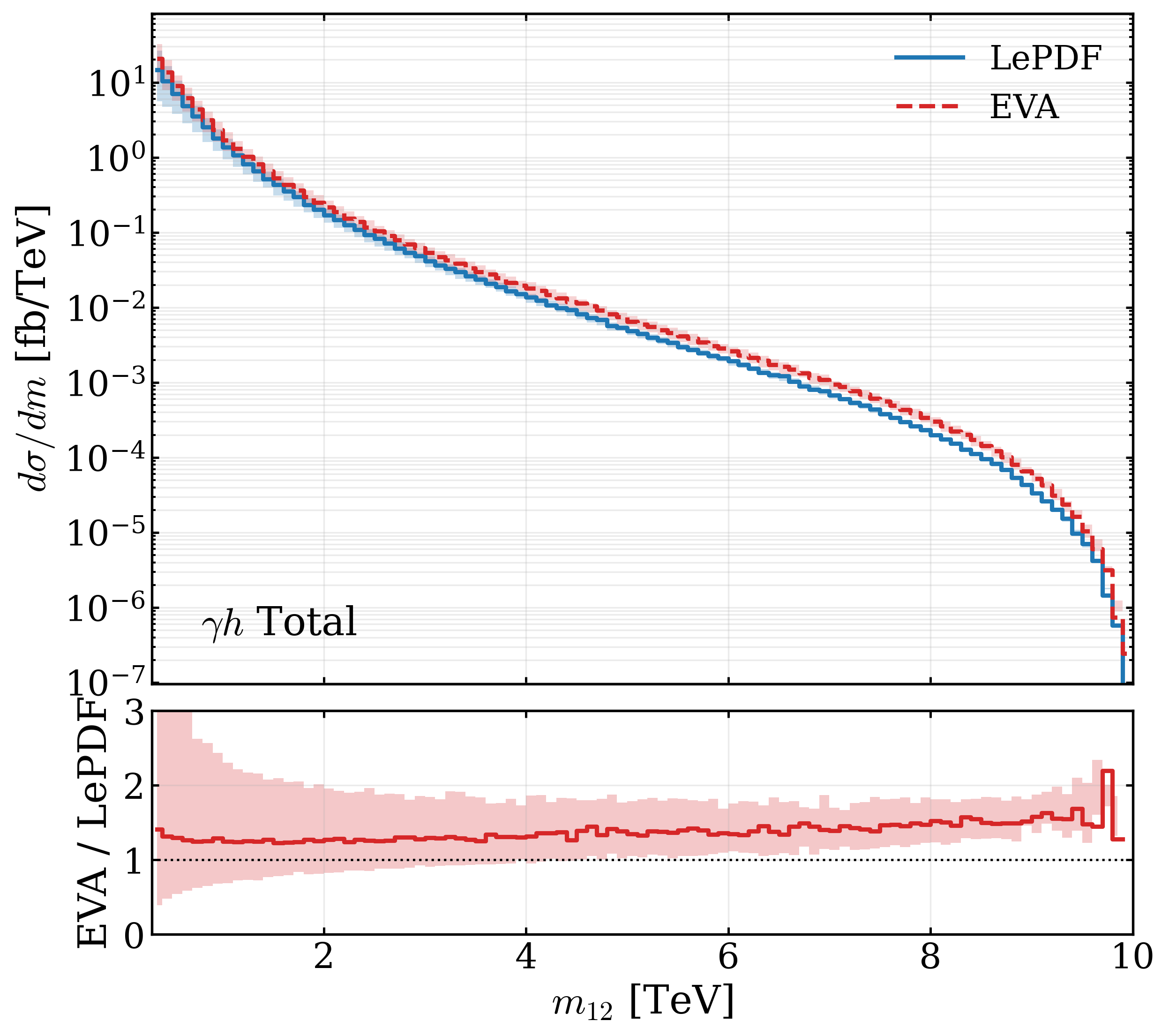}
  \caption{$d\sigma/dm_{\gamma h}$ for $\mu^+\mu^-\to\gamma h$ at 10~TeV: only $W^+W^-$ fusion, \LePDF\ (blue) vs.\ EVA (red), similar to \autoref{fig:val-aa}.}
  \label{fig:val-ah}
\end{figure}

\begin{figure}[htbp]
  \centering
  \includegraphics[width=0.48\textwidth]{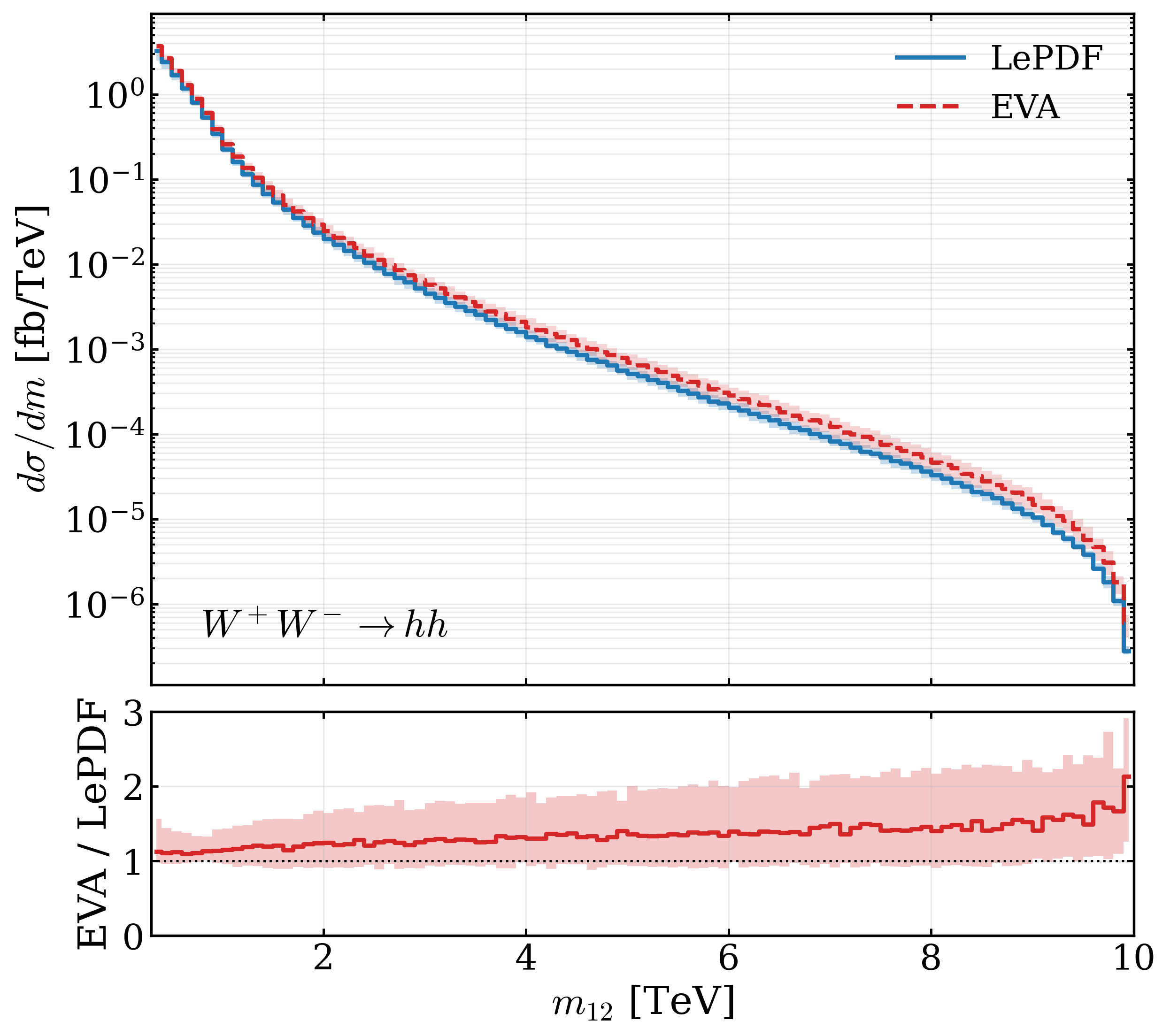}
  \includegraphics[width=0.48\textwidth]{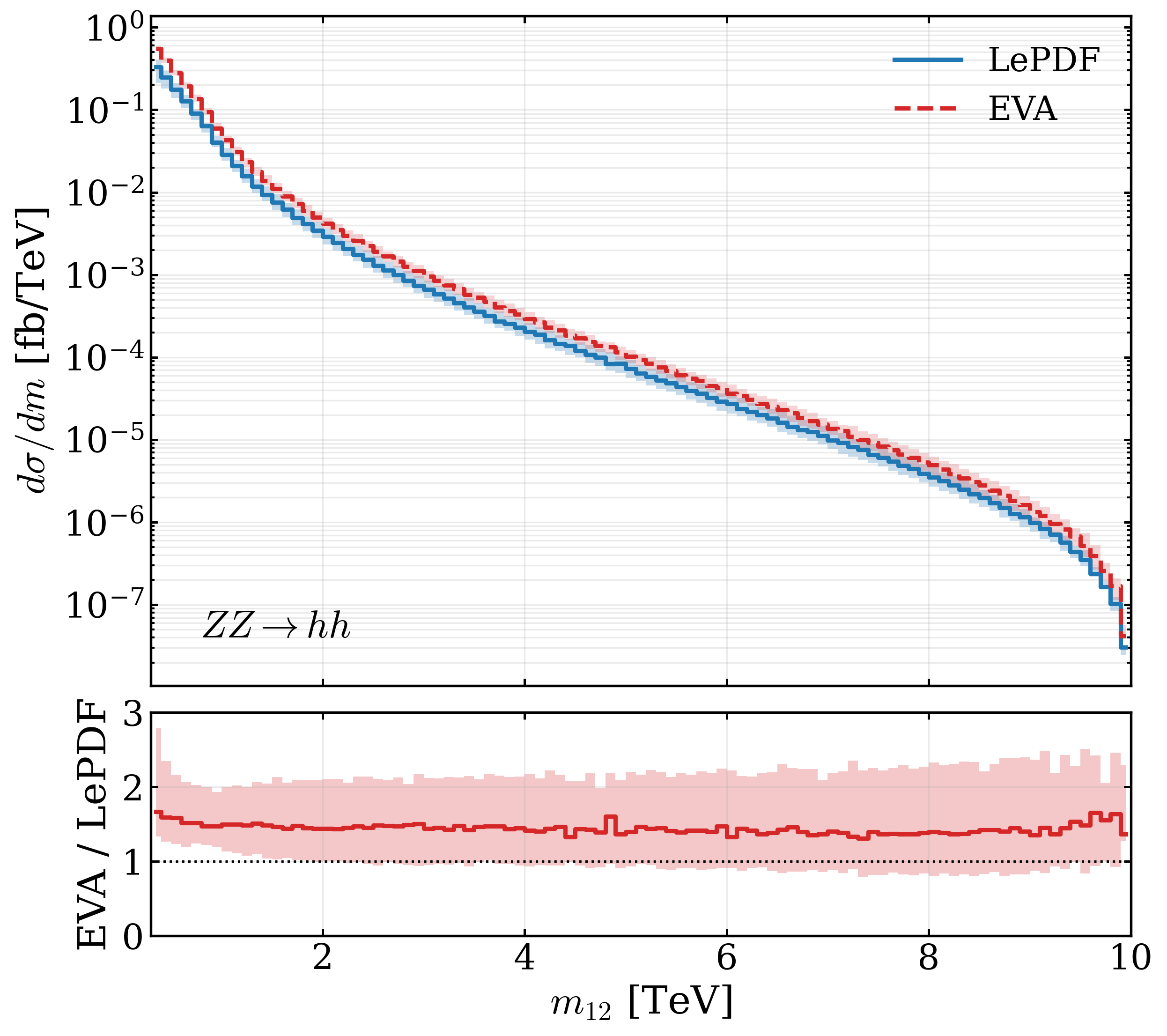}\\
  \includegraphics[width=0.48\textwidth]{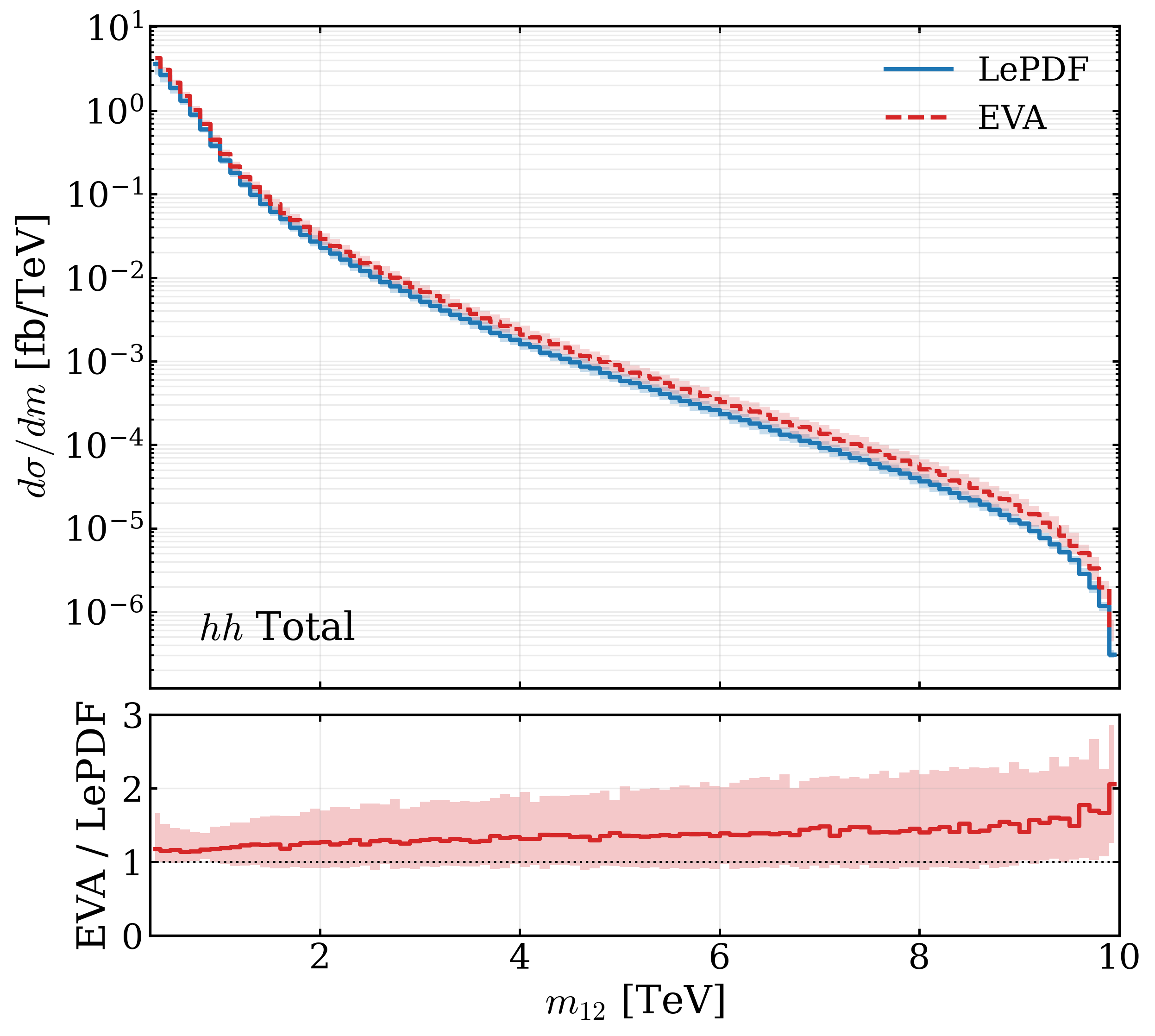}
  \caption{$d\sigma/dm_{hh}$ for $\mu^+\mu^-\to hh$ at 10~TeV: $W^+W^-$ fusion (top left), $ZZ$ fusion (top right) and total (bottom), \LePDF\ (blue) vs.\ EVA (red), similar to \autoref{fig:val-aa}.}
  \label{fig:val-hh}
\end{figure}

$\gamma h$ and $hh$ are the two final states in this section with no fermion-annihilation channel at all.
A $\mu^+\mu^-\to\gamma h$ or $\mu^+\mu^-\to hh$ amplitude would require, at tree level, a $\mu\mu h$ Yukawa vertex, which is negligible. So, for these processes, the \LePDF\  results are compared to EVA results only.
$\gamma h$ is produced through $W^+W^-$ fusion only and $hh$ proceeds through both $W^+W^-$ and $ZZ$ fusion, including the $s$-channel Higgs exchange that probes the trilinear coupling. The cross-sections are given in \autoref{tab:val-ah} and~\autoref{tab:val-hh}, and the distributions in \autoref{fig:val-ah} and~\autoref{fig:val-hh}, respectively.

\begin{table}[htbp]
\renewcommand{\arraystretch}{1.2}
  \centering
  \begin{tabular}{lccc}
    \hline
    Channel & $\sigma$ (\LePDF) [fb] & $\sigma$ (EVA) [fb] & Ratio (EVA/\LePDF) \\
    \hline
    $W^+W^-$ fusion (= Total) & $5.21^{+2.78}_{-2.48}$ & $6.85^{+2.84}_{-2.69}$ & 1.31 \\
    \hline
  \end{tabular}
  \caption{$\gamma h$ cross-sections at a 10~TeV $\mu^+\mu^-$ collider,
  \LePDF\  vs.\ EVA, similar to \autoref{tab:val-aa}.}
  \label{tab:val-ah}
\end{table}

\begin{table}[htbp]
\renewcommand{\arraystretch}{1.2}
  \centering
  \begin{tabular}{lccc}
    \hline
    Channel & $\sigma$ (\LePDF) [fb] & $\sigma$ (EVA) [fb] & Ratio (EVA/\LePDF) \\
    \hline
    $W^+W^-$ fusion & $1.13^{+0.10}_{-0.18}$    & $1.26^{+0.11}_{-0.08}$   & 1.12 \\
    $ZZ$ fusion     & $0.121^{+0.023}_{-0.030}$ & $0.191^{+0.018}_{-0.012}$ & 1.58 \\
    \hline
    Total           & $1.25^{+0.12}_{-0.21}$    & $1.45^{+0.13}_{-0.09}$   & 1.16 \\
    \hline
  \end{tabular}
  \caption{$hh$ cross-sections at a 10~TeV $\mu^+\mu^-$ collider, \LePDF\
  vs.\ EVA, similar to \autoref{tab:val-aa}.}
  \label{tab:val-hh}
\end{table}

\subsubsection{$W^+h$ production}
\label{sec:val-wh}

Single Higgs production in association with a $W$ boson is studied in
Ref.~\cite{Marzocca:2024ica} to quantify the size of the mixed $Z/\gamma$ PDF interference contribution to a physical rate. The authors computed the interference term $2\,\mathrm{Re}[\mathcal M_Z\mathcal M_\gamma^*]$ explicitly and found it to be a small correction $\delta\sigma_{Z/\gamma}=-0.18$~fb at 10 TeV, against a diagonal contribution $\sigma_{\text{no-}Z/\gamma}=6.81$~fb, i.e.\ at the $\sim2.6\%$ level. Our implementation does not include this interference contribution, consistent with its negligible size, and we compute only the diagonal pieces, which is also the natural target for benchmarking our polarized \LePDF\  fold against EVA, the approximation historically used for this class of process.

We compute $\mu^+\mu^-\to W^+h$ through its two diagonal pieces: $\gamma W^+\to W^+h$ and $ZW^+\to W^+h$, together with the small charged-current contribution $\nu_\mu\mu^+\to W^+h$, computed in \LePDF\  only. We apply the same selection as Ref.~\cite{Marzocca:2024ica}: $|y_W|<2$, $|y_h|<2$, and $m_{Wh}>500$~GeV. Our total would essentially correspond to Ref.~\cite{Marzocca:2024ica}'s $\sigma_{\text{no-}Z/\gamma}$, rather than its $\sigma_{\text{tot}}$, which includes the small interference correction described above. For the EVA comparison, we generate the same two diagonal fusion contributions with identical selection cuts and scale convention, with the charged-current contribution necessarily absent, since it does not arise as a vector-boson-fusion process and EVA has no analogue for it.

\begin{table}[htbp]
\renewcommand{\arraystretch}{1.2}
  \centering
  \begin{tabular}{lccc}
    \hline
    Channel & $\sigma$ (\LePDF) [fb] & $\sigma$ (EVA) [fb] & Ratio (EVA/\LePDF) \\
    \hline
    $\gamma W^+$          & $5.54^{+0.4}_{-0.56}$ & $5.95^{+0.54}_{-0.53}$ & 1.07 \\
    $ZW^+$                & $3.68^{+1.56}_{-1.46}$ & $4.77^{+1.51}_{-1.48}$ & 1.3 \\
    $\nu_\mu\mu^+$        & $0.052^{+0.015}_{-0.014}$ & ---                 & --- \\
    \hline
    Total (no $Z/\gamma$ interference) & $9.273^{+1.98}_{-2.05}$ & $10.72^{+2.04}_{-2.02}$ & 1.16 \\
    \hline
  \end{tabular}
  \caption{$W^+h$ cross-sections at a 10~TeV $\mu^+\mu^-$ collider, \LePDF\
  vs.\ EVA, similar to \autoref{tab:val-aa}.}
  \label{tab:val-wh}
\end{table}

\begin{figure}[htbp]
  \centering
  \includegraphics[width=0.48\textwidth]{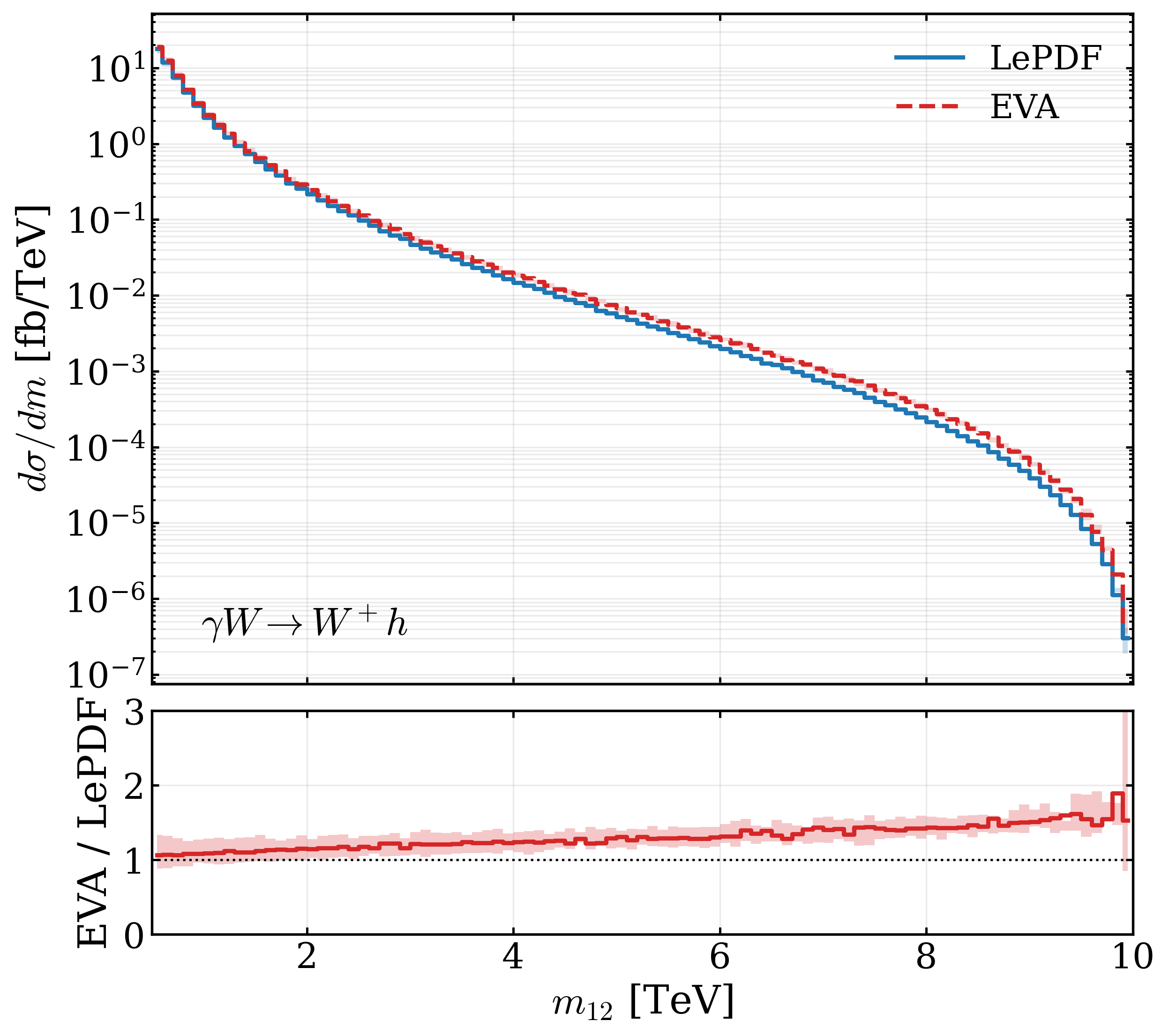}
  \includegraphics[width=0.48\textwidth]{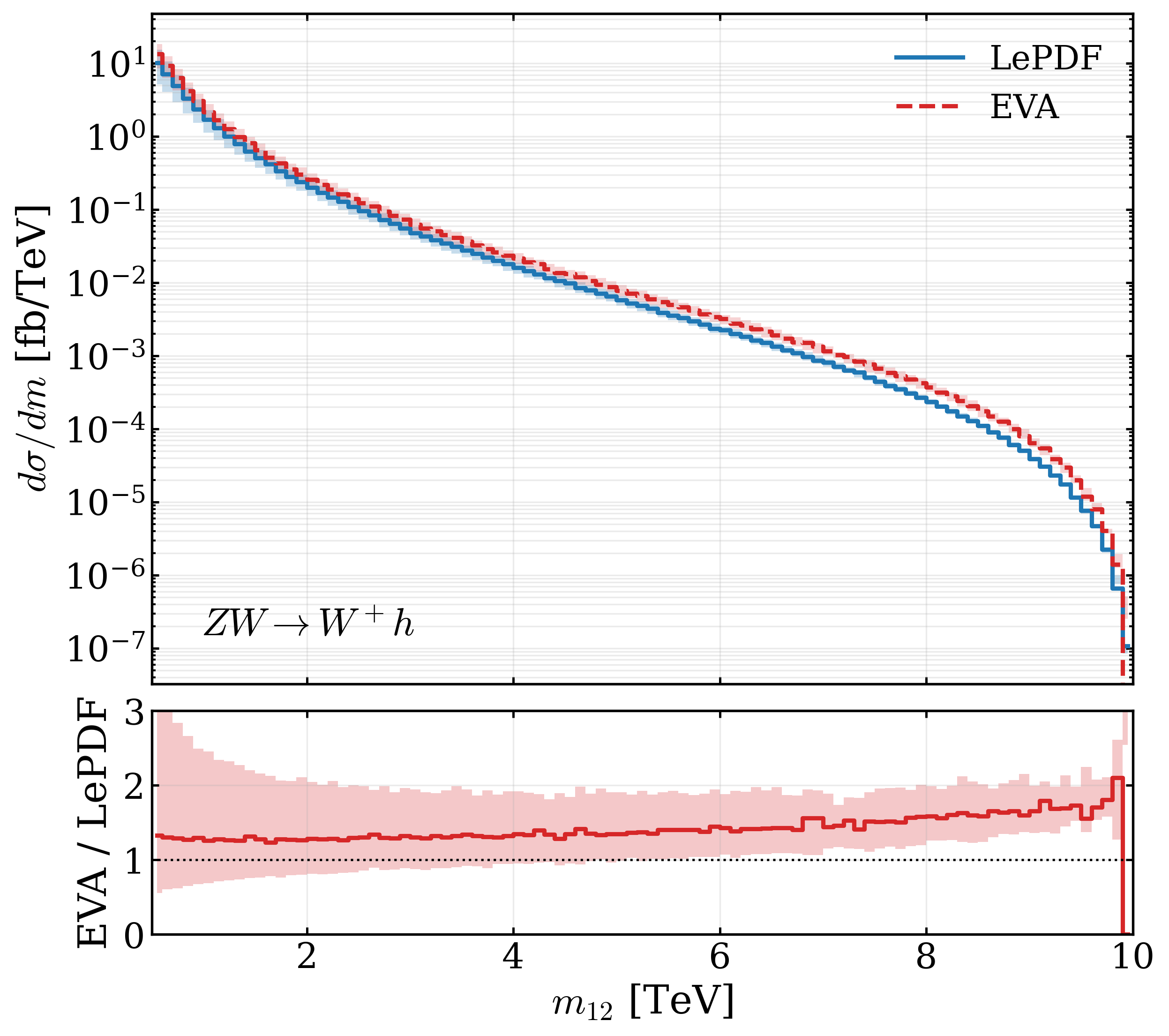}\\
  \includegraphics[width=0.48\textwidth]{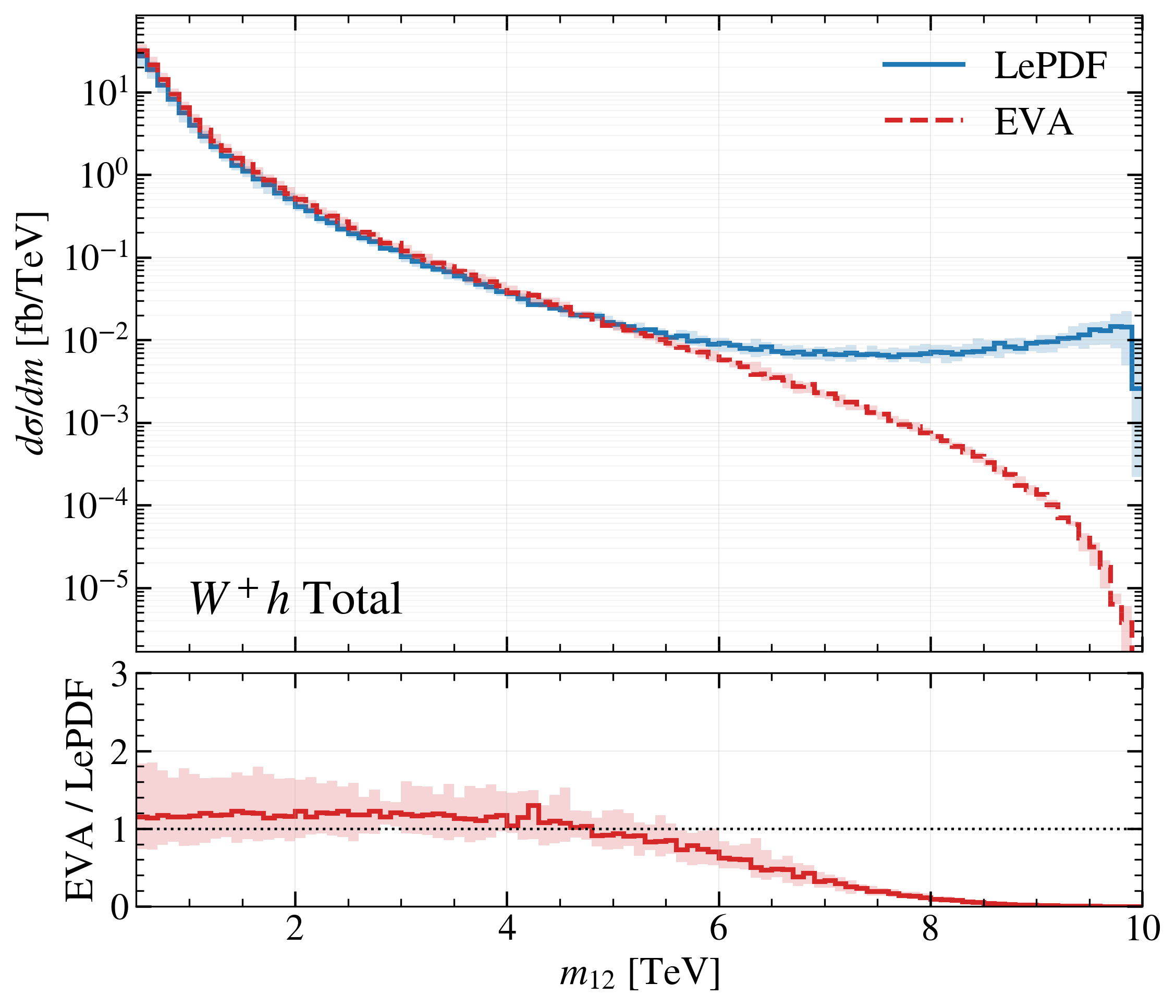}
  \includegraphics[width=0.48\textwidth]{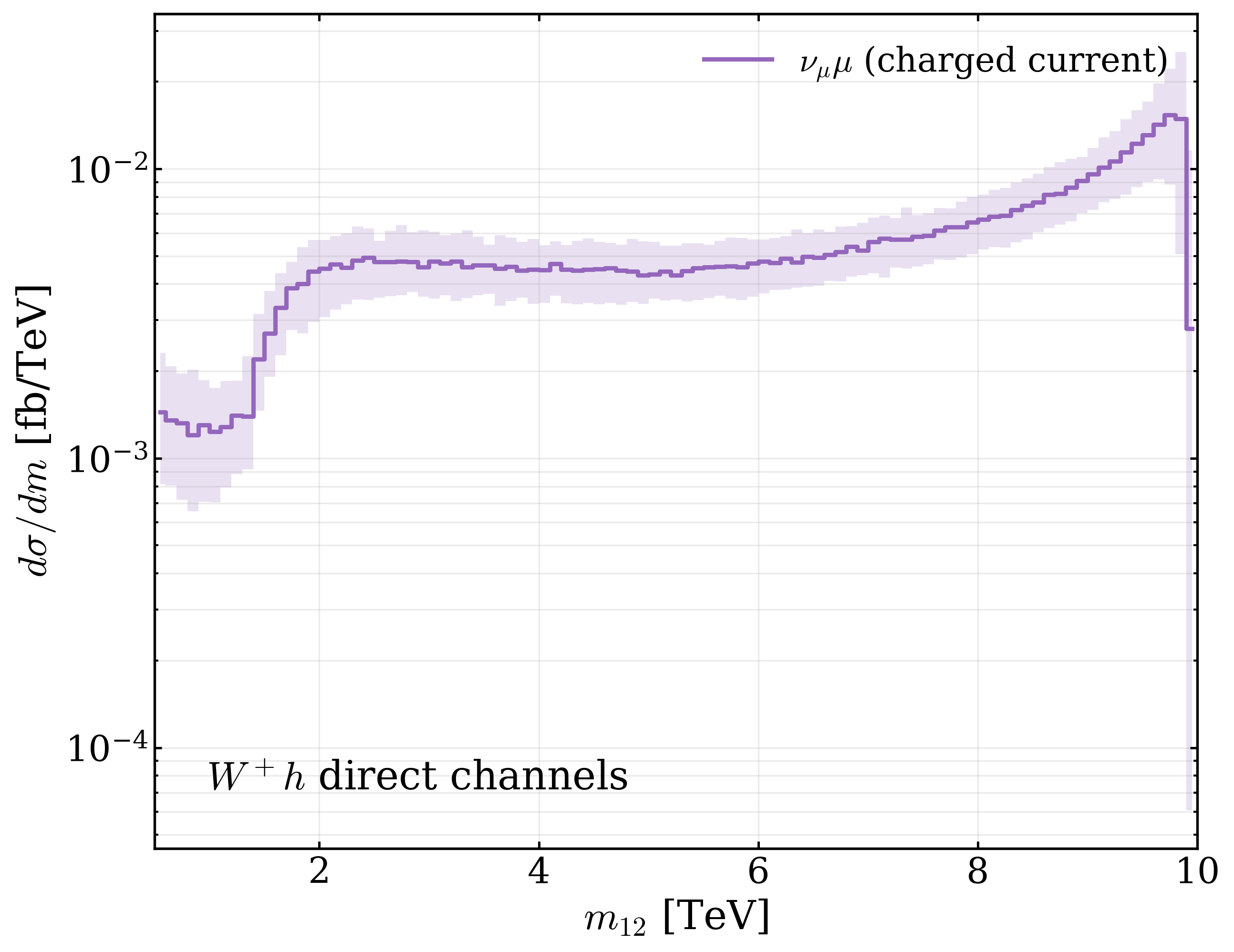}

  \caption{$d\sigma/dm_{Wh}$ for $\mu^+\mu^-\to W^+h$ at 10~TeV: $\gamma W$ fusion (top left), $ZW$ fusion (top right), and total (bottom left), \LePDF\ (blue) vs.\ EVA (red), similar to \autoref{fig:val-aa}. Bottom right panel shows \LePDF-only
  $\nu_\mu\mu^+$ contribution. }
  \label{fig:val-wh}
\end{figure}

The numbers from our \autoref{tab:val-wh} cannot be directly compared against Ref.~\cite{Marzocca:2024ica}'s $\sigma_{\text{no-}Z/\gamma}=6.81$~fb at 10~TeV (SM point, $\kappa_W=\kappa_Z=1$, $\mu_F = \mu_R = \sqrt{\hat{s}}/2$). In their work, they consider only one beam ordering for the initial state, i.e.\ parton 2 is always $W^+$ (emerging from the $\mu^+$ beam), while our results are obtained with both orderings. In this total, they do not include the $\nu_\mu \mu^+$ contribution, quoting its cross-section of 0.031 fb (we obtain 0.038~fb with their scale choice) as a ``background''. Adopting the setup of Ref.~\cite{Marzocca:2024ica} (one beam ordering, $\mu_F = \mu_R = \sqrt{\hat{s}}/2$), we obtain the $\gamma W^+$ and $ZW^+$ contributions as 4.86 fb and 2.13 fb respectively, adding up to a total of 6.99 fb, consistent within $\sim 2.6\%$ of Ref.~\cite{Marzocca:2024ica}.

The integrated totals in \autoref{tab:val-wh} show EVA above \LePDF\
in both fusion channels. Differentially in $m_{WH}$
(\autoref{fig:val-wh}), both ratios start close to unity at threshold and
grow with $m_{WH}$. The $Z$-induced channel deviates more than the
photon-induced one, by a roughly constant factor of $\sim1.2$ across the
well-populated part of the spectrum ($m_{WH}\lesssim4$~TeV). Both features
follow the two mechanisms of \autoref{sec:val-pairs}.

A further, qualitative difference is visible in \autoref{fig:val-wh}: the
\LePDF\  $\nu_\mu\mu^+$ contribution rises with $m_{WH}$ rather than
falling, becoming the dominant contribution to the \LePDF\  total above
$m_{WH}\sim7$~TeV -- a feature with no EVA counterpart, since that channel
is not a VBF process and is absent from the EVA
calculation entirely. Any comparison between the two frameworks' totals in
that kinematic region is therefore not simply a statement about
methodological accuracy, but about two calculations covering different
physical content.

\subsubsection{$\gamma W^+$ production}
\label{sec:val-aw}

\begin{figure}[h!]
  \centering
  \includegraphics[width=0.48\textwidth]{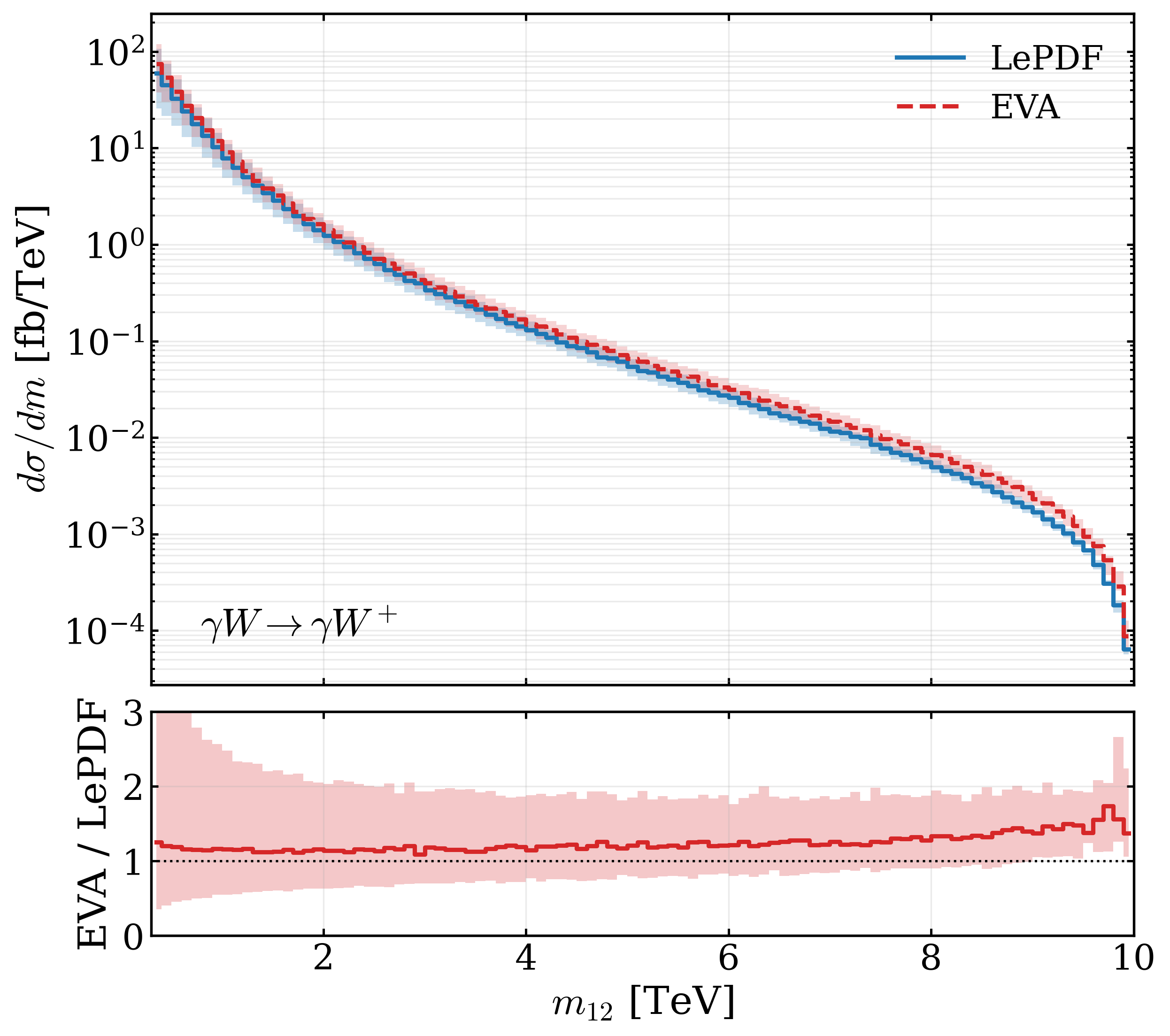}
  \includegraphics[width=0.48\textwidth]{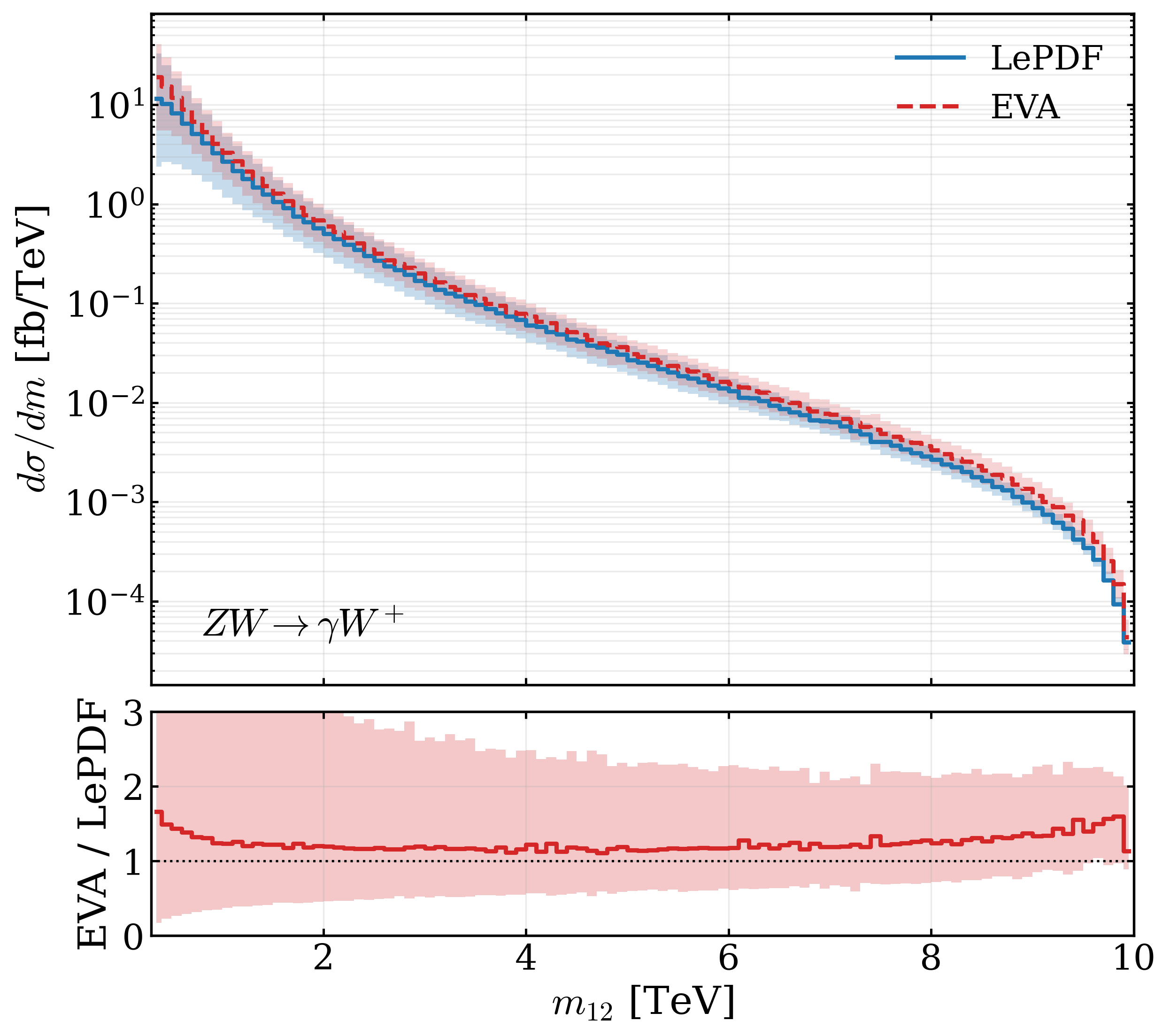}\\
  \includegraphics[width=0.48\textwidth]{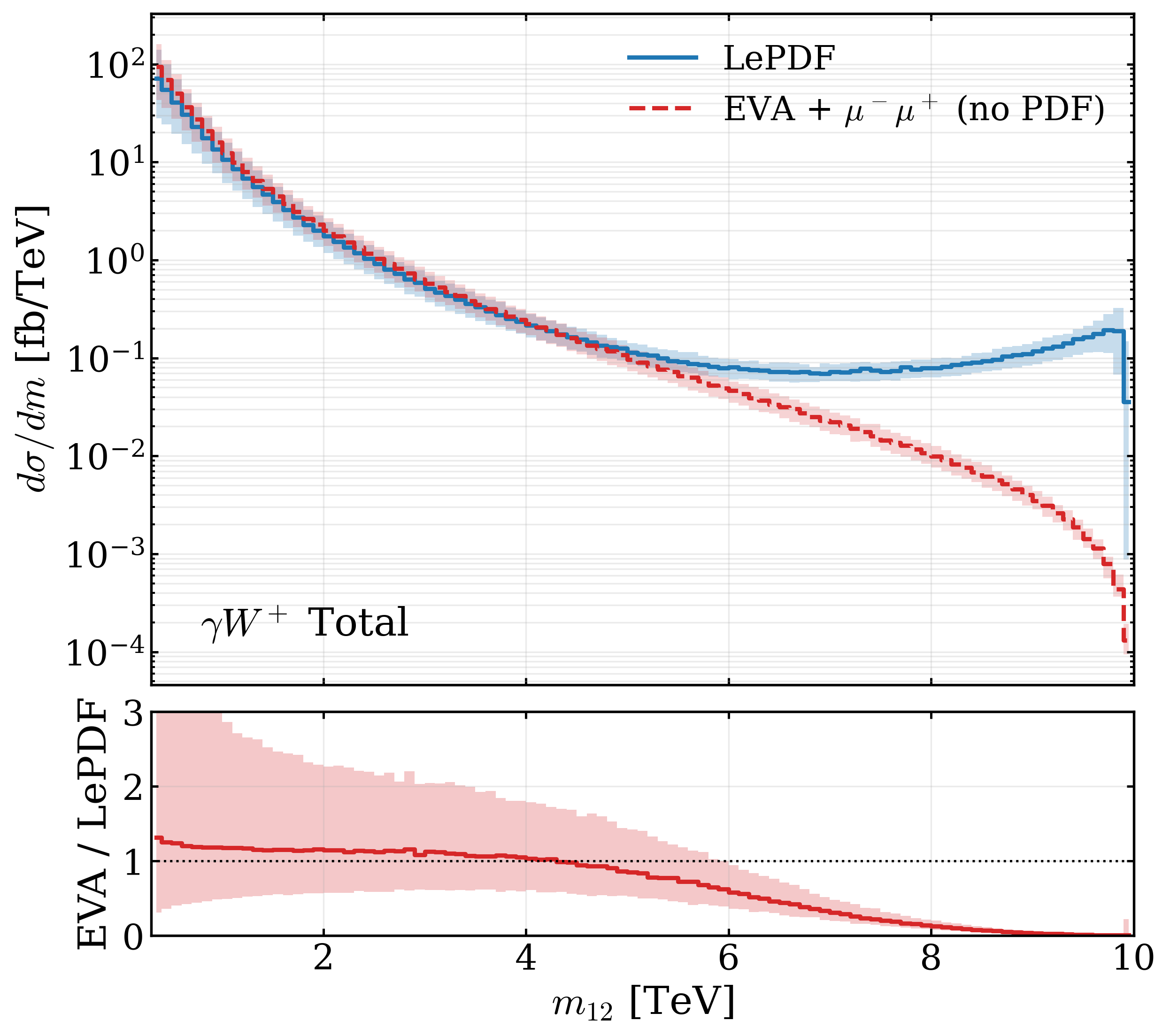}
  \includegraphics[width=0.48\textwidth]{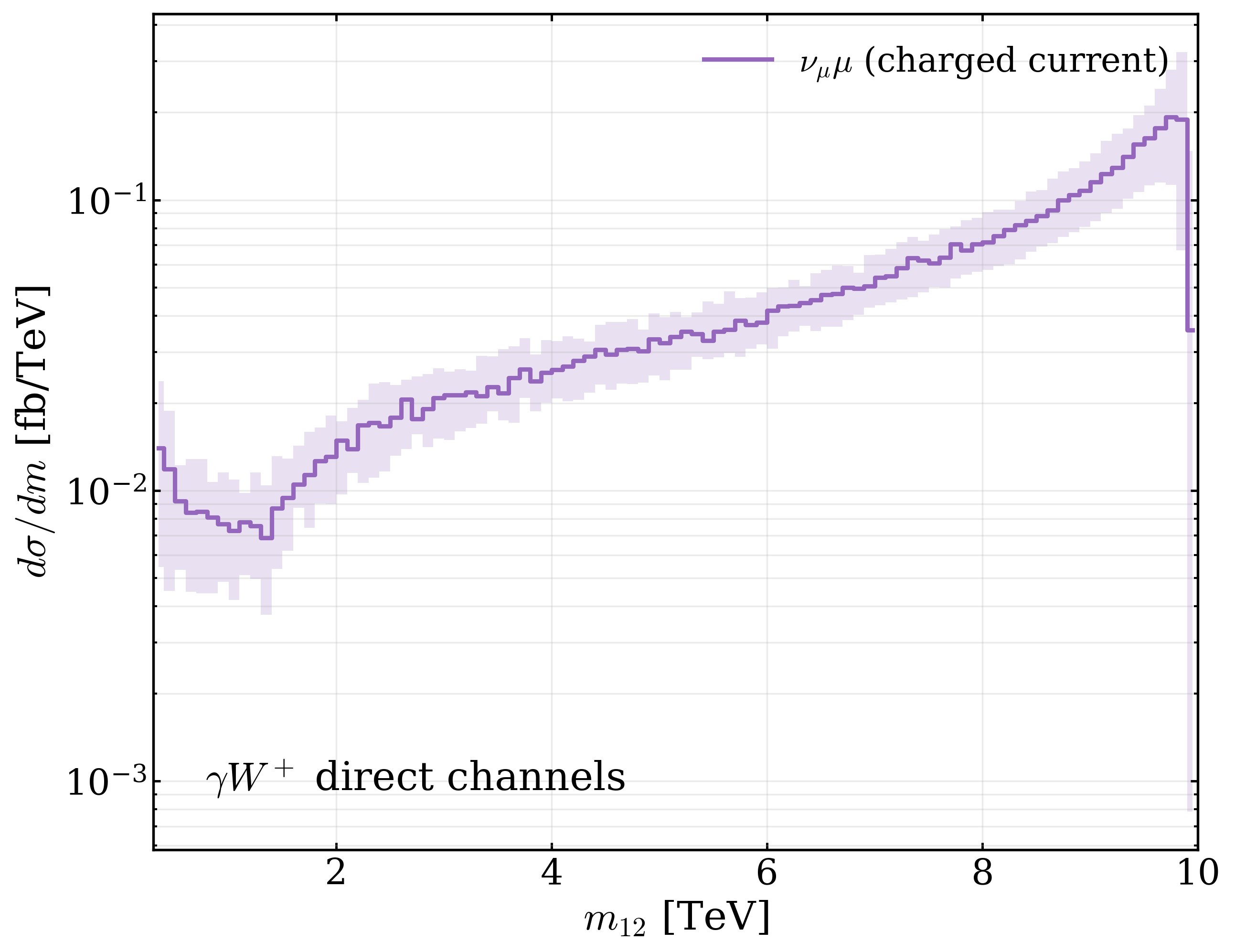}
  \caption{$d\sigma/dm_{\gamma W^+}$ for $\mu^+\mu^-\to\gamma W^+$ at
  10~TeV: $\gamma W$ fusion (top left), $ZW$ fusion (top right), and total (bottom left), \LePDF\ (blue) vs.\ EVA (red), similar to \autoref{fig:val-aa}. Bottom right panel shows \LePDF-only
  $\nu_\mu\mu^+$ contribution.}
  \label{fig:val-aw}
\end{figure}

$\mu^+\mu^-\to\gamma W^+$ (charge-conjugate of $\gamma W^-$, not separately generated) receives contributions from $\gamma W$-fusion and $ZW$-fusion, plus a $\nu_\mu\mu^+$ charged-current contribution exactly analogous to the one in $W^+h$ above, computed in \LePDF\  only. No $ s$-channel annihilation of fermions applies here, since $\gamma W^+$ is charge-forbidden in direct $\mu^+\mu^-$ annihilation. The results are given in \autoref{tab:val-aw} and \autoref{fig:val-aw}.

\begin{table}[htbp]
\renewcommand{\arraystretch}{1.2}
  \centering
  \begin{tabular}{lccc}
    \hline
    Channel & $\sigma$ (\LePDF) [fb] & $\sigma$ (EVA) [fb] & Ratio (EVA/\LePDF) \\
    \hline
    $\gamma W$ fusion & $25.1^{+14.5}_{-11.6}$      & $29.8^{+13.7}_{-12.0}$ & 1.19 \\
    $ZW$ fusion       & $6.7^{+7.7}_{-4.2}$      & $9.31^{+7.53}_{-5.25}$ & 1.40 \\
    $\nu_\mu\mu^+$    & $0.46^{+0.14}_{-0.12}$   & ---                    & --- \\
    \hline
    Total             & $32.24^{+22.3}_{-16}$      & $39.1^{+21.3}_{-17.3}$ & 1.2 \\
    \hline
  \end{tabular}
  \caption{$\gamma W^+$ cross-sections at a 10~TeV $\mu^+\mu^-$ collider,
  \LePDF\  vs.\ EVA, similar to \autoref{tab:val-aa}.}
  \label{tab:val-aw}
\end{table}

The differential ratios behave as in $W^+h$, which proceeds through the
same two fusion channels. The $\gamma W$-fusion ratio grows mildly from
threshold to higher masses, while the $ZW$-fusion ratio starts higher,
rises similarly, and stays above it across essentially the whole
spectrum: the same $Z$-versus-$\gamma$ ordering as in $W^+h$
(\autoref{sec:val-pairs}). As in $W^+h$, the $\nu_\mu\mu^+$ contribution
has no EVA counterpart and enters only the \LePDF\ total.

\subsubsection{$ZW^+$ production}
\label{sec:val-zw}

\begin{figure}[h!]
  \centering
  \includegraphics[width=0.48\textwidth]{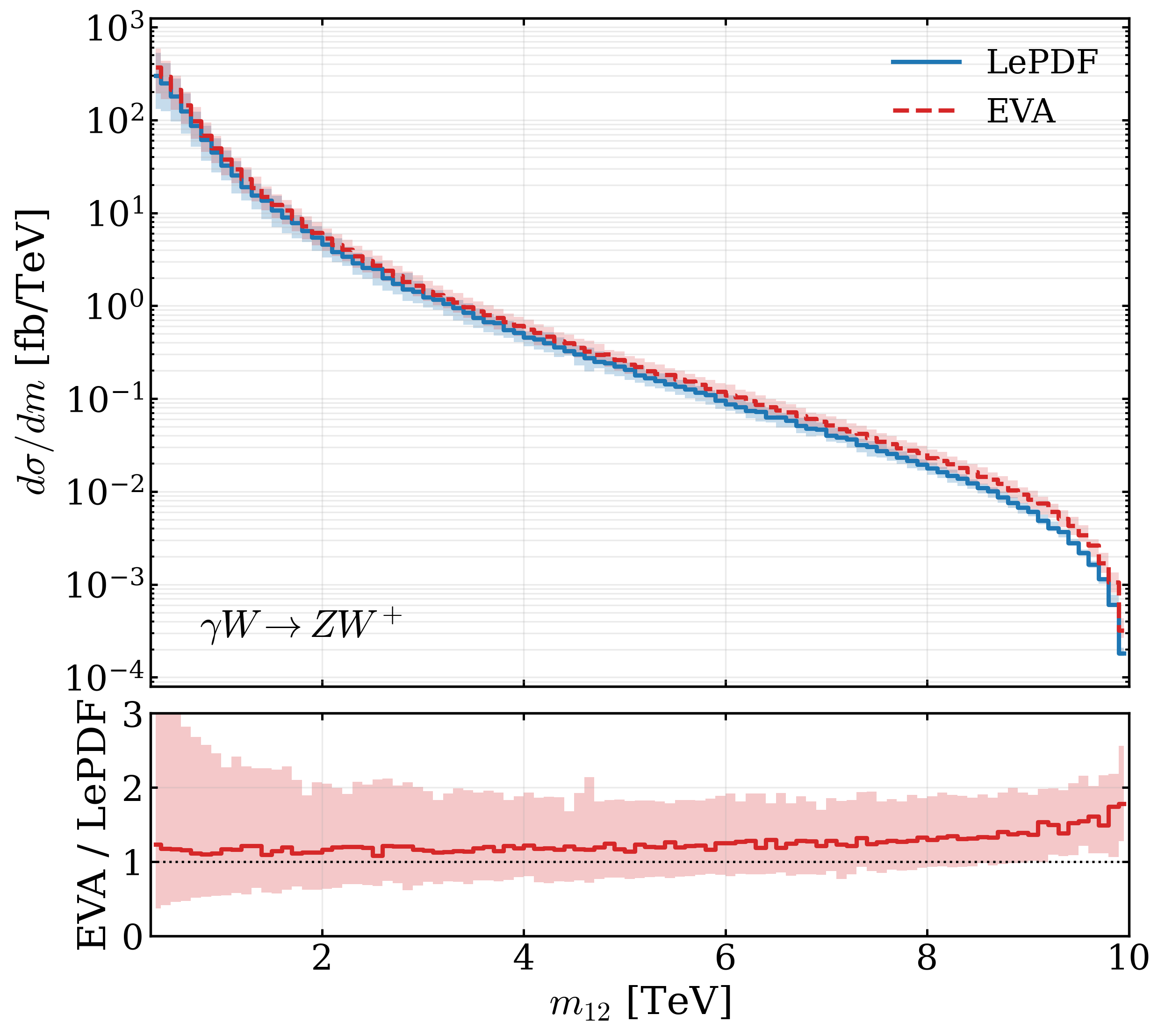}
  \includegraphics[width=0.48\textwidth]{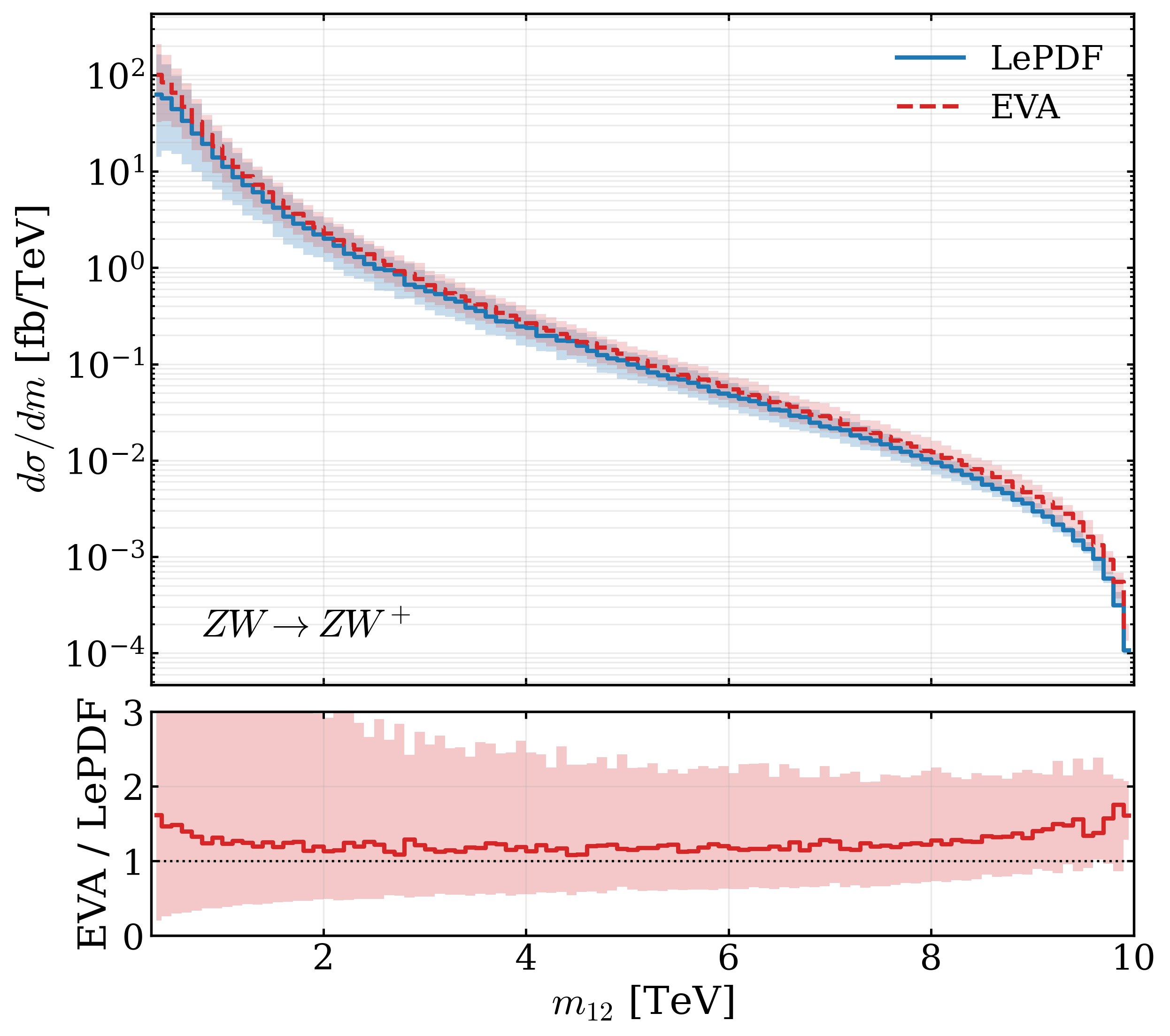}\\
  \includegraphics[width=0.48\textwidth]{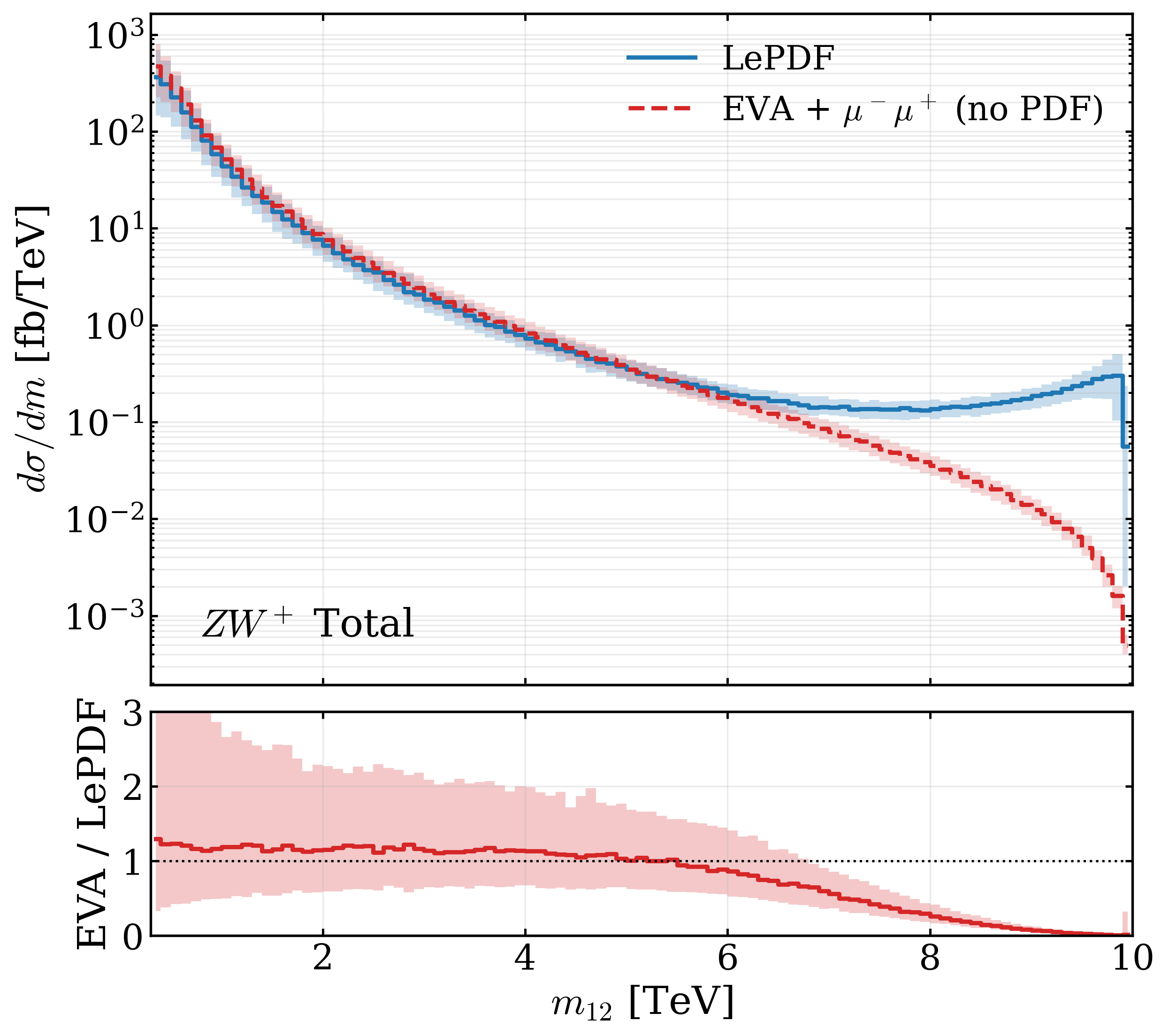}
  \includegraphics[width=0.48\textwidth]{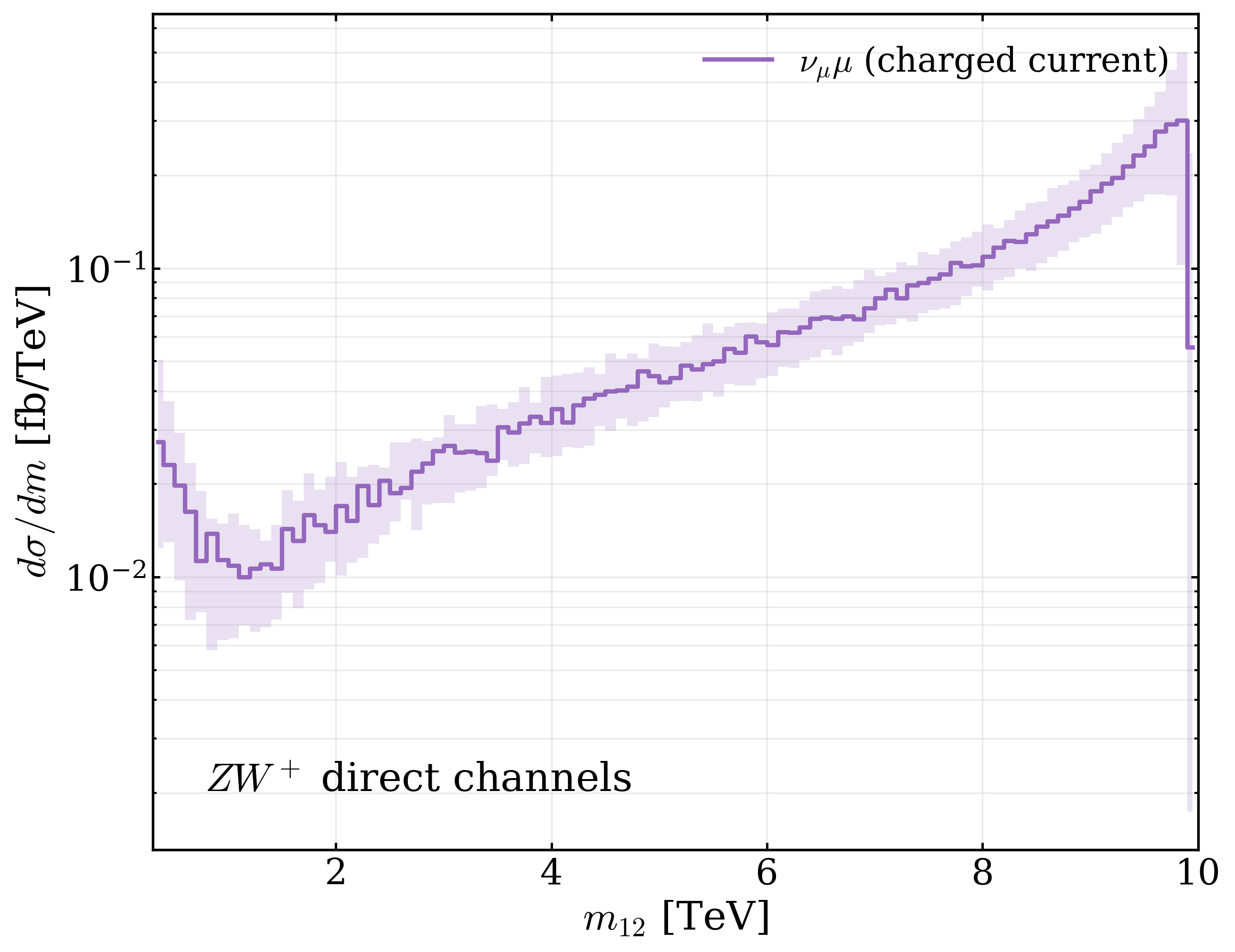}

  \caption{$d\sigma/dm_{Z W^+}$ for $\mu^+\mu^-\to Z W^+$ at
  10~TeV: $\gamma W$ fusion (top left), $ZW$ fusion (top right), and total (bottom left), \LePDF\ (blue) vs.\ EVA (red), similar to \autoref{fig:val-aa}. Bottom right panel shows \LePDF-only
  $\nu_\mu\mu^+$ contribution.}
  \label{fig:val-zw}
\end{figure}

$\mu^+\mu^-\to ZW^+$ has the same channel structure as $\gamma W^+$ above
($\gamma W$-fusion, $ZW$-fusion, and a $\nu_\mu\mu^+$ charged-current
contribution). The integrated totals in \autoref{tab:val-zw} follow the same pattern as
$\gamma W^+$ and $W^+h$: EVA runs above \LePDF\  in every channel, with the
$Z$-induced fusion channel showing a somewhat larger ratio than
the photon-induced one, consistent with the ordering discussed in
\autoref{sec:val-pairs}. A differential ($m_{ZW}$-resolved) version of this
comparison, analogous to \autoref{fig:val-aw}, is given by \autoref{fig:val-zw}.

\begin{table}[h]
\renewcommand{\arraystretch}{1.2}
  \centering
  \begin{tabular}{lccc}
    \hline
    Channel & $\sigma$ (\LePDF) [fb] & $\sigma$ (EVA) [fb] & Ratio (EVA/\LePDF) \\
    \hline
    $\gamma W$ fusion & $123.6^{+70.3}_{-56.7}$       & $145^{+65.5}_{-57.2}$ & 1.17 \\
    $ZW$ fusion       & $32.96^{+36.3}_{-20.9}$      & $46.3^{+36.4}_{-25.6}$ & 1.4 \\
    $\nu_\mu\mu^+$    & $0.67^{+0.214}_{-0.19}$    & ---                    & --- \\
    \hline
    Total             & $157.3^{+107}_{-77.8}$        & $191^{+102}_{-82.8}$  & 1.21 \\
    \hline
  \end{tabular}
  \caption{$ZW^+$ cross-sections at a 10~TeV $\mu^+\mu^-$ collider, \LePDF\
  vs.\ EVA, similar to \autoref{tab:val-aa}.}
  \label{tab:val-zw}
\end{table}

\subsection{Effect of Polarization of Vector Bosons in VBF}
\label{sec:val-pol}

To show the effect of the vector boson polarization on the cross-section and on its scale uncertainty, we split $W^+W^-$ fusion, the dominant fusion channel, into the helicities of the two fusing $W$ bosons, for two final states: $hh$, produced mostly by longitudinal $W$ bosons, and $ZZ$, produced mostly by transverse ones. The results are given in \autoref{tab:polww}, together with the corresponding EVA rates, since the EVA implementation in \MG\ also resolves the helicities of the vector bosons.
In \LePDF\ the scale uncertainty is much larger for transverse than for longitudinal $W$ bosons, in agreement with Ref.~\cite{Garosi:2023bvq}. The longitudinal distribution is dominated by the ultra-collinear splitting~\cite{Chen:2016wkt} of the muon and does not grow logarithmically with $Q$: the $W_LW_L$ rates change by less than $1\%$ when the scale is increased by a factor of two, and by about $12\%$ when it is reduced by a factor of two, where the factorization scale of the lowest-mass events approaches $m_W$. In contrast, the transverse densities grow logarithmically with the scale: the $W_TW_T$ rates roughly double when the scale is increased by a factor of two. In EVA, the longitudinal flux has negligible scale dependence, while the transverse fluxes depend logarithmically on the factorization scale through terms of the form $\ln(\mu^2/m_W^2)$. The mixed-helicity contributions exhibit an intermediate scale dependence, depending on which leg dominates.
The EVA/\LePDF\ ratios also show a clear dependence on the initial-state helicities, as anticipated from the discussion in \autoref{sec:val-pairs}: about $1.09$ for $W_LW_L$ and $1.45$--$1.51$ for $W_TW_T$ in both final states, with the mixed-helicity contributions close to the geometric mean of the two. The excess therefore factorizes leg by leg, as expected if it lies in the fluxes rather than in the hard process. Weighted by the helicity composition of each final state, these ratios reproduce the integrated values of $1.12$ for $hh$ and $1.48$ for $ZZ$ in \autoref{tab:val-hh} and \autoref{tab:val-zz}.
The small scale uncertainty of the $\gamma W^+\to W^+h$ channel (\autoref{fig:val-wh}) has a related origin: the photon flux carries $\ln(Q^2/m_\mu^2)$, which is already large, so a factor-2 change of scale shifts it by only a few percent, whereas the transverse $Z$ flux carries the much smaller $\ln(Q^2/m_Z^2)$.

\begin{table}[h!]
    \centering
    \renewcommand{\arraystretch}{1.3}
    \resizebox{\textwidth}{!}{
    \begin{tabular}{lcccccc}
        \toprule
        & \multicolumn{3}{c}{$W^+W^-\to hh$ [fb]} & \multicolumn{3}{c}{$W^+W^-\to ZZ$ [fb]} \\
        \cmidrule(lr){2-4} \cmidrule(lr){5-7}
        Fusing $W$ helicities & \LePDF & EVA & Ratio & \LePDF & EVA & Ratio \\
        \midrule
        $W_L W_L$           & $1.023^{+0.006}_{-0.118}$ & $1.12^{+0.00}_{-0.00}$    & 1.09
                                 & $0.840^{+0.004}_{-0.113}$ & $0.92^{+0.00}_{-0.00}$    & 1.09 \\
        $W_T W_T$           & $0.095^{+0.095}_{-0.058}$ & $0.138^{+0.110}_{-0.076}$ & 1.45
                                 & $111^{+124}_{-72}$        & $168^{+142}_{-97}$        & 1.51 \\
        $W_L W_T + W_T W_L$ & $5.5^{+3.1}_{-2.9}\times10^{-4}$ & $7.2^{+3.0}_{-3.0}\times10^{-4}$ & 1.32
                                 & $16.8^{+8.1}_{-7.8}$      & $21.8^{+8.2}_{-8.2}$      & 1.30 \\
        \midrule
        Sum                 & $1.119^{+0.101}_{-0.177}$ & $1.258^{+0.115}_{-0.073}$ & 1.12
                                 & $129^{+132}_{-80}$        & $190^{+150}_{-106}$       & 1.48 \\
        \bottomrule
    \end{tabular}
    }
        \caption{$W^+W^-$-fusion contributions to $hh$ and $ZZ$ production at 10~TeV, split by the helicities of the fusing $W$ bosons, \LePDF\ vs.\ EVA. Central values are for $\mu_F=\mu_R=\sqrt{\hat s}$, and the superscript and subscript give the change for scale factors $2$ and $0.5$. The mixed row sums both helicity assignments. Only the dominant beam ordering ($W^-$ from the $\mu^-$ beam) is included; the other contributes below $1\%$. The central sums agree with the $W^+W^-$-fusion rows of \autoref{tab:val-hh} and \autoref{tab:val-zz} to $\sim 1\%$.}
        \label{tab:polww}
\end{table}

A natural extension of this comparative analysis is to include the full matrix-element (ME) calculation of the same diboson processes in \MG, and to determine the scales and cuts at which it agrees with \LePDF\ and with EVA. Ref.~\cite{Dahlen:2025udl} compares full ME and EVA in \textsc{WHIZARD} \cite{Kilian:2007gr}, concluding that no universal, process-independent choice of scales and cuts guarantees a fixed level of agreement between the two. Ref.~\cite{Han:2026edr} extends this to a three-way comparison of full ME, EVA and electroweak PDFs, also in \textsc{WHIZARD}, and finds that both approximations describe longitudinal-boson fusion well above partonic masses of about 1~TeV. We defer the same three-way comparison in \MG\ with \LePDF, for the final states of this section, to future work, which will test whether these conclusions carry over to \LePDF\ and cross-check the two PDF sets on common processes.

\subsection{QCD dijet production: the hadronic content of the muon}
\label{sec:val-qcd}

Although muons carry no colour charge, higher-order QED/EW splittings
dynamically generate a quark and gluon content inside the muon PDF. The photon radiated in $\mu^-\to\mu^-\gamma$ can itself split as $\gamma\to q\bar q$, seeding a partonic content that evolves under ordinary QCD DGLAP dynamics once the factorization scale exceeds $Q_\mathrm{QCD}$, the scale at which QCD evolution is switched on (a choice that carries a non-perturbative uncertainty~\cite{Han:2021kes}) -- a mechanism conceptually analogous to the hadronic structure of the
photon and highlighted as a calculable feature of high-energy lepton collisions in Refs.~\cite{Han:2021kes,Frixione:2023gmf,Garosi:2023bvq}. Above the electroweak scale, massive electroweak gauge bosons can provide additional contributions to the quark and gluon distributions~\cite{Garosi:2023bvq}. Despite the small momentum fraction it carries, this content produces dijet rates of about 2~pb (\autoref{tab:val-qcd}) at a 10~TeV muon collider, owing to collinear and soft enhancements in the gluon exchange channels, making it an important, process-independent background for any measurement relying on hadronic final states -- as demonstrated explicitly by Ref.~\cite{Bella:2026erz}, where it enters directly as a background to their proposed $W$-boson-mass and CKM-matrix-element measurement from hadronic $W$ decays at a 10~TeV muon collider.

We compute the eight leading-order $2\to2$ QCD partonic processes that can
proceed through the quark and gluon content of the muon,
\[
qq\to qq,\quad q\bar q\to q\bar q,\quad \bar q\bar q\to\bar q\bar q,\quad
q\bar q\to gg,\quad gq\to gq,\quad g\bar q\to g\bar q,\quad gg\to q\bar q,
\quad gg\to gg,
\]
at 3 and 10~TeV $\mu^+\mu^-$ colliders, using the full polarized \LePDF\
implementation employed throughout this work.\footnote{Direct ($\gamma\gamma\to q\bar q$) and single-resolved ($\gamma q$, $\gamma g$) photon-initiated dijet production is not included here and contributes in addition. Jet rates at TeV energies including photon-initiated contributions were estimated in Ref.~\cite{Han:2021kes}.} The factorization and
renormalization scale is set to $\mu_F=\mu_R=\sqrt{\hat s}/2$, and we impose a
generation-level cut of $p_T>20$~GeV and a rapidity cut of $|\eta| < 2.44$ on all final-state partons. This is the setup of Ref.~\cite{Bella:2026erz}, where the scale follows the prescription of Ref.~\cite{Han:2021kes} and the rapidity cut corresponds to the muon collider detector's proposed coverage (X. Wang, e-mail communication). With it, and the $q\bar q\to gg$ channel taken with the quark from the $\mu^-$ beam only, our 10~TeV rates agree with those of Ref.~\cite{Bella:2026erz} to better than 1\% in every channel.
For this background estimate, Ref.~\cite{Bella:2026erz} uses unpolarized muon PDFs: although the authors acknowledge that the partonic content of the muon is intrinsically polarized, they argue that the unpolarized treatment is a good approximation for scales not far above $m_W$, and simplifies the interface with \MG. The \LePDF\ grids bear this out: the quark and gluon densities are exactly helicity-symmetric below the electroweak scale, and polarize only above it, through chiral $W$ and $Z$ splittings. Our calculation retains the full polarized fold, but the scales that dominate this dijet selection lie mostly below the electroweak scale, where the densities are helicity-symmetric, so the comparison below tests our implementation rather than this approximation. The resulting cross-sections are collected in \autoref{tab:val-qcd}, showing that our 10~TeV results are consistent with theirs within 1\%,
process by process, confirming the correct implementation of the QCD- and QED-induced parton content of the \LePDF\  grids in our framework. 
The corresponding 3~TeV rates, for this set of processes and cuts, are provided here as an additional benchmark.

\begin{table}[htbp]
\renewcommand{\arraystretch}{1.2}
  \centering
  \begin{tabular}{lccc}
    \hline
    Process & $\sigma$ (3~TeV) [fb] & $\sigma$ (10~TeV) [fb] & Ref.~\cite{Bella:2026erz} (10~TeV) [fb] \\
    \hline
    $qq\to qq$                       & 46 & 74 & 74 \\
    $q\bar q\to q\bar q$             & 98 & 158 & 157 \\
    $\bar q\bar q\to\bar q\bar q$    & 46 & 74 & 74 \\
    $q\bar q\to gg$                  & 1.6 & 2.5 & 2.5 \\
    $gq\to gq$                       & 188 & 530 & 529 \\
    $g\bar q\to g\bar q$             & 188 & 530 & 529 \\
    $gg\to q\bar q$                  & 6 & 30 & 30 \\
    $gg\to gg$                       & 159 & 827 & 824 \\
    \hline
    Total                            & 732.6 &  2225.5 & 2219.5 \\
    \hline
  \end{tabular}
  \caption{Cross-sections for QCD dijet production from the hadronic
  content of the muon at 3 and 10~TeV $\mu^+\mu^-$ colliders, for
  final-state partons with $p_T>20$~GeV and $|\eta|<2.44$. The last column gives the
  10~TeV values of Ref.~\cite{Bella:2026erz} (their Table~2); its total
  is the sum of their entries.}
  \label{tab:val-qcd}
\end{table}

\subsection{QCD dijet production: After Showering and Hadronization}
\label{sec:val-pythia}

The parton-level rates of \autoref{sec:val-qcd} test how the quark and gluon content of the muon enters the hard process. We now take the same eight 10~TeV samples through parton showering and hadronization, using the resolved-lepton beam remnant prescription described in \autoref{sec:resolved_lepton_pythia}, and reconstruct hadron-level jets. This is the first end-to-end application of the full \MG\ $+$ \Pythia\ chain to a resolved-lepton beam in this work.

\vspace{0.5cm}
\noindent
\textbf{Event generation:} For each channel of \autoref{tab:val-qcd} we generate the unweighted events with the patched \MG, using the 6FS \LePDF\ grids of the $\mu^-$ and $\mu^+$ on the two beams, $x_{\rm safe}=0.99$, and five massless quark flavours ($u,d,s,c,b$). The scale choice and generation cuts are as mentioned in \autoref{sec:val-qcd}:
$\mu_F=\mu_R=\sqrt{\hat s}/2$, and $p_T>20$~GeV and $|\eta|<2.44$ for both final-state partons, with no $\Delta R$ or invariant mass requirement. The mixed quark-gluon channels and $q\bar q\to q\bar q$ are generated with both beam orderings, while $q\bar q\to gg$ is generated with the quark drawn from the $\mu^-$ beam, as in \autoref{tab:val-qcd}.

\vspace{0.5cm}
\noindent
\textbf{Shower and hadronization:} The Les Houches event (LHE) files are passed to \Pythia~8.317 through our patched version of the \MG--\Pythia\ interface (\autoref{app:pythiapatch}), with the resolved-lepton remnant switched on for both beams (\texttt{LEPDF:resolvedBeamA} and \texttt{LEPDF:resolvedBeamB}). The interface sets these options automatically whenever \texttt{lepdf1} or \texttt{lepdf2} is active in the run card, and points \texttt{LEPDF:photonGridA} and \texttt{LEPDF:photonGridB} to the same \LePDF\ grid files used for the hard process. The companion distributions of Eqs.~\eqref{eq:lepton_companion} and~\eqref{eq:gluon_companion_distribution}
are therefore built from the same photon density that generated the event. Initial-state radiation and multiparton interactions are switched off (\texttt{PartonLevel:ISR = off},
\texttt{PartonLevel:MPI = off}), together with \texttt{Check:beams}, because \Pythia\ cannot backward-evolve with a helicity-resolved lepton PDF. The hadron-level events therefore contain no exclusive initial-state emissions (the hard system has zero transverse momentum) and no underlying event from the hadronic content of the muon. Final-state radiation,
string fragmentation and hadron decays are left at their \Pythia\
defaults.

\vspace{0.5cm}
\noindent
\textbf{Jet reconstruction:} Jets are clustered from all stable final-state particles except neutrinos, with the anti-$k_t$
algorithm~\cite{Cacciari:2008gp} with $R=0.4$, using \textsc{FastJet} \cite{Cacciari:2011ma}. We keep jets with $p_T>20$~GeV and $|\eta|<2.44$, mirroring the partonic cuts,
require at least two of them, and build $m_{jj}$ from the two leading jets. At parton level, the two outgoing partons of the $2\to2$ process play the role of the jets. 

\begin{figure}[h!]
  \centering
  \includegraphics[width=\textwidth]{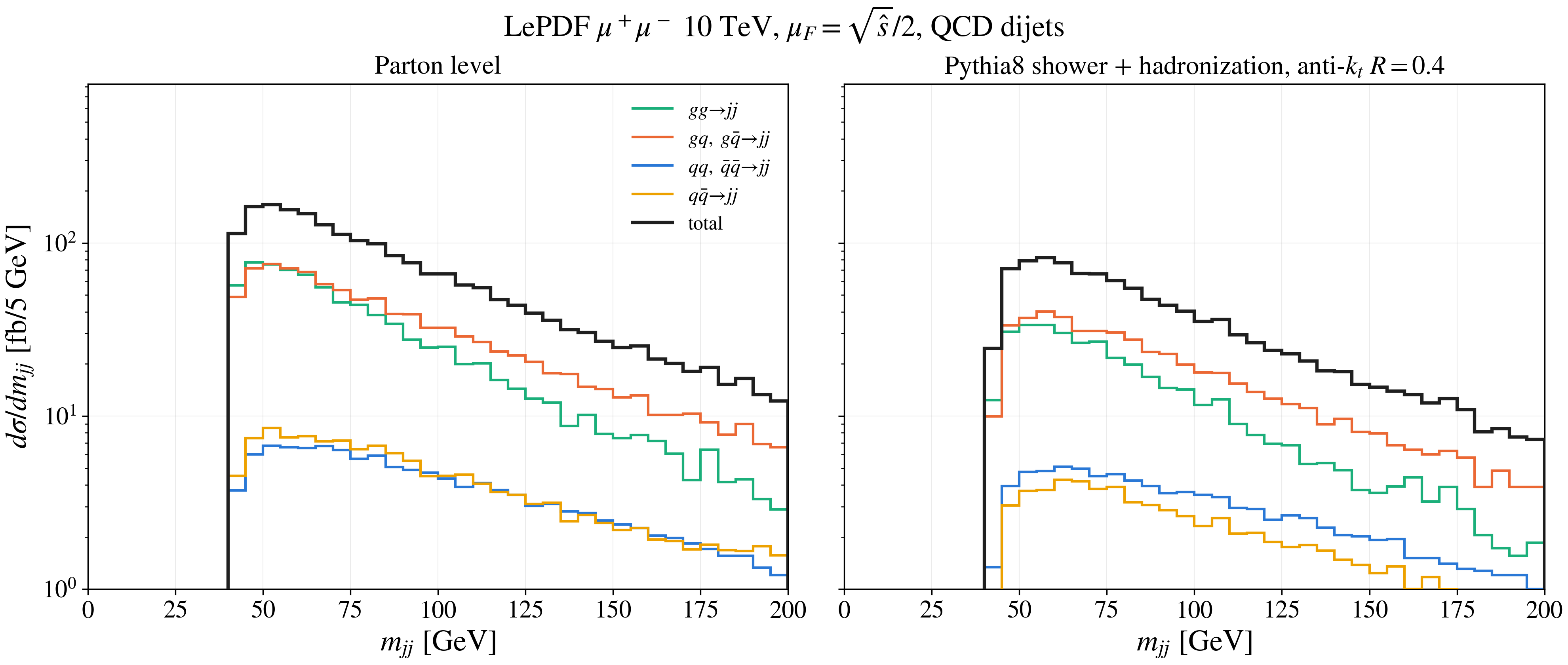}
  \caption{Dijet invariant mass in QCD dijet production from the hadronic content of the muon at a 10~TeV $\mu^+\mu^-$ collider, with $\mu_F=\mu_R=\sqrt{\hat s}/2$. Left: parton level. Right: after \Pythia~8 showering and hadronization with the resolved-lepton beam remnant.}
  \label{fig:val-qcd-mjj}
\end{figure}

\begin{figure}[h!]
  \centering
  \includegraphics[width=\textwidth]{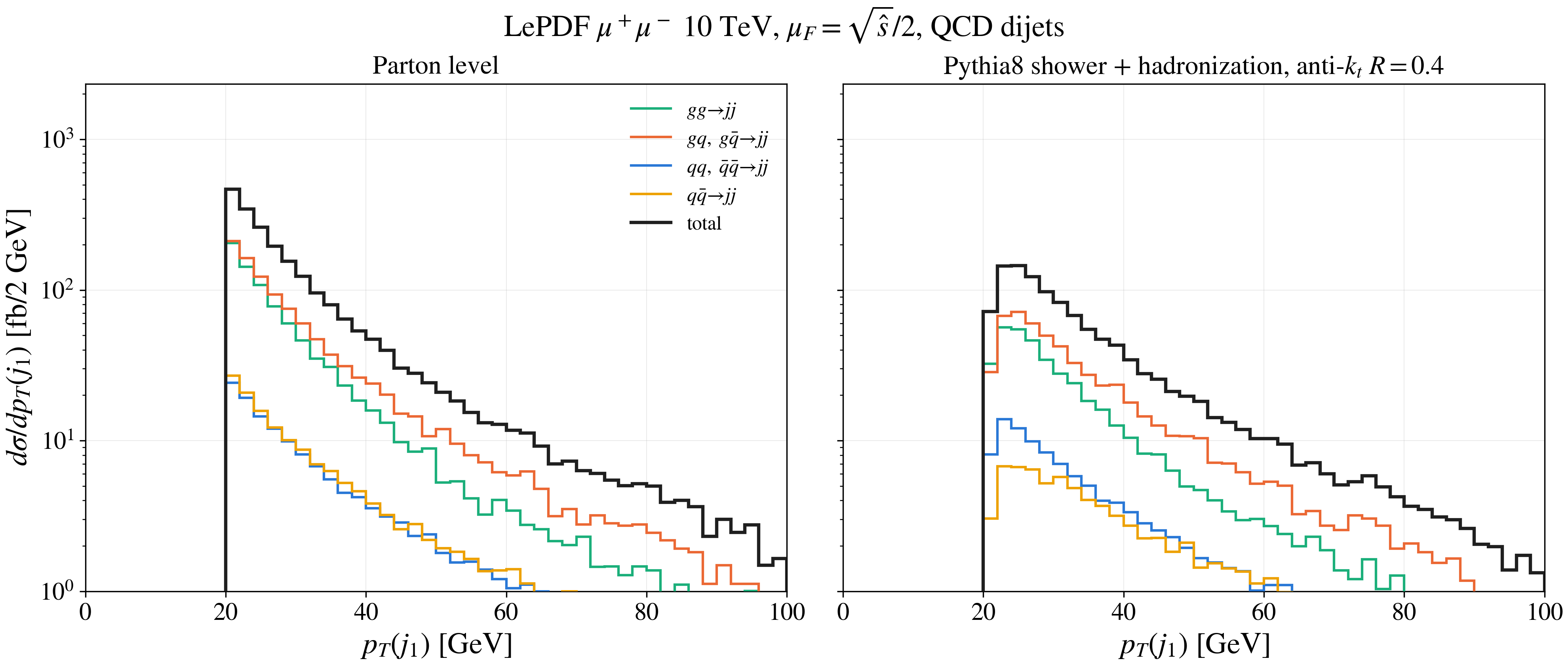}
  \caption{Transverse momentum of the leading jet, for the same samples, selection and layout as \autoref{fig:val-qcd-mjj}. At parton level, the two outgoing partons have equal $p_T$.}
  \label{fig:val-qcd-pt}
\end{figure}

\vspace{0.5cm}
\noindent
\textbf{Results:} \autoref{fig:val-qcd-mjj} and~\autoref{fig:val-qcd-pt} show the dijet invariant mass and the leading-jet $p_T$ at parton level (left) and after showering and hadronization (right). Requiring two hadron-level jets keeps $\sim54\%$ of the parton-level events (with ISR and MPI switched off; the underlying event would add energy to the jet cones and change this fraction). The loss is large because the partonic spectrum peaks just above the generation cut: in every channel half of the events have parton $p_T$ below 25--30~GeV, so even a small $p_T$ loss outside
the $R=0.4$ cone pushes a jet below 20~GeV.

The $m_{jj}$ distribution at parton level has a sharp lower edge at $2p_{T,\rm min}=40$~GeV. Showering smears this edge and moves the peak by
one bin, from 50--55 to 55--60~GeV. Away from threshold, each group keeps its parton-level shape but is rescaled by its own selection efficiency. As a result, $gq,\,g\bar q\to jj$ (red) overtakes $gg\to jj$ (green) near the peak, because gluon jets radiate more ($C_A>C_F$) and lose more transverse momentum outside the $R=0.4$ cone. Similarly, $q\bar q\to jj$ (orange), which slightly exceeds $qq,\,\bar q\bar q\to jj$ (blue) at low $m_{jj}$ at parton level, falls below it. The $gg\to jj$ group falls most steeply with $m_{jj}$, consistent with the gluon content of the muon being softer than its quark content, since in the dominant photon-induced evolution sequence it arises one splitting later in the evolution. At parton level, the two outgoing partons have equal $p_T$, and the spectrum rises steeply towards the 20~GeV cut. After
showering, the leading jet $p_T$ distribution is smeared and peaks at 24--26~GeV: the subleading jet must also pass the 20~GeV cut, and the leading jet carries at least as much $p_T$, so events with both jets just above the cut are depleted.

These observables are dominated by the hard interaction, the regime in which the remnant prescription is expected to be most robust (\autoref{subsec:limitations_resolved_lepton}). They demonstrate that the full chain runs and that the colour flow closes, but they do not test the forward remnant itself, which lies far outside $|\eta|<2.44$. Since ISR is not regenerated, the hadron-level spectra contain no exclusive initial-state emission, and the hard system carries no recoil transverse momentum.

\section{Summary and Outlook} \label{sec:summary}

The advent of proposals for a post-LHC lepton collider reaching multi-TeV energies and high luminosities calls for simulation tools that are faithful to the physics of these high-energy lepton beams. At these scales, the lepton no longer behaves like a point particle, instead requiring a treatment that allows one to draw photons, electroweak bosons, leptons, quarks and gluons out of it via their parton distribution functions. The DGLAP evolution above the electroweak scale leads the unpolarized initial-state lepton to develop a non-trivial polarization, resulting in calculable differences in the parton densities for different helicities of the lepton. To this end, Ref.~\cite{Garosi:2023bvq} introduced \LePDF: a complete set of helicity-resolved PDFs for lepton and antilepton beams, available in an LHAPDF6-style format extended with per-column helicity labels. Helicity-resolved lepton PDFs have only very recently been implemented in a general-purpose generator, \textsc{WHIZARD}, with the PDF set of Refs.~\cite{Han:2020uid,Han:2021kes} and at parton level~\cite{Han:2026edr}. In this work, we make \LePDF\ usable in \MG, enabling it to fold the parton flux separately for each helicity configuration directly inside the generator, not needing any external post-processing. In tandem with the parton-level modifications in \MG\, we extend this treatment to the hadronization and parton-shower level, in order to use it for faithful physics analyses. This is achieved by modifying \Pythia\ 8.3 to recognize a resolved lepton beam, parsing the \LePDF\ grid to reconstruct the beam remnants with consistently correlated momenta, flavour and colour.

Acknowledging its promise to reach multi-TeV energies with high luminosity, we focus our discussion on the muon collider in this work. At such energies, the muon collider acts essentially as an ``electroweak boson collider'', where the polarized PDF sees significant impact. After discussing the status of lepton PDFs in the literature and describing our formalism, we perform a few rigorous validation tests of our \LePDF\ implementation in \MG. The diboson production channels at the muon collider offer an excellent platform for the validation, where our vector boson-initiated processes are compared against the native, fixed-order (unresummed) EVA implementation of \MG. The diboson channels also receive contributions from direct lepton annihilation, dominated by the valence $\mu^+\mu^-$ pair with small sea-lepton and quark terms, and in some cases from an initial-state neutrino drawn from the muon beam, which the EVA implementation is incapable of generating. A demonstration of the \Pythia\ resolved lepton beam implementation is provided in terms of the QCD dijet production, with quarks and gluons from the muon beam as initial-state partons, and jet $p_T$ and dijet invariant mass distributions pre- and post-shower/hadronization.

\subsection{Known limitations}
\label{subsec:known_limitations}

The present implementation has the following limitations, which stem from the structure of \MG\ and \Pythia, the nature of \LePDF\ itself, and the minimal remnant model.
\begin{itemize}
\item \textbf{Interference PDFs.} We include only the diagonal \LePDF\ distributions and leave out the $Z/\gamma$ and $h/Z_L$ interference PDFs. These do not multiply a squared matrix element, but the interference between two amplitudes with different incoming particles, e.g.\ $2\,\mathrm{Re}[\mathcal M_\gamma\mathcal M_Z^*]$. \MG\ computes the $\gamma$- and $Z$-initiated amplitudes in separate subprocesses and never combines them, so including these terms would require new matrix-element code rather than a change to the PDF fold. The patch stops with an error if such a PDF is requested. In reference to \autoref{sec:val-wh}, for $W^+h$ the missing term is only $-2.6\%$~\cite{Marzocca:2024ica}, but this need not hold for other processes. A new particle with its own couplings would give a squared amplitude, not the interference. A working construction adds to the model an auxiliary particle $X$ that couples as $\gamma+Z$, so that $|\mathcal M_X|^2-|\mathcal M_\gamma|^2-|\mathcal M_Z|^2=2\,\mathrm{Re}[\mathcal M_\gamma\mathcal M_Z^*]$; folding this combination of three runs with the $Z/\gamma$ PDF gives the missing term, and $h/Z_L$ works in the same way. We keep this as a concrete future prospect of our implementation.
\item \textbf{Accuracy of the photon PDF.} The \LePDF\ photon is evolved at leading-logarithmic accuracy from leading-order initial conditions~\cite{Garosi:2023bvq}, lacking an $\mathcal{O}(\alpha)$ term $\propto(-2\ln{x}-1)$, which grows at small $x$~\cite{Frixione:2019lga}. At low scales this is a substantial effect: at $x=10^{-2}$ and $\mu_F=10$~GeV it would raise the photon PDF by a factor of about $1.9$. Photon-initiated rates, and the quark and gluon content generated from the photon, should therefore be read as LL estimates. This is a property of the grid rather than of the interface: a grid with NLL initial conditions would remove it without changes to the patch. The \EVA\ photon has the same LL approximation, so our \EVA\ comparisons in \autoref{sec:validation} do not test this.
\item \textbf{$W$ and $Z$ near the weak scale.} Treating $W$ and $Z$ as partons is only valid when the partonic mass $m_{12}$ is well above the weak scale. Near it, the \LePDF\ $W$ and $Z$ densities are small or zero (they vanish below $Q\simeq80$~GeV), so $W/Z$-initiated rates are underestimated. Processes such as on-shell single Higgs production, $VV\to h$, cannot be described at all, since $m_h<2m_W$, and require the full $\mu^+\mu^-\to\nu\bar\nu h$ calculation \cite{Forslund:2022xjq, Capdevilla:2024ydp}. Similarly, for processes of the $VV \to jj$ kind, the \LePDF\ underestimates the rates at smaller $m_{jj}$ values. Our boson-pair results of \autoref{sec:validation}, with $m_{12}>300$~GeV, lie well above this region.
\item \textbf{Shower and beam remnants.} Showering requires initial-state radiation and multiparton interactions to be switched off in \Pythia. The remnant is a minimal model (\autoref{subsec:limitations_resolved_lepton}): all remnants are exactly collinear with the beam, all quark and gluon content is attributed to photon splitting, and the gluon momentum sharing and flavour choice use the splitting kernel and $N_ce_q^2$ alone. Observables that depend directly on the remnant are therefore model dependent.
\item \textbf{Range of $x_{\rm safe}$.} The cutoff must stay below the last grid node before $x=1$, at $1-x\simeq4.4\times10^{-7}$ in all shipped grids, since beyond it the truncated number integrals include the grid's own interpolation towards the value stored at $x=1$. Close to this node, event generation is $10$--$30$ times slower than at $x_{\rm safe}=0.99$ and may not deliver the requested number of events (\autoref{fig:xsafe_scan}).
\end{itemize}

\subsection{Outlook}

Our implementation of helicity-resolved \LePDF\ in \MG\ with \Pythia\ shower capability opens up opportunities for phenomenologists to derive more faithful physics projections at high-energy lepton colliders, specifically a multi-TeV muon collider. Apart from the outlook that the present limitations provide, we also look forward to seeing the true impact of the muon PDF on precision measurements at the muon collider, especially in the presence of the QCD-initiated backgrounds that this setup allows us to consider, in a set of upcoming companion analyses.

\section*{Acknowledgement}

KG acknowledges support from the Department of Atomic Energy (DAE), Government of India, under Project Identification No. RIO 4004. The work of RS during the initial stage of this project was supported by the Anusandhan National Research Foundation (ANRF) under Grant No. CRG/2023/008234. During the final stage of the project, the work of RS was fully supported by the Anusandhan National Research Foundation, Advanced Research Grant (ANRF/ARG/2025/005801/PS).

SP acknowledges Federico Meloni and Xing Wang for useful e-mail communications regarding the QCD dijet production. DS thanks Francesco Garosi and Davide Pagani for useful discussions. 

The authors acknowledge the use of Claude Opus 5.5 by Anthropic for assistance with coding the patch, and editing and correcting parts of the manuscript. The contributions have been thoroughly verified by the authors.

\providecommand{\pT}{p_\perp}
\providecommand{\kT}{k_\perp}
\providecommand{\Pythia}{\textsc{Pythia}}
\providecommand{\LePDF}{LePDF}

\appendix

\clearpage
\newpage

\section{Running \MG\ for a resolved lepton beam}
\label{app:usage}

This appendix
documents every step required to install the patch, generate a process,
and configure a run card correctly for a resolved-lepton beam, together
with a complete reference for the seven new run-card parameters and for
the pre-existing \textsc{MG5\_aMC} parameters that must be changed
from their ordinary, proton-collider defaults.

\subsection{Installing the patch}
\label{app:installation}

The implementation is distributed as a single public repository, \url{https://github.com/snehashishep/lepdf_mg5_patch}, containing the twelve modified \textsc{MG5\_aMC} files of \autoref{tab:filelist} (\autoref{app:implementation}) and the new grid-reading module and catalogue of \autoref{app:lepdfinterface}; the six patched
\Pythia~8.317 files of \autoref{tab:pythiafilelist}
(\autoref{app:pythiapatch}); and an installer script \texttt{install\_lepdf\_stack.sh}, alongside a set of example scripts. Only an unmodified \textsc{MG5\_aMC} v3.5.16
need be obtained separately. Everything else is retrieved
automatically during installation: the \LePDF\ grid
data~\cite{Garosi:2023bvq}, the \Pythia~8.317
source, HepMC2~\cite{Dobbs:2001ck}, HepMC3~\cite{Buckley:2019xhk} and the \textsc{MG5\_aMC}--Pythia8 interface. To install:

\begin{enumerate}

\item Clone the repository:
\begin{lstlisting}[style=cardfile]
git clone https://github.com/snehashishep/lepdf_mg5_patch.git
\end{lstlisting}
This will download \texttt{install\_lepdf\_stack.sh} together with the
\textsc{MG5\_aMC} and  \Pythia\ beam-remnant patches, and some example scripts.
\item Obtain an unmodified
\textsc{MG5\_aMC} v3.5.16 installation separately, following the
standard instructions at \url{https://launchpad.net/mg5amcnlo}.
\item Run the installer from the cloned directory:
\begin{lstlisting}[style=cardfile]
cd lepdf_mg5_patch
./install_lepdf_stack.sh
\end{lstlisting}
It checks for the required build tools and asks which of two things to
install: the \textsc{MG5\_aMC} patch alone, sufficient to generate
resolved-lepton LHE files (\autoref{app:steps}) for showering
elsewhere; or the full stack, which additionally builds Pythia~8.317
with the beam-remnant patch and the \textsc{MG5\_aMC}--Pythia8
interface, so that \texttt{launch} with \texttt{shower=Pythia8}
produces a showered event file directly. It then lists every package
the chosen option needs and where each is obtained from, asks whether to
fetch the public ones itself or have them supplied by hand, and finally
asks for the path to the \textsc{MG5\_aMC} installation. The same full stack install can be run without prompts (and number of jobs as per requirement):

\begin{lstlisting}[style=cardfile]
./install_lepdf_stack.sh --option 2 --mg5dir /path/to/MG5_aMC_v3_5_16 --fetch auto --jobs 8
\end{lstlisting}

\end{enumerate}

\subsection{New run-card parameters: purpose, defaults, and choices}
\label{app:newparams}
\label{app:runcardreference}

\autoref{tab:runcardparams} lists all seven new run-card parameters.
All seven are registered through the ordinary, always-substituted
run-card template mechanism (\autoref{app:runcardtemplate}), and
appear automatically, with their default values, in every freshly
generated \texttt{run\_card.dat}, as listed in \autoref{tab:runcardparams}. Two further run-card parameters are affected.
\texttt{pdlabel} must be set to \texttt{none} for every \LePDF-active beam
(\autoref{tab:existingparams}). \textsc{MG5\_aMC}'s own reset of
\texttt{pdlabel} to \texttt{none} is kept only for runs with no PDF on
either beam ($\texttt{lpp1}=\texttt{lpp2}=0$), so that it never acts on a
\LePDF\ beam (\autoref{app:pdfwrapbug}).
\texttt{use\_syst} is forced to \texttt{False} whenever \texttt{lepdf1}
or \texttt{lepdf2} is \texttt{True} (\autoref{app:incompatibility}),
since \textsc{MG5\_aMC}'s systematics module does not support
helicity-resolved fluxes; this needs no manual editing.

\begin{table}[h]
\begin{tabular}{p{2.5cm}p{1.2cm}p{1.7cm}p{9.7cm}}
\hline\hline
Parameter & Type & Default & Purpose and possible choices \\
\hline
\texttt{lepdf1}, \texttt{lepdf2}
& bool & \texttt{False}
& Activates the polarized fold (Eq.~\eqref{eq:polarizedT}) for this beam. \texttt{False}
(default): this beam's physics is completely unmodified, ordinary
\textsc{MG5\_aMC} behaviour. \texttt{True}: this beam draws its flux from
a helicity-resolved \LePDF\ grid instead of an ordinary PDF. \\
\texttt{lepdf\_id1}, \texttt{lepdf\_id2}
& int & $0$
& Catalogue number selecting this beam's grid from the eight entries of
the catalogue file (\autoref{app:catalog}): $1{=}\mu^-$, $2{=}\mu^+$, $3{=}\mu^-$
(5FS), $4{=}\mu^+$ (5FS), $5{=}e^-$, $6{=}e^+$, $7{=}e^-$ (5FS),
$8{=}e^+$ (5FS) (6FS unless a 5-flavour comparison is specifically
needed). $0$ (default) means ``not set''; a positive value is ignored
if the corresponding \texttt{lepdf\_file}$n$ below is non-blank. If
both are unset, the 6FS grid is chosen from \texttt{lpp}$n$: electron or
positron for $\pm3$, muon or antimuon for $\pm4$. \\
\texttt{lepdf\_file1}, \texttt{lepdf\_file2}
& string & (blank)
& Explicit grid file path for this beam (e.g.\
\texttt{LePDF\_mu\_6FS\_0000.dat}), taking priority over
\texttt{lepdf\_id}$n$ if non-blank. Use this to select a grid not yet
present in the catalogue, or to point at a hand-supplied grid in the
public file format (\autoref{app:dataformat}). \\
\texttt{lepdf\_xsafe}
& real & $0.99$
& The cutoff $x_{\rm safe}$ of Eq.~\eqref{eq:split}: the raw grid interpolation is
trusted below this value; at or above it, the chirality-calibrated
top-hat of Eqs.~\eqref{eq:split}--\eqref{eq:cmuLR} replaces it entirely. Must satisfy
$0<\texttt{lepdf\_xsafe}<1$; an out-of-range value is reset to the
default with a warning (\autoref{app:setrun-load}). Results do not depend on it for $10^{-2}\gtrsim1-x_{\rm safe}\gtrsim4.4\times10^{-7}$; values closer to $1$ make event generation slower (\autoref{fig:xsafe_scan}). \\
\hline\hline
\end{tabular}
\caption{The seven new run-card parameters introduced by this
implementation.}
\label{tab:runcardparams}
\end{table}

\subsection{Existing \MG\ run-card parameters that must be changed}
\label{app:existingparams}

{\sloppy
None of the seven parameters above are sufficient by themselves: several pre-existing parameters must be changed away from their default values
for a resolved-lepton run to be physically meaningful or, in some cases,
to run at all. \autoref{tab:existingparams} lists every such parameter
we identified.
\par}

\begin{table}[h!]
\begin{tabular}{p{5.5cm}p{9.6cm}}
\hline\hline
Parameter  & Value for \LePDF \\
\hline
\texttt{lpp1}, \texttt{lpp2}

& $+3$/$+4$ for an $e^-$/$\mu^-$ beam and $-3$/$-4$ for an $e^+$/$\mu^+$ beam (\textsc{MG5\_aMC}'s convention: the sign is opposite to the charge). \\
\texttt{pdlabel}, \texttt{pdlabel1}, \texttt{pdlabel2}
& \texttt{none}, set explicitly for any \LePDF-active beam. \\
\hline\hline
\end{tabular}
\caption{Pre-existing \textsc{MG5\_aMC} run-card parameters that must be
changed for a resolved
lepton-beam run.}
\label{tab:existingparams}
\end{table}

\subsection{Generating a process}
\label{app:steps}

\begin{enumerate}
\item Launch \textsc{MG5\_aMC}, \textbf{switch off subprocess grouping},
and define the process:
\begin{lstlisting}[style=cardfile]
cd /path/to/MG5_aMC_v3_5_16
./bin/mg5_aMC
MG5_aMC> set group_subprocesses False
MG5_aMC> generate <process definition>
\end{lstlisting}
This setting is mandatory for any run with \texttt{lepdf1} or
\texttt{lepdf2} active. The polarized fold takes the initial-state PDG codes from one process per matrix element. With grouped output, processes that share a matrix element, for example $e^-e^+$ and $\mu^-\mu^+$ generated from one multiparticle label, are all folded with the densities of one of them, so the cross-section would be wrong. A launch with \texttt{lepdf1} or \texttt{lepdf2} active on grouped output therefore stops with an error.
\item Output the process \textbf{with \texttt{--hel\_recycling=False}}:
\begin{lstlisting}[style=cardfile]
MG5_aMC> output <directory name> --hel_recycling=False
MG5_aMC> quit
\end{lstlisting}
\item Edit \texttt{<directory name>/Cards/run\_card.dat}: set the seven
new parameters of \autoref{tab:runcardparams} and the pre-existing
parameters of \autoref{tab:existingparams} appropriately for the
collider and process under study.
\item Generate events in the ordinary way:
\begin{lstlisting}[style=cardfile]
cd <directory name>
./bin/generate_events -f
\end{lstlisting}
\end{enumerate}

\section{Modifications to the \MG\ source tree}
\label{app:implementation}
\label{app:runinc}\label{app:setrun}\label{app:setrun-load}\label{app:pdfwrapbug}\label{app:setrungen}\label{app:exporter}\label{app:getpdflines}\label{app:fold}\label{app:linksubfiles}\label{app:incompatibility}\label{app:grouping}\label{app:banner}\label{app:templates}\label{app:makefile}\label{app:declarations}\label{app:runcardtemplate}%

Twelve pre-existing \textsc{MG5\_aMC} v3.5.16 source files were modified
to implement the polarized fold of Eqs.~\eqref{eq:polarizedT}--\eqref{eq:Ieff}
and the $x_{\rm safe}$ boundary prescription of Eqs.~\eqref{eq:split}--\eqref{eq:cmuLR}.
Eighteen new files were also added -- the grid-reading module
\texttt{Template/LO/Source/lepdf\_interface.f}, its sixteen grid/\texttt{.info}
data files, and the catalogue \texttt{lepdf\_pdfsets.index} -- documented
separately, together with the physics kernel that reads them, in a
companion appendix. \autoref{tab:filelist} lists every modified file,
a brief description of each change, and its location in the patched
file; no new subroutine or function is defined in any of the twelve
files, all new callable code being confined to
\texttt{lepdf\_interface.f}.

{\sloppy
\begin{table*}
\centering\small
\begin{tabular}{@{}p{4.35cm}>{\raggedright\arraybackslash}p{9.0cm}>{\raggedright\arraybackslash}p{2.3cm}@{}}
\hline\hline
File & Modification & Location \\
\hline
\texttt{Template/LO/Source/}\newline\texttt{run.inc}
& New shared common block, \texttt{LEPDF\_ACTIVE(2)}: the per-beam
activation flag read everywhere the fold applies.
& 112--113 \\[4pt]
\texttt{Template/LO/Source/}\newline\texttt{setrun.f}
& Loads the grid(s) and validates $x_{\rm safe}$; corrects a
pre-existing bug that queried an external PDF for an \LePDF-active
beam; ignores the beam polarization (\texttt{polbeam}) on an
\LePDF-active beam; cross-checks \texttt{param\_card.dat} against the grid's own SM
parameters.
& 9; 41--45; 119--135; 156--163; 169--170; 181--188 \\[4pt]
\texttt{Template/LO/Source/}\newline\texttt{setrun\_gen.f}
& Same bug fix as \texttt{setrun.f}, for the \texttt{gensym}
executable's independent, manually parsed run card.
& 21; 79--86 \\[4pt]
\texttt{madgraph/iolibs/}\newline\texttt{export\_v4.py}
& Skips the ordinary flat-flux PDF lines for an \LePDF-active beam;
links seventeen of the new files (the grid and \texttt{.info} files and the catalogue) into every generated subprocess directory; injects the polarized fold into the generated Fortran (the \texttt{IDEN\_EFF} normalization is in the matrix-element templates below).
& 1770--1775; 4292--4309; 4673--4682 \\[4pt]
\texttt{madgraph/interface/}\newline\texttt{madgraph\_interface.py}
& Forwards the user's \texttt{group\_subprocesses} setting into
\texttt{HelasMultiProcessClass}, previously ignored.
& 8435 \\[4pt]
\texttt{madgraph/various/}\newline\texttt{banner.py}
& Registers the seven new run-card parameters; auto-disables
\texttt{use\_syst} when \LePDF\ is active.
& 3983--3996; 4320--4326 \\[4pt]
\texttt{madgraph/iolibs/}\newline\texttt{template\_files/}\newline\texttt{matrix\_madevent\_}\newline\texttt{v4.inc}
& Gains access to the grid reader and the activation flag; new
\texttt{IDEN\_EFF} variable implements the corrected normalization.
& 14--23; 52; 185--188 \\[4pt]
\texttt{madgraph/iolibs/}\newline\texttt{template\_files/}\newline\texttt{matrix\_madevent\_}\newline\texttt{group\_v4.inc}
& Same as the ungrouped template above, plus removal of two
common-block declarations made redundant (and, once redundant,
Fortran-illegal) by that same change.
& 14--23; 53; 237--240 \\[4pt]
\texttt{madgraph/iolibs/}\newline\texttt{template\_files/}\newline\texttt{madevent\_makefile\_}\newline\texttt{source}
& Adds the new Fortran module to the build, with an explicit
compile-order dependency.
& 17; 77 \\[4pt]
\texttt{madgraph/iolibs/}\newline\texttt{template\_files/}\newline\texttt{madevent\_symmetry.f}
& Declares the seven run-card parameters, required because this file
independently includes \texttt{run\_card.inc}.
& 63--66 \\[4pt]
\texttt{madgraph/iolibs/}\newline\texttt{template\_files/}\newline\texttt{madevent\_combine\_}\newline\texttt{events.f}
& Same declaration-only addition as \texttt{madevent\_symmetry.f}.
& 25--28 \\[4pt]
\texttt{Template/LO/Cards/}\newline\texttt{run\_card.dat}
& Inserts the seven new parameters into the always-visible run-card
template, immediately after \texttt{ebeam1}/\texttt{ebeam2}.
& 44--50 \\
\hline\hline
\end{tabular}
\caption{Pre-existing files modified to implement the polarized fold,
with line numbers in the patched file (one row per modified range,
counting code lines only, as shipped in the public patch repository).}
\label{tab:filelist}
\end{table*}
}

The physics content of the patch is concentrated at two points in
the generated matrix element. The first is written into it by
\texttt{export\_v4.py}, the second is part of the two matrix-element
templates. First, each active beam's contribution
to a fixed-helicity term $T_I$ (Eq.~\eqref{eq:Tdef}) is reweighted by
the corresponding \LePDF\ flux, implementing the sum of
Eq.~\eqref{eq:polarizedT} term by term; since the grid reader returns
$x\,f(x,Q)$ rather than the bare density \textsc{MG5\_aMC}'s own
convention requires, this reweighting divides by the beam's momentum
fraction at the point of use. Second, the flat spin-averaging
denominator is corrected to ${\cal I}_{\rm eff}$ of Eq.~\eqref{eq:Ieff},
dividing further by the number of helicity states $n_a$ for
each \LePDF-active beam; $n_a$ is obtained from \textsc{MG5\_aMC}'s own
generic helicity-counting machinery, which gives $n_a=2$ for every fermion, a neutrino included.
The \LePDF\ grids describe unpolarized beams and already contain the helicity content of every parton, so the beam polarization (\texttt{polbeam}) is ignored on an \LePDF-active beam. This matters for neutrinos: for a neutrino (antineutrino) initial state, \textsc{MG5\_aMC} by default sets that beam fully left-handed (right-handed), which doubles the populated helicity term and would count the neutrino's single helicity state twice once combined with ${\cal I}_{\rm eff}$. Each neutrino leg therefore contributes $f_\nu\,|\mathcal M(\nu_L)|^2$, with no spin-average factor, the convention of Refs.~\cite{Garosi:2023bvq,Marzocca:2024ica,Capdevilla:2024ydp}.

A further set of changes, listed in \autoref{tab:filelist}, makes
the generator behave correctly once \LePDF\ is active:
the unconditional call to an external PDF set (\texttt{pdfwrap}) is skipped
and \textsc{MG5\_aMC}'s automatic reset of \texttt{pdlabel} is restricted to
runs with no PDF on either beam, while \texttt{use\_syst} is forced to
\texttt{False}, since neither the external PDF interface nor the systematics
module has any notion of a helicity-resolved flux; and \texttt{param\_card.dat}'s $\alpha_s(M_Z)$
and SM masses are cross-checked against the values the loaded grid was
itself computed with.

\section{The \LePDF\ grid-reading module: \texttt{lepdf\_interface.f}}
\label{app:lepdfinterface}

{\sloppy
This is the only new physics-bearing code in the
implementation; every modification catalogued in \autoref{app:implementation} exists only to call it correctly. It is a
self-contained Fortran \texttt{MODULE} (\texttt{LEPDF\_MOD},
\texttt{Template/LO/Source/lepdf\_interface.f}, 938 lines) that parses
the public \LePDF\ grid file format directly, entirely independently
of LHAPDF. A new reader was required for two reasons: LHAPDF's own
interface returns a single number with no helicity argument, and the
public \LePDF\ grid reuses the same ordinary PDG code for both
helicity states of a given fermion (e.g.\ both the \texttt{muL} and
\texttt{muR} columns are tagged PDG $13$), violating the
one-flux-per-PDG-id assumption a standard LHAPDF installation requires.
The module holds, independently for up to two loaded grids, everything
needed to answer a single query, $x\,f_{i,h}(x,Q)$, without touching
disk again after the one-time load. \autoref{tab:lepdfroutines}
summarizes its main routines.%
\par}

\label{app:lepdfcolumn}\label{app:interferencecheck}\label{app:resolvelogic}\label{app:catalog}\label{app:datafiles}\label{app:dataformat}\label{app:lepdfxf}\label{app:computerescale}\label{app:smcheck}%
\begin{table*}
\centering\small
\begin{tabular}{@{}p{4.4cm}>{\raggedright\arraybackslash}p{11.2cm}@{}}
\hline\hline
Routine & Role \\
\hline
\texttt{LEPDF\_LOAD} & Parses a grid file into memory for one beam; called once per beam, from \texttt{LEPDF\_RESOLVE\_AND\_LOAD}. \\
\texttt{LEPDF\_XF} & Returns $x\,f(x,Q)$ for a given beam, PDG code, and helicity, by bilinear interpolation in $(\log_{10}x,\log_{10}Q)$; called once per beam for every helicity configuration at each phase-space point, from the generated matrix element; an $x$ exceeding $1$ by a rounding error is taken as $x=1$. \\
\texttt{LEPDF\_XF\_RAW} & The same interpolation with no $x_{\rm safe}$ top-hat correction; used internally by the calibration routine below to avoid it reading back its own not-yet-computed result. \\
\texttt{LEPDF\_COLUMN} & Locates the grid column matching a given (PDG, helicity) pair. \\
\texttt{LEPDF\_BUILD\_\allowbreak COLUMN\_MAP} & Builds that column map at load time from the grid file's own header rows, whose helicity tags are the physical helicities of all columns, antiparticles included, and are used unchanged. \\
\texttt{LEPDF\_IS\_UNSUPPORTED\_\allowbreak INTERFERENCE} & Flags the two composite $Z/\gamma$, $h/Z_L$ interference PDG codes (\autoref{sec:formalism}) for a run-time stop with an error message. \\
\texttt{LEPDF\_RESOLVE\_AND\_\allowbreak LOAD} & Implements the three-tier grid-selection priority of \autoref{app:runcardreference}: explicit file path, then catalogue id, then sign of \texttt{lpp}$n$. \\
\texttt{LEPDF\_CATALOG\_LOOKUP} & Looks up a catalogue id in \texttt{lepdf\_pdfsets.index}, the plain-text catalogue of the eight \LePDF\ v1.2 grids fetched by the installer. \\
\texttt{LEPDF\_COMPUTE\_RESCALE} & Computes the $x\to1$ endpoint weights from chirality conservation, Eqs.~\eqref{eq:cond1}--\eqref{eq:cmuLR}, once per beam at load time, with the truncated integrals summed on points spaced logarithmically in $1-x$ near $x=1$. \\
\texttt{LEPDF\_READ\_INFO} & Parses the grid's companion \texttt{.info} file for the Standard Model parameters used to compute it; non-fatal if absent. \\
\texttt{LEPDF\_READ\_PARAM\_\allowbreak CARD\_MASS} & Parses \texttt{param\_card.dat}'s SLHA \texttt{Block mass} section directly by PDG code. \\
\texttt{LEPDF\_CHECK\_SM\_\allowbreak PARAMS} & Cross-checks \texttt{param\_card.dat} against the grid's own parameters and adopts the grid's $\alpha_s(M_Z)$ on disagreement. \\
\texttt{LEPDF\_SET\_XSAFE} & Sets the module-level $x_{\rm safe}$ value; called from \texttt{setrun.f} before any grid is loaded. \\
\hline\hline
\end{tabular}
\caption{Main routines defined in \texttt{lepdf\_interface.f}; seven
low-level helpers (line parsing, interval look-up and parameter-mismatch
warnings) are not listed.
\texttt{LEPDF\_SET\_XSAFE}, \texttt{LEPDF\_RESOLVE\_AND\_LOAD} and
\texttt{LEPDF\_CHECK\_SM\_PARAMS} are called from \texttt{setrun.f}, and
\texttt{LEPDF\_XF} from the generated matrix element
(\autoref{app:implementation}); the remainder are internal.}
\label{tab:lepdfroutines}
\end{table*}

Two points in this module have direct bearing on the physics of
\autoref{sec:formalism} and are described here in addition to \autoref{tab:lepdfroutines}. First,
\texttt{LEPDF\_XF} returns $x\,f(x,Q)$, matching the grid file's own
storage convention, whereas \textsc{MG5\_aMC}'s own \texttt{PDG2PDF}
returns the bare $f(x,Q)$; every call to \texttt{LEPDF\_XF} at the
point of use (\autoref{app:implementation}) is accordingly divided by the beam's
momentum fraction, since omitting that division would not merely
mis-normalize the result by a constant but multiply every event by
its own, kinematics-dependent value of $x$. Second, for $x\ge x_{\rm
safe}$ the raw interpolated value is discarded and replaced by the
flat top-hat of Eq.~\eqref{eq:split},
\begin{equation}
x\,f(x,Q)\Big|_{x\ge x_{\rm safe}} = \frac{x\,c(Q)}{1-x_{\rm safe}},
\end{equation}
with $c(Q)$ the appropriate one of $c_{\mu_L}(Q)$, $c_{\mu_R}(Q)$; the
two chirality-conservation conditions of \autoref{sec:elastic} that fix these
coefficients are solved in closed form at each tabulated $Q$-node,
\begin{align}
c_{\mu_R}(Q) &= \max\!\big(0,\ \tfrac12 - N_R(Q) + N_{\bar R}(Q)\big), \nonumber\\
c_{\mu_L}(Q) &= \max\!\big(0,\ \tfrac12 - N_L(Q) + N_{\bar L}(Q) - N_\nu(Q) + N_{\bar\nu}(Q)\big),
\end{align}
with $N_{L,R}(Q)$ the truncated valence number integrals and $N_{\bar L,\bar R}(Q)$, $N_{\nu,\bar\nu}(Q)$ the full-range antiparticle and neutrino ones of \autoref{sec:elastic}. The neutrino column is taken two columns after the left-handed valence column, which holds in every \LePDF\ v1.2 grid. Both coefficients are floored at zero, so the correction never removes probability.
The truncated integrals $N_{L,R}(Q)$ use the same interpolation as \texttt{LEPDF\_XF}, summed by the trapezoidal rule in 400 steps spaced logarithmically in $x$ up to $x=0.9$, and 3000 steps spaced logarithmically in $1-x$ from $0.9$ to $x_{\rm safe}$. The second spacing keeps the step below the grid spacing near $x=1$, where the density rises steeply. With a uniform step, the integrals would be overestimated, and the endpoint weights underestimated, for $1-x_{\rm safe}\lesssim10^{-5}$.

Two further points are operational limitations worth flagging
explicitly rather than discovering by surprise. Calling
\texttt{LEPDF\_XF} with one of the two interference PDG codes halts
execution with an explicit message rather than returning zero,
because a silent zero would be indistinguishable from a
absent state and would produce a silently wrong -- not merely
incomplete -- cross-section for those two channels
(\autoref{sec:summary}). And the third, \texttt{lpp}-based tier of \texttt{LEPDF\_RESOLVE\_AND\_LOAD}'s grid selection picks the 6FS electron grid for $\texttt{lpp}=\pm3$ and the 6FS muon grid for $\texttt{lpp}=\pm4$; a 5-flavour-scheme grid requires the explicit catalogue-id or file-path mechanism.

\section{Modifications to \Pythia\ 8.317 for resolved-lepton beam remnants}
\label{app:pythiapatch}
\label{app:pythia-xml}\label{app:pythia-beamparticle}\label{app:pythia-header}\label{app:pythia-grid}\label{app:pythia-sampling}\label{app:pythia-buildremnant}\label{app:pythia-caseB}%

Six \textsc{Pythia} 8.317 files were modified to implement the
beam-remnant construction of \autoref{sec:resolved_lepton_pythia}; no
new files are added, unlike the \MG\ side (\autoref{app:implementation}) -- the entire
implementation lives inside the existing
\texttt{BeamRemnants}/\texttt{BeamParticle} class pair. \autoref{tab:pythiafilelist}
lists every file and its role.

\begin{table*}
\begin{tabular}{p{6.0cm}p{9.7cm}}
\hline\hline
File & Role \\
\hline
\texttt{share/Pythia8/xmldoc/}\newline\texttt{BeamRemnants.xml} & Registers the four new run-time settings, activating the construction for each beam. \\ \\
\texttt{include/Pythia8/}\newline\texttt{BeamParticle.h} & New \texttt{isResolvedLeptonBeam} flag and its accessors. \\
\texttt{src/BeamParticle.cc} & Suppresses the ordinary lepton valence-content bookkeeping for a resolved-lepton beam. \\
\texttt{src/BeamSetup.cc} & Wires the new flags into each \texttt{BeamParticle} at initialization. \\
\texttt{include/Pythia8/}\newline\texttt{BeamRemnants.h} & Declares the photon-grid reader and the two Monte Carlo sampling functions, and the function that gives remnants their mass and decays a $W$. \\
\texttt{src/BeamRemnants.cc} & The remnant construction itself: grid loading, companion-density sampling, the per-event initiator/remnant assignment for every resolved-constituent species, and giving massive remnants their mass. \\
\hline\hline
\end{tabular}
\caption{\textsc{Pythia} 8.317 files modified to implement the
resolved-lepton beam-remnant construction of
\autoref{sec:resolved_lepton_pythia}.}
\label{tab:pythiafilelist}
\end{table*}

{\sloppy
Two new flags, \texttt{LEPDF:resolvedBeamA}/\texttt{B}, activate the
construction for a given beam; two further settings,
\texttt{LEPDF:photonGridA}/\texttt{B}, supply the grid file path each
beam's photon-PDF reader consumes. Activating the construction also
requires \texttt{PartonLevel:MPI\,=\,off}, \texttt{PartonLevel:ISR\,=\,off},
and \texttt{Check:beams\,=\,off}, since a resolved-lepton beam is not
one \Pythia's own beam-consistency bookkeeping can validate; none of
these three is enforced by the \Pythia\ patch itself (the patched \MG--\Pythia\ interface sets them automatically when \texttt{lepdf1} or \texttt{lepdf2} is active). For a gluon initiator (Case C below) the flavour of the $q\bar q$ pair is always sampled with weight $N_ce_q^2$ among $u,d,s,c,b$ (\autoref{sec:resolved_lepton_pythia}); for a quark or antiquark initiator the companion flavour is fixed by the initiator.
\par}

Two further files connect \MG\ and \Pythia. Our installer modifies them
in place, so they are not shipped as patched files. First,
\texttt{madevent\_interface.py} adds the \texttt{LEPDF:} beam and grid settings
and the three switches above to the \Pythia\ command file whenever
\texttt{lepdf1} or \texttt{lepdf2} is active, resolving the grid in the same way as \texttt{LEPDF\_RESOLVE\_AND\_LOAD} and passing it as an absolute path; a grid that cannot be found stops the shower step. The installer also adds a check to the survey step of the same file: a launch with \texttt{lepdf1} or \texttt{lepdf2} active on grouped output stops with an error (\autoref{app:steps}). Second,
\texttt{MG5aMC\_PY8\_interface.cc} (v1.3) receives three fixes: it handles
\MG's \texttt{Main:numberOfEvents = -1} itself, because \Pythia\ 8.317 rejects
negative values; it unsets \texttt{PYTHIA8DATA}, so that no other \Pythia\
installation can override the patched settings; and it stops with an error
if \Pythia\ fails to initialize.

The \texttt{isResolvedLeptonBeam} flag added to \texttt{BeamParticle}
is deliberately independent of \Pythia's own, PDG-code-derived
beam-kind logic: a resolved-lepton beam is still, as far as that logic
is concerned, an ordinary lepton beam, so the flag must be set
explicitly -- which \texttt{BeamSetup.cc} does, from the two run-card
settings above, immediately after each \texttt{BeamParticle} is
constructed. One further, one-line change is needed in the
pre-existing \texttt{BeamParticle::remnantFlavours()}, which ordinarily
assumes an unresolved lepton beam's only possible valence content is
the lepton itself: left unguarded, it would insert a second, spurious
copy of the beam lepton into the event's remnant bookkeeping whenever
the actual struck constituent was something else, so it is instead
made to return immediately for a resolved-lepton beam, leaving remnant
construction entirely to the mechanism described below.

That mechanism is a new nested reader, \texttt{LepdfPhotonGrid},
two Monte Carlo sampling routines, and
\texttt{lepdfOnShell()}, which handles massive remnants, all added to
\texttt{BeamRemnants}.
\Pythia\ and \MG\ do not share memory or process state, so the
photon-PDF lookup the companion-density formula of
\autoref{sec:resolved_lepton_pythia} requires its own,
independent implementation on the \Pythia\ side, entirely separate
from \texttt{lepdf\_interface.f} (\autoref{app:lepdfinterface}); \texttt{LepdfPhotonGrid}
is that implementation, parsing the same public grid file format
(\autoref{app:lepdfinterface}) and interpolating it the same way, bilinearly in
$(\ln x,\ln Q)$. It returns $x\,f_\gamma(x,Q)$, matching the grid's own
storage convention, so the companion-density routine divides by $x$ at
the point of use to recover the bare density the sampling formula
needs -- the same unit-convention point made for the \MG\ side in
\autoref{app:lepdfinterface}. The grid file's data rows are read with $x$ as the outer
loop and $Q$ as the inner loop; we confirmed this ordering directly
against the shipped grid files (checking that flux values vary
smoothly with $Q$ within a fixed-$x$ block, as expected physically,
rather than across a naively assumed fixed-$Q$ block), since getting
it wrong would not raise an error or produce an obviously unphysical
result -- it would silently associate each tabulated value with the
wrong $(x,Q)$ point. If no grid path is supplied, or the file cannot
be parsed, the companion density falls back to the leading-logarithmic
Weizs\"acker--Williams formula for the photon content of a lepton
instead of the tabulated \LePDF\ flux, with an explicit warning issued
once, at initialization.

The two sampling routines, \texttt{sampleCompanionX()} and
\texttt{sampleRadiationZ()}, draw the companion momentum fraction and
the fraction $z$ of the parent-quark momentum kept by the daughter quark
in $q\to q'g$ (the gluon carrying $1-z$) respectively. The first builds an
explicit numerical CDF, log-spaced in $x_c$ because the companion density
can vary by orders of magnitude, and inverts it; the second uses
accept--reject against the envelope $2/(1-z)$, which is sampled by inversion. Both
kernels are used exactly as normalized shapes: the overall coefficients
of Eq.~\eqref{eq:lepton_companion}'s $P_{\gamma\to q\bar q}(z)$
($N_ce_q^2$) and of $P_{q\to qg}(z)$ ($C_F$) are constants that cancel
identically once the sampled density is renormalized to unit area, and
are correctly omitted from the code. \texttt{sampleCompanionX()}
also takes an optional lower limit on $x_c$, used for the companion $W$
of Case A2.

\begin{table*}[!htbp]
\begin{tabular}{p{1.4cm}p{3.3cm}p{10.7cm}}
\hline\hline
Case & Initiator & Remnant construction \\
\hline
A1 & valence lepton (the beam lepton itself) & A recoiling collinear photon, not a second copy of the beam lepton. \\
A2 & $W^\pm$ & Same sign as the beam: a recoiling neutrino (ordinary charged current). Opposite sign: a companion $W$ of the beam's own sign, from $\gamma/Z\to W^+W^-$ (or the sequential charged-current chain), momentum-split via the companion density (see text); the companion $W$ has a minimum $x_c$ and is given its mass and decayed. \\
A3 & secondary lepton ($\gamma\to\ell'^-\ell'^+$), including the beam flavour with opposite charge & Companion oppositely charged lepton, plus the spectator beam lepton, momentum-split via the companion density. \\
\leavevmode A4 & \leavevmode neutrino & \leavevmode Charged-current partner of the beam lepton: a $W$ with the beam's charge, given its mass and decayed. Any other neutrino: partner antineutrino plus the beam lepton, momentum-split via the companion density. \\
\leavevmode A5 & photon, $Z$, Higgs & Spectator lepton carrying the remaining beam momentum. \\
B & quark or antiquark & Companion antiquark/quark, colour- and flavour-conjugate to the initiator, plus the spectator beam lepton, momentum-split via the companion density; a single piece of code handles both cases by swapping the initiator's colour and anticolour tags onto the companion. \\
C & gluon & Two-step reconstruction of $\gamma\to q\bar q$ followed by $q\to q'g$: a recoil quark and a companion antiquark, plus the spectator beam lepton, with momentum shared via \texttt{sampleRadiationZ()} and the companion density in turn, colour-connected to close both of the gluon's colour lines (see text). \\
\hline\hline
\end{tabular}
\caption{The three cases \texttt{BeamRemnants::setKinematics()}
dispatches to, by the resolved initiator's identity and colour.}
\label{tab:pythiacases}
\end{table*}

All of this is assembled, per event, inside \texttt{BeamRemnants::setKinematics()},
which locates the initiator each beam's hard process actually drew
from the event record and dispatches, per beam, to one of three cases
according to its identity and QCD colour. \autoref{tab:pythiacases}
summarizes all three; the two points not evident from the table are
described here. First, for a $W^\pm$ initiator (Case A2),
whether the remnant is a recoiling neutrino or a companion $W$ is
decided by comparing the struck $W$'s electric charge to the beam
lepton's: agreement is routed to the ordinary charged-current
splitting, and disagreement -- which cannot arise from that
single-splitting relation at all, and so arises from $\gamma/Z\to W^+W^-$ splitting or from the sequential charged-current chain -- is routed to the companion-$W$ construction,
sampled from the same companion density as the quark case. This
assignment fixes the remnant content in the disagreeing (opposite-sign) case by charge and lepton-number conservation, while its momentum sharing is a modelling choice; it is only the default, not the unique, interpretation for the agreeing
(same-sign) case: a same-sign $W$ could equally well be the same-sign
member of a photon-split pair, a distinction the event record does not
allow this code to resolve, and the specific instance, for this
species, of the exclusive-model limitation already noted in
\autoref{subsec:limitations_resolved_lepton}. Second, for the gluon
case (Case C), the recoil quark and companion antiquark are assigned
colour tags equal to the gluon's \emph{anti}colour and colour tag
respectively -- not the same tag as their names might suggest -- which
is the standard $q\to q'g$ colour-flow convention: the daughter quark
carries a newly generated tag that the gluon's anticolour must match
to close that line, while the gluon's own colour tag continues the
original flow back through to the companion antiquark from the
preceding $\gamma\to q\bar q$ splitting.

The massive remnants of \autoref{subsec:colourless_remnants} are
handled by one new function, \texttt{lepdfOnShell()}, called at the end of
\texttt{setKinematics()} once the remnants of both beams are built. It
returns immediately if all remnants are massless (photons and neutrinos).
Where a lepton is the only massive remnant, the changes are of order
$m_\ell^2/E_\ell$. We checked event by event, after showering and
hadronization, that no event changes its particle content. The function uses \Pythia's \texttt{pShift()} for the
momentum exchange, \texttt{mSelInRange()} for the $W$ mass, and a
\texttt{ResonanceDecays} object, registered in
\texttt{BeamRemnants::init()}, for the decay. To discard an event it sets
\Pythia's parton-level abort flag. It also stores the hard process of that
event: \Pythia\ retries a failed parton level internally, and each retry
would otherwise draw a new $W$ mass until one fits. With the stored hard
process every retry fails at once, so each event gets exactly one $W$
mass.

\bibliographystyle{JHEPMod}
\bibliography{references}

\end{document}